\documentclass[letterpaper,11pt]{article}
\usepackage[margin=1in]{geometry}
\usepackage[T1]{fontenc}
\usepackage{authblk}

\usepackage{lmodern,amsmath,amssymb,amsthm,mathtools,microtype,booktabs}
\usepackage{algorithm,algpseudocode}
\usepackage{tikz}
\usetikzlibrary{arrows.meta}
\usepackage[dvipsnames]{xcolor}
\definecolor{linkblue}{HTML}{204A76}
\usepackage{hyperref}
\hypersetup{
colorlinks=true,
urlcolor=Cerulean,
linkcolor=NavyBlue,
citecolor=PineGreen,
linktocpage=true,
}

\newtheorem{theorem}{Theorem}
\newtheorem{lemma}[theorem]{Lemma}
\newtheorem{corollary}[theorem]{Corollary}
\newcommand{\Tr}{\operatorname{Tr}}
\newcommand{\rank}{\operatorname{rank}}

\newcommand{\ii}{\mathrm i}
\newcommand{\Ot}{\widetilde O}
\newcommand{\ket}[1]{\lvert #1\rangle}
\newcommand{\bra}[1]{\langle #1\rvert}
\newcommand{\norm}[1]{\lVert #1\rVert}
\newcommand{\eps}{\varepsilon}
\newcommand{\polylog}{\operatorname{polylog}}
\newcommand{\E}{\mathbb E}
\DeclareMathOperator{\Rea}{Re}
\DeclareMathOperator{\Ima}{Im}

\title{Optimal Quantum Algorithms for Estimating Trace Distance\\
and Related Distinguishability Measures}
\author{Dhrumil Patel\thanks{\href{mailto:djp265@vt.edu}{djp265@vt.edu}}\\
Department of Computer Science, Virginia Tech, Alexandria, VA 22305, USA}
\date{\today}

\begin{document}
\maketitle
\begin{abstract}
The trace distance is a fundamental measure in quantum information theory that characterizes the distinguishability of quantum states. In the purified quantum query access model, we are given unitaries $U_\rho$ and $U_\sigma$ that prepare purifications of quantum states $\rho$ and $\sigma$. Given query access to these unitaries, their inverses, and their controlled versions, the goal is to estimate $\frac12\|\rho-\sigma\|_1$ to additive error $\varepsilon$. When both states have rank at most $r$, the best known query upper and lower bounds are $\widetilde O(r/\varepsilon^2)$ and $\widetilde\Omega(r/\varepsilon)$, respectively. In practice, however, even a small amount of noise can make a low-rank state full rank. We therefore consider a weaker promise on the approximate rank: at least one state is within trace distance $c\varepsilon$ of a density operator of rank at most $r$, for a constant $c>0$. Under this promise, we establish the optimal query complexity of $\widetilde\Theta(r/\varepsilon)$, thereby also settling the special cases in which either or both states have rank at most $r$. Our algorithm is based on a technique that we introduce and call multiscale spectral perturbation.

We then study a more general problem, which we call binary quantum decision-value estimation. Through reductions to and from trace distance estimation, we establish the optimal query complexity of $\widetilde\Theta(r/\varepsilon)$ for every fixed nontrivial loss function covered by this general problem under a corresponding approximate-rank promise. As a consequence, we obtain optimal quantum query bounds of $\widetilde\Theta(r/\varepsilon)$ for estimating several distinguishability measures and related quantities, including asymmetric quantum hypothesis-testing error, quantum hockey-stick divergence, and binary conditional min-entropy.
\end{abstract}

\newpage
\tableofcontents
\newpage

\section{Introduction}\label{sec:intro}

The trace distance is one of the fundamental quantities in quantum information theory, as it characterizes the distinguishability of quantum states and provides a measure of error in quantum information processing. Given two density operators $\rho,\sigma\in\mathbb C^{d\times d}$, their trace distance is defined as
\begin{equation}\label{eq:trace-distance}
 T(\rho,\sigma)\coloneqq\frac12\norm{\rho-\sigma}_1,
\end{equation}
where $\norm{M}_1=\Tr\sqrt{M^\dagger M}$ denotes the trace norm of a matrix $M$. If a state is chosen to be either $\rho$ or $\sigma$ with equal probability, then the maximum probability of correctly identifying which state was chosen is $(1+T(\rho,\sigma))/2$~\cite{Helstrom}. Moreover, if $\rho$ is the state that a quantum circuit is intended to prepare and $\sigma$ is the state that the circuit actually prepares, then for every measurement outcome represented by an operator $0\preceq M\preceq I$, we have
$|\!\Tr[M\rho]-\Tr[M\sigma]|\le T(\rho,\sigma).$
Thus, a bound on $T(\rho,\sigma)$ gives a bound on how much the probabilities of measurement outcomes can differ when $\sigma$ is used in place of $\rho$, irrespective of which measurement is performed. For these reasons, estimating the trace distance is a basic problem in quantum state discrimination, quantum state certification, and the analysis of quantum algorithms.

The complexity of estimating $T(\rho,\sigma)$ depends on how the states $\rho$ and $\sigma$ are given to us. In the sample access model, we are given independent copies of the two states, and the resource of interest is the number of copies used. In quantum algorithms, however, the states to be compared are often outputs of quantum circuits. If we have access to these circuits and can execute them coherently as well as reverse their actions, then we need not restrict ourselves to using the circuits to obtain independent copies of $\rho$ and $\sigma$. It is then natural to ask how many calls to these circuits are needed to estimate~$T(\rho,\sigma)$.

To study this question, we consider the \emph{purified quantum query access model}~\cite{GL}. For each $X\in\{\rho,\sigma\}$, we are given access to a unitary $U_X$ acting on a system register $S$ and an environment register $E_X$ such that
\begin{equation}\label{eq:access-intro}
 U_X\ket{0}_{SE_X}=\ket{\psi_X}_{SE_X},\qquad
 \Tr_{E_X}\ket{\psi_X}\!\bra{\psi_X}=X.
\end{equation}
Thus, $\ket{\psi_X}$ is a purification of $X$, in the sense that discarding the environment register $E_X$ leaves the system register $S$ in the state $X$. We count each call to $U_X$, $U_X^\dagger$, or a controlled version of either as one query. Given a precision parameter $\eps>0$, our goal is to output an estimate $\widehat T$ satisfying $|\widehat T-T(\rho,\sigma)|\le\eps$ with probability at least $2/3$, while minimizing the number of queries to the two state-preparation unitaries.

\paragraph{What is known about the complexity of trace distance estimation?} One way to estimate $T(\rho,\sigma)$ in this model is to first obtain classical descriptions of the states $\rho$ and $\sigma$ by quantum state tomography. Given purified quantum query access to a state $X\in\mathbb C^{d\times d}$ with $\rank X\le r$, van Apeldoorn et al.~\cite{ACGN} give a tomography algorithm that uses $\Ot(dr/\eps)$ queries to obtain an estimate $\widehat X$ satisfying $\norm{\widehat X-X}_1\le\eps$. Suppose that we apply this algorithm to $\rho$ and $\sigma$, with $\rank\rho,\rank\sigma\le r$, to obtain estimates $\widehat\rho$ and $\widehat\sigma$. By the triangle inequality for the trace norm,
\[
 \left|\frac12\norm{\widehat\rho-\widehat\sigma}_1-T(\rho,\sigma)\right|
 \le\frac12\norm{\widehat\rho-\rho}_1
       +\frac12\norm{\widehat\sigma-\sigma}_1
 \le\eps.
\]
We can therefore estimate the trace distance using $\Ot(dr/\eps)$ queries by reconstructing the two states and computing the trace norm of the difference of their classical descriptions. However, the dimension $d$ of an $n$-qubit system is $2^n$, even when the ranks of $\rho$ and $\sigma$ are small. Since our objective is to estimate a single real number rather than to reconstruct the two states, it is natural to ask whether the factor of $d$ can be avoided.

Several approaches to trace distance estimation have been developed. Chen et al.~\cite{CSZW} and Rethinasamy et al.~\cite{RASW} develop variational approaches to estimating trace distance and fidelity. Related variational methods have been developed for semidefinite optimization~\cite{PCW} and for estimating quantum entropies and measured divergences~\cite{GPSW}. These approaches formulate estimation tasks as optimization problems over parameterized circuits or other parameterized functions. A different approach is to design quantum algorithms with provable worst-case query bounds that depend on the ranks of $\rho$ and $\sigma$, rather than on their dimension $d$. Along these lines, Wang et al.~\cite{WGLZY} gave an algorithm in the purified quantum query access model using $\Ot(r^5/\eps^6)$ queries when $\rank\rho,\rank\sigma\le r$. Wang and Zhang~\cite[Corollary~3.2]{WZ} subsequently improved the query complexity to
\begin{equation}\label{eq:prior-ub}
 O\left(\frac{r}{\eps^2}\log\frac1\eps\right).
\end{equation}
Both bounds are independent of $d$. In the special case in which $\rho$ and $\sigma$ are pure, Wang~\cite{WPure} established the optimal query complexity of $\Theta(1/\eps)$. More recently, Liu et al.~\cite{LWY} extended this characterization by establishing the optimal query complexity of $\Theta(1/\eps)$ under the weaker promise that $\min\{\rank\rho,\rank\sigma\}=1$, without imposing any restriction on $\max\{\rank\rho,\rank\sigma\}$.

There has also been progress on trace distance estimation in the sample access model. Wang and Zhang~\cite{WZ} gave an algorithm using $\Ot(r^2/\eps^5)$ copies when $\rank\rho,\rank\sigma\le r$, and the random dimension reduction method of Lowe and Tan~\cite{LT} gives an improved sample upper bound of $O(r^2/\eps^2)$ for the same problem. More recently, Chen et al.~\cite[Corollary~1.2]{CGW} settled the sample complexity under this rank promise, establishing the optimal bound of $\Theta(r^2/(\eps^2\log^2(2r)\max\{1,\eps^2\log^2(2r)\}))$. While the sample complexity is thus understood up to constant factors, the optimal query complexity in the purified quantum query access model defined in~\eqref{eq:access-intro} remains open.

To determine whether the query upper bound in~\eqref{eq:prior-ub} is optimal, we turn to lower bounds in the purified quantum query access model. Chen et al.~\cite[Theorem~2.26]{CWZ} obtained a query lower bound of $\Omega(\sqrt{d}/\eps)$ from a sample lower bound for mixedness testing. More recently, Wang~\cite[Theorems~1.5 and 5.14]{Wang} established the stronger query lower bound
\begin{equation}\label{eq:prior-lb}
 \Omega\!\left(\frac{d}{\eps\log d+\eps^2\log^2d}\right)
\end{equation}
for sufficiently large $d$ and sufficiently small $\eps>0$. This lower bound holds even for estimating $T(\rho,I/d)$, where $I/d$ is the maximally mixed state and only $\rho$ is unknown. To see how~\eqref{eq:prior-lb} gives a lower bound in terms of the rank, take $d=r$. Since every density operator on an $r$-dimensional space has rank at most $r$, each of the hard instances $(\rho,I/r)$ in Wang's construction satisfies the promise that both input states have rank at most $r$. Moreover, the state $I/r$ has a known purification, so giving the algorithm access to a circuit that prepares this purification does not affect the lower bound. Substituting $d=r$ in~\eqref{eq:prior-lb} and using $\eps\le1$, we obtain the worst-case query lower bound
\begin{equation}\label{eq:rank-lb}
 \widetilde\Omega\left(\frac r\eps\right).
\end{equation}
Here and throughout the paper, the notation $\widetilde O$ and $\widetilde\Omega$ suppresses factors that are polylogarithmic in the problem parameters. Comparing the upper bound in~\eqref{eq:prior-ub} with the lower bound in~\eqref{eq:rank-lb}, we see that the dependence on $r$ is optimal up to logarithmic factors for constant $\eps$. However, when the precision $\eps$ is also allowed to vary, the upper bound contains an additional factor of $1/\eps$, up to logarithmic factors.

\paragraph{Which rank should determine the query complexity?}
Before asking whether the gap between~\eqref{eq:prior-ub} and~\eqref{eq:rank-lb} can be closed, let us examine whether a common upper bound on the ranks of $\rho$ and $\sigma$ is the most appropriate parameter for trace distance estimation. To this end, define
\begin{equation}\label{eq:exact-ranks}
 r_{\max}\coloneqq\max\{\rank\rho,\rank\sigma\},\qquad
 r_{\min}\coloneqq\min\{\rank\rho,\rank\sigma\}.
\end{equation}
The promise $r_{\max}\le r$ requires both $\rho$ and $\sigma$ to have rank at most $r$, whereas the promise $r_{\min}\le r$ only requires one of them to have rank at most $r$.

To see why the latter promise is of interest, suppose that we intend to prepare a pure state $\rho=\ket\psi\!\bra\psi$, but the state that we actually prepare is
$
 \sigma=(1-\nu)\ket\psi\!\bra\psi+\nu I/d, 
$
where $0<\nu<1$.
Although $\rank\rho=1$, every eigenvalue of $\sigma$ is at least $\nu/d>0$, so $\rank\sigma=d$. For this pair of states, we have $r_{\min}=1$ and $r_{\max}=d$. An algorithm whose query complexity depends on $r_{\max}$ can therefore have a bound that grows with $d$, whereas an algorithm whose complexity depends only on $r_{\min}$ need not have such a dependence. Liu et al.~\cite{LWY} showed that this dependence is possible, obtaining a query bound of $\Theta(1/\eps)$ for comparing a pure state with any density operator. This raises the question of whether the query complexity can depend only on $r_{\min}$ for arbitrary mixed states as well.

There is a further reason to reconsider the use of exact rank. Suppose that $\omega$ is a density operator of rank at most $r$ and that the state available to us is
\[
 X=(1-\nu)\omega+\nu I/d,
 \qquad 0<\nu<1.
\]
Then $\rank X=d$, even if $\rank\omega\ll d$ and $\nu$ is arbitrarily small. On the other hand, since $X-\omega=\nu(I/d-\omega)$, we have
$
 T(X,\omega)=\nu T(I/d,\omega)\le\nu.
$
By the triangle inequality for the trace distance, for any density operator $\sigma$,
\begin{equation}\label{eq:noise}
 |T(X,\sigma)-T(\omega,\sigma)|\le T(X,\omega)\le\nu.
\end{equation}
Thus, replacing $\omega$ by $X$ can increase its rank from $r$ to $d$ while changing the quantity that we wish to estimate by at most $\nu$. If, for example, $\nu\le\eps/10$, then the change in the trace distance is at most a tenth of the allowed estimation error $\eps$. Nevertheless, a query bound expressed in terms of the exact rank of $X$ would use $d$ in place of $r$. We would instead like a parameter that distinguishes eigenvalues of $X$ whose total weight is relevant to the estimation accuracy from those whose total weight is negligible at that accuracy.

To define such a parameter, let $\lambda_1(X)\ge\cdots\ge\lambda_d(X)\ge0$ be the eigenvalues of a density operator $X$. For $0\le\eta<1$, define
\begin{equation}\label{eq:approx-rank}
 r_\eta(X)\coloneqq\min\left\{k\in\{1,\ldots,d\}:\sum_{j>k}\lambda_j(X)\le\eta\right\}.
\end{equation}
We refer to $r_\eta(X)$ as the \emph{$\eta$-approximate rank} of $X$. In particular, $r_\eta(X)\le r$ means that $\sum_{j=1}^r\lambda_j(X)\ge1-\eta$ (for $r\le d$). We show in Lemma~\ref{lem:approx-meaning} that $r_\eta(X)$ also equals the smallest rank of a density operator $\omega$ satisfying $T(X,\omega)\le\eta$. It follows from the same triangle inequality as in~\eqref{eq:noise} that
$
 |T(X,\sigma)-T(\omega,\sigma)|\le\eta.
$
In particular, $r_0(X)=\rank X$, whereas for $\eta>0$ the approximate rank can be much smaller than the exact rank. For the state $X=(1-\nu)\omega+\nu I/d$ considered above, the eigenvalues of $X$ beyond the first $r$ sum to $\nu(d-r)/d\le\nu$, provided $r\le d$. Consequently, $r_\nu(X)\le r$ even though $\rank X=d$.

A related notion of approximate rank has previously been considered in trace distance estimation. In Ref.~\cite[Section~5]{WZ}, Wang and Zhang study states for which both the number of eigenvalues above a specified threshold and the sum of the eigenvalues below that threshold are bounded. Their analysis uses this information about both $\rho$ and $\sigma$ to bound the sum of the absolute values of the eigenvalues of $(\rho-\sigma)/2$ below a suitable threshold. The resulting query bound depends on this threshold and on the precision. Our objective is different: we seek a query bound that depends on the approximate rank of just one of the two states, even if the other state has large approximate rank. To this end, define
\begin{equation}\label{eq:min-approx}
 r_{\min,\eta}(\rho,\sigma)\coloneqq\min\{r_\eta(\rho),r_\eta(\sigma)\}.
\end{equation}
We refer to the promise $r_{\min,\eta}(\rho,\sigma)\le r$ as a \emph{one-sided approximate-rank promise}, since it requires that either $r_\eta(\rho)\le r$ or $r_\eta(\sigma)\le r$, without specifying which of the two inequalities holds. Since $r_\eta(X)\le\rank X$ for every density operator $X$ and $0\le\eta<1$, we have
\[
 r_{\min,\eta}(\rho,\sigma)\le r_{\min}\le r_{\max}.
\]
Consequently, the three promises define the following nested classes of input states:
\[
 \{(\rho,\sigma):r_{\max}\le r\}
 \subseteq\{(\rho,\sigma):r_{\min}\le r\}
 \subseteq\{(\rho,\sigma):r_{\min,\eta}(\rho,\sigma)\le r\}.
\]
Thus, any query upper bound established under the one-sided approximate-rank promise also holds under either of the exact-rank promises. On the other hand, the lower bound in~\eqref{eq:rank-lb} continues to apply to all three classes, since the hard instances used to establish it satisfy $r_{\max}\le r$.

It remains to specify the relation between the approximation parameter $\eta$ and the estimation precision $\eps$. By Lemma~\ref{lem:approx-meaning}, if $r_\eta(\rho)\le r$, then there exists a density operator $\omega$ of rank at most $r$ for which $|T(\rho,\sigma)-T(\omega,\sigma)|\le\eta$. We therefore consider $\eta=c\eps$ for a sufficiently small universal constant $c>0$, so that this difference is only a fraction of the allowed error $\eps$. The difficulty is that the algorithm is given access to $U_\rho$ and $U_\sigma$, not to a circuit that prepares a purification of $\omega$. Nor is it given which of the two states satisfies the one-sided approximate-rank promise. With these considerations in mind, we ask the following question:
\begin{quote}
 \emph{Question 1. Can we estimate the trace distance to additive error $\eps$ using $\widetilde O(r/\eps)$ queries in the purified quantum query access model under the one-sided approximate-rank promise $r_{\min,c\eps}(\rho,\sigma)\le r$, for a universal constant $c>0$, thereby attaining the lower bound in~\eqref{eq:rank-lb} up to polylogarithmic factors?}
\end{quote}
Despite the considerable progress on quantum algorithms for trace distance estimation~\cite{WGLZY,WZ,WPure,LWY}, the optimal joint dependence of the query complexity on $r$ and $\eps$ has remained unresolved for general mixed states. Given the fundamental role of trace distance in quantum information theory and the number of computational problems that involve its estimation, closing this gap is an important question in quantum algorithms.

\paragraph{Does optimality extend beyond trace distance estimation?} Trace distance arises from a particular binary quantum decision problem, but equal-prior discrimination is only one way to compare two quantum states. To see what changes when the two possible errors have different costs, consider a two-outcome measurement $\{M,I-M\}$, where $0\preceq M\preceq I$. We interpret the outcome corresponding to $M$ as the decision that the state is $\rho$ and the other outcome as the decision that it is $\sigma$. The two conditional error probabilities are
\begin{equation}\label{eq:conditional-errors}
 x_M\coloneqq\Tr[(I-M)\rho],\qquad y_M\coloneqq\Tr[M\sigma].
\end{equation}
By the operational characterization of trace distance, the minimum of $x_M+y_M$ over all such measurements is $1-T(\rho,\sigma)$. If the prior probabilities are $p$ and $1-p$, however, we instead minimize $px_M+(1-p)y_M$. If no prior is known and we wish to minimize the larger of the two conditional error probabilities, we minimize $\max\{x_M,y_M\}$, as in minimax quantum state discrimination~\cite{DSK}. In asymmetric quantum hypothesis testing we minimize $y_M$ subject to $x_M\le\alpha$ for a specified $\alpha$. These examples differ in how they combine or constrain the same two numbers in~\eqref{eq:conditional-errors}.

This motivates studying a fixed loss function $\ell:[0,1]^2\to\mathbb R$ that assigns a numerical cost to the pair $(x_M,y_M)$. We consider coordinatewise nondecreasing, convex, piecewise-affine losses of the form
\begin{equation}\label{eq:loss}
 \ell(x,y)=\max_{j\in[k]}\{a_jx+b_jy+c_j\},\qquad a_j,b_j\ge0,\quad c_j\in\mathbb R,
\end{equation}
where $[k]=\{1,\ldots,k\}$ and the coefficients and $k$ are fixed independently of the input dimension, $r$, and $\eps$. For example, the Bayesian loss is a single affine function, and the minimax loss is the maximum of two affine functions. We will see in Section~\ref{sec:applications} that asymmetric hypothesis testing also admits a loss of this form. Define its optimal decision value by
\begin{equation}\label{eq:decision-value}
 V_\ell(\rho,\sigma)\coloneqq\min_{0\preceq M\preceq I}\ell(x_M,y_M).
\end{equation}
We refer to $V_\ell(\rho,\sigma)$ as the \emph{binary quantum decision value} associated with the loss function $\ell$.
Our objective is to estimate the real number in~\eqref{eq:decision-value}, not to find an operator $M$ attaining the minimum. This formulation encompasses several quantities of interest in quantum information theory, including weighted trace norms, Bayesian and minimax discrimination errors, asymmetric quantum hypothesis-testing error, quantum hockey-stick divergence, and binary conditional min-entropy. As we will see in Table~\ref{tab:decisions}, each of these quantities can be expressed in terms of $V_\ell(\rho,\sigma)$ for an appropriate choice of the loss function $\ell$.

The mathematical relations among these decision problems have long been studied through quantum binary experiments and their testing regions~\cite{Helstrom,Jencova,DBS}. Weighted trace norms also occur in quantum differential privacy~\cite{HRF,HT,NGW}. Indeed, Nuradha et al.~\cite[Section~VII-B, Eq.~(186)]{NGW} already apply the sign-function approach to weighted trace-norm estimation for privacy auditing. Their Lemma~3 and Proposition~8, Eqs.~(184) and (188)--(189), use a common rank bound and a sample bound of $\Ot(r^2/\alpha^5)$ for additive accuracy $\alpha$ (with logarithmic dependence on the inverse failure probability). Their model and objective differ from the purified quantum query complexity of estimating a single decision value. Similarly, work on the sample complexity of quantum hypothesis testing asks how many copies of $\rho$ and $\sigma$ are needed to achieve a prescribed discrimination error~\cite{CDLNSW,NBHWX}, whereas our objective is to estimate the optimal discrimination error to additive accuracy $\eps$ while minimizing the number of queries in the purified quantum query access model defined in~\eqref{eq:access-intro}.

These mathematical connections suggest a computational question. If we can resolve the joint rank--precision dependence for trace distance, can we use that algorithm to resolve the corresponding dependence for a whole class of decision problems? To establish optimality, an upper-bound reduction alone is not sufficient: we must also show that a fast estimator for any fixed nontrivial loss would give a fast trace distance estimator on hard instances. We therefore ask a second question:

\begin{quote}
 \emph{Question 2. Can we extend the optimal query complexity of trace distance estimation to binary quantum decision values of the form~\eqref{eq:decision-value} under the one-sided approximate-rank promise $r_{\min,c_\ell\eps}(\rho,\sigma)\le r$, where $c_\ell>0$ is a constant depending only on $\ell$, and characterize exactly which loss functions in~\eqref{eq:loss} give rise to nontrivial estimation problems?}
\end{quote}

\subsection{Contributions}\label{sec:contributions}

In this work, we settle the optimal joint query complexity of trace distance estimation, up to polylogarithmic factors, in the purified quantum query access model. In doing so, we not only close the gap between the previously known upper and lower bounds in~\eqref{eq:prior-ub} and~\eqref{eq:rank-lb}, but also establish optimality under the substantially weaker one-sided approximate-rank promise. Moreover, we show that resolving the complexity of trace distance estimation allows us to resolve the complexity of an entire class of binary quantum decision problems. We thus answer both Question 1 and Question 2 in the affirmative. We first state our main results informally; their precise statements are given in Section~\ref{sec:prelim}.

\medskip
\noindent\textbf{Main result I (informal version of Theorem~\ref{thm:main}).} We show that, given purified quantum query access to two arbitrary density operators $\rho$ and $\sigma$ and a known upper bound $r$ on $r_{\min,c\eps}(\rho,\sigma)$, the trace distance $T(\rho,\sigma)$ can be estimated to additive error $\eps$ with probability at least $2/3$ using
$
 \widetilde O(r/\eps)
$
queries. Together with the lower bound in~\eqref{eq:rank-lb}, this establishes the optimal worst-case query complexity
\begin{equation}\label{eq:trace-informal}
 Q_T(r,\eps)=\widetilde\Theta(r/\eps).
\end{equation}
The algorithm is not given which input satisfies the promise, nor is it given the support, eigenvalues, or eigenvectors of either state. There is no rank restriction on the other state. Since this promise includes both exact-rank promises in~\eqref{eq:exact-ranks}, we also obtain the optimal query complexity of $\widetilde\Theta(r/\eps)$ when $r$ is an upper bound on $r_{\min}$ or $r_{\max}$ (Corollaries~\ref{cor:min} and~\ref{cor:max}). Table~\ref{tab:bounds} summarizes the results. In each case, the complexity is taken in the worst case over the states and dimensions satisfying the corresponding promise.
\begin{table}[ht]
\centering\small
\begin{tabular}{@{}lccc@{}}
\toprule
Promise & Known lower bound~\cite{Wang} & Our upper bound & Optimal? \\
\midrule
$r_{\max}\le r$ & $\widetilde\Omega(r/\eps)$ & $\Ot(r/\eps)$ & Yes \\
$r_{\min}\le r$ & $\widetilde\Omega(r/\eps)$ & $\Ot(r/\eps)$ & Yes \\
$r_{\min,c\eps}(\rho,\sigma)\le r$ & $\widetilde\Omega(r/\eps)$ & $\Ot(r/\eps)$ & Yes \\
\bottomrule
\end{tabular}
\caption{Purified quantum query bounds for trace distance estimation under progressively weaker rank promises. All three upper bounds are optimal in their joint dependence on $r$ and $\eps$, up to polylogarithmic factors.}\label{tab:bounds}
\end{table}

The key idea behind our algorithm is to estimate how the spectrum of a matrix changes when we add to it a density operator of small approximate rank, rather than directly estimating the spectrum of the difference $\rho-\sigma$. By studying this change at different spectral scales, we are able to exploit the one-sided approximate-rank promise and eliminate the extra factor of $1/\eps$ in the previous upper bound~\eqref{eq:prior-ub}, up to polylogarithmic factors. We call this technique \emph{multiscale spectral perturbation} (MSP), and the reason for this terminology will become clearer in the proof overview in Section~\ref{sec:overview-trace}.

\medskip
\noindent\textbf{Main result II (informal version of Theorem~\ref{thm:decision}).}
To state the result for a general loss, define
\begin{equation}\label{eq:endpoint-loss}
 \ell_{\rm orth}\coloneqq\ell(0,0),\qquad
 \ell_{\rm same}\coloneqq\min_{0\le x\le1}\ell(x,1-x).
\end{equation}
If the input states are orthogonal, there is a measurement for which $x_M=y_M=0$, so the optimal value is $\ell_{\rm orth}$. If the two states are identical, every measurement has $x_M+y_M=1$, and any pair $(x,1-x)$ can be obtained by taking $M=(1-x)I$. The optimal value in this case is $\ell_{\rm same}$. These two numbers determine whether the estimation problem is nontrivial.

For every fixed loss $\ell$ in~\eqref{eq:loss}, there is a constant $c_\ell>0$ depending only on $\ell$ such that the optimal worst-case number $Q_\ell(r,\eps)$ of purified quantum queries for estimating $V_\ell(\rho,\sigma)$ to additive error $\eps$, under the promise $r_{\min,c_\ell\eps}(\rho,\sigma)\le r$, satisfies
\begin{equation}\label{eq:decision-informal}
 Q_\ell(r,\eps)=
 \begin{cases}
 0,&\ell_{\rm same}=\ell_{\rm orth},\\[2pt]
 \widetilde\Theta(r/\eps),&\ell_{\rm same}>\ell_{\rm orth}.
 \end{cases}
\end{equation}
The second case holds for all integers $r\ge1$ and sufficiently small $\eps>0$, independently varying, where the permitted range of $\eps$ and the implicit constants depend only on $\ell$. The significance of~\eqref{eq:decision-informal} is that it characterizes the query complexity separately for every fixed loss $\ell$ in~\eqref{eq:loss}, rather than in the worst case over a family of losses. In particular, whenever $\ell_{\rm same}>\ell_{\rm orth}$, estimating $V_\ell(\rho,\sigma)$ has the same optimal joint dependence on $r$ and $\eps$ as estimating $T(\rho,\sigma)$, up to polylogarithmic factors.

\begin{figure}[ht]
\centering
\begin{tikzpicture}[>=Stealth,every node/.style={font=\small},
 block/.style={draw,rounded corners=2pt,align=center,inner sep=7pt,fill=black!3}]
 \node[block,minimum width=6.4cm] (d) at (0,0) {Binary quantum decision values\\$V_\ell(\rho,\sigma)$};
 \node[block,minimum width=6.4cm] (t) at (0,-2.65) {Trace distance estimation\\$\widetilde\Theta(r/\eps)$ queries};
 \node[block,minimum width=6.4cm] (m) at (0,-4.85) {Multiscale spectral perturbation};
 \node[block,text width=12.7cm] (a) at (0,2.55) {Asymmetric hypothesis testing \quad $\cdot$ \quad Hockey-stick divergence\\Bayesian and minimax discrimination \quad $\cdot$ \quad Binary conditional min-entropy};
 \draw[->] (a.south)--(d.north) node[midway,right=5pt] {Specializations};
 \draw[->,thick] ([xshift=-1.6cm]d.south)--([xshift=-1.6cm]t.north) node[midway,left=5pt,align=right] {Upper-bound\\reduction};
 \draw[->,thick] ([xshift=1.6cm]t.north)--([xshift=1.6cm]d.south) node[midway,right=5pt,align=left] {Lower-bound\\reduction};
 \draw[->] (t.south)--(m.north) node[midway,right=5pt] {Algorithm};
\end{tikzpicture}
\caption{The two computational reductions. An arrow points from the value to be estimated to the subroutine or construction used to estimate it. The reverse arrow transfers hardness from the common-rank trace distance instances to every fixed nontrivial loss.}\label{fig:reductions}
\end{figure}
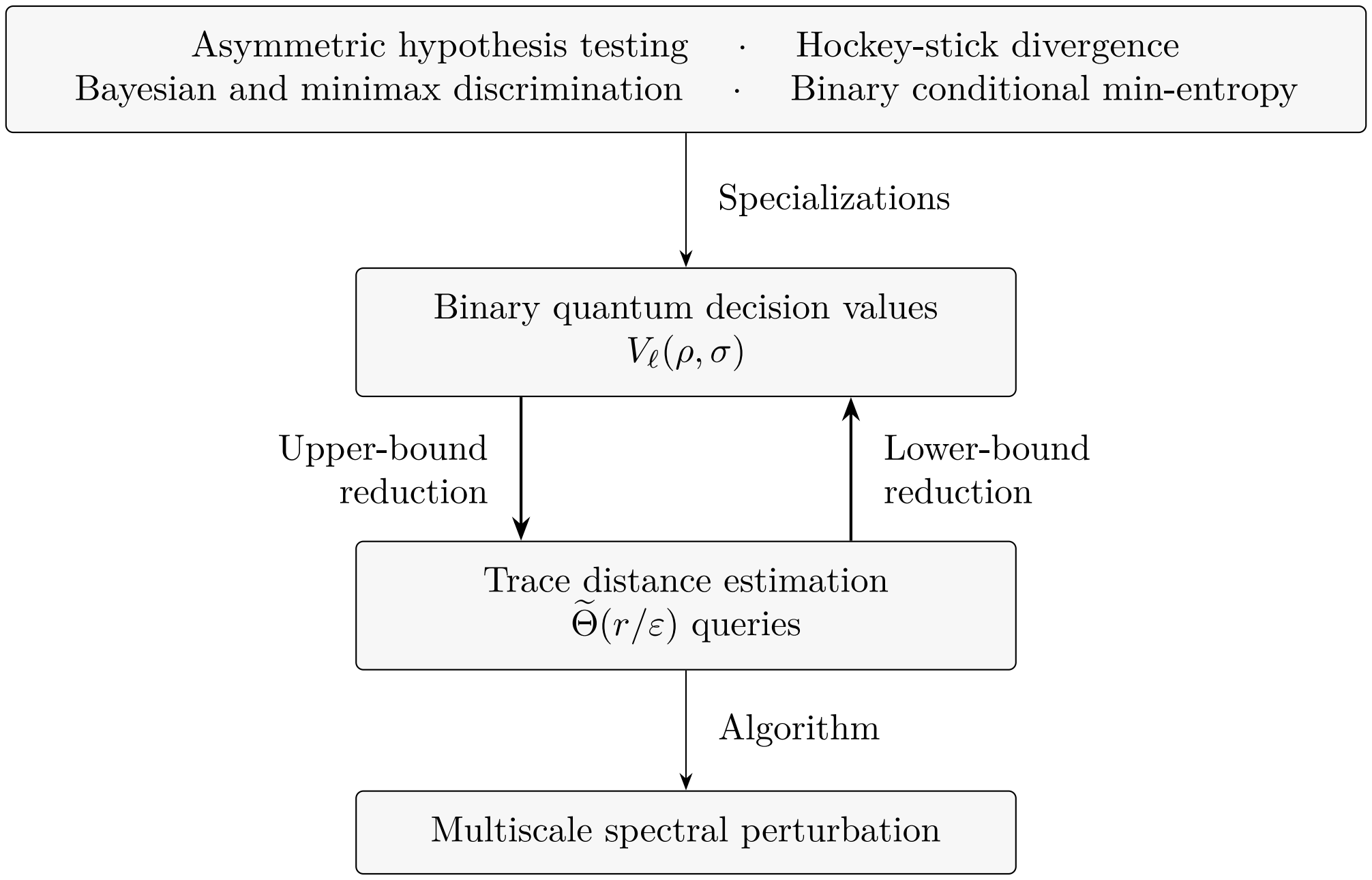

The upper bound in~\eqref{eq:decision-informal} uses Theorem~\ref{thm:main} to estimate weighted trace norms. The lower bound goes in the other direction: for any fixed loss with $\ell_{\rm same}>\ell_{\rm orth}$, we give a constant-query-overhead construction of two states whose decision value is an affine function of the original trace distance. Applying this construction to the common-rank hard instances of Section~\ref{sec:lower} proves the lower bound for that particular loss. Figure~\ref{fig:reductions} summarizes these two reductions. The reverse reduction preserves the common exact rank up to a constant factor and is used for worst-case hardness; it need not preserve the smaller approximate rank on an arbitrary input pair.

Thus, by establishing the optimal query complexity of a single general estimation problem, we simultaneously obtain optimal quantum algorithms for estimating several distinguishability measures and operational quantities, including quantum hockey-stick divergence, asymmetric quantum hypothesis-testing error, and binary conditional min-entropy, for fixed operational parameters. Table~\ref{tab:decisions} summarizes these consequences, and Section~\ref{sec:applications} explains how they follow from our general result.
\begin{table}[ht]
\centering\small
\begin{tabular}{@{}lllc@{}}
\toprule
Quantity & Loss $\ell(x,y)$ & Value from $V_\ell$ & Optimal query complexity \\
\midrule
Trace distance & $x+y$ & $1-V_\ell$ & $\widetilde\Theta(r/\eps)$ \\
Weighted trace norm & $ax+by$ & $a+b-2V_\ell$ & $\widetilde\Theta(r/\eps)$ \\
Bayesian discrimination error & $px+(1-p)y$ & $V_\ell$ & $\widetilde\Theta(r/\eps)$ \\
Minimax discrimination error & $\max\{x,y\}$ & $V_\ell$ & $\widetilde\Theta(r/\eps)$ \\
Asymmetric hypothesis-testing error & $y+\lambda(x-\alpha)_+$ & $V_\ell$ & $\widetilde\Theta(r/\eps)$ \\
Hockey-stick divergence & $x+\gamma y$ & $1-V_\ell$ & $\widetilde\Theta(r/\eps)$ \\
Robust discrimination & $\max_j\{p_jx+(1-p_j)y\}$ & $V_\ell$ & $\widetilde\Theta(r/\eps)$ \\
Binary guessing probability & $px+(1-p)y$ & $1-V_\ell$ & $\widetilde\Theta(r/\eps)$ \\
Binary conditional min-entropy & $px+(1-p)y$ & $-\log_2(1-V_\ell)$ & $\widetilde\Theta(r/\eps)$ \\
\bottomrule
\end{tabular}
\caption{Optimal worst-case purified quantum query complexities for estimating various distinguishability measures and operational quantities to additive error $\eps$ under the one-sided approximate-rank promise $r_{\min,c\eps}(\rho,\sigma)\le r$, where $c>0$ is a sufficiently small constant depending only on the quantity and its fixed parameters. Here $a,b>0$, $p,p_j\in(0,1)$, the set of priors is finite and nonempty, $0<\alpha<1$, $\lambda\ge1/\alpha$, and $\gamma\ge1$. The optimality is in the joint dependence on $r$ and $\eps$, with all other parameters fixed.}
\label{tab:decisions}
\end{table}

\subsection{Proof overview of the trace distance theorem}\label{sec:overview-trace}

\paragraph{From the sign function to an integral representation.}
To explain how we obtain the query upper bound in Theorem~\ref{thm:main}, let us begin by examining why estimating the trace distance through a polynomial approximation of the sign function leads to the dependence on $\eps$ in~\eqref{eq:prior-ub}. Define $A=(\rho-\sigma)/2$, so that $T(\rho,\sigma)=\Tr|A|$. For a real number $x$, we have $|x|=x\operatorname{sign}(x)$, with $\operatorname{sign}(0)=0$. Thus, if $p$ is a polynomial approximating $\operatorname{sign}$ on the spectrum of $A$, we can approximate $T(\rho,\sigma)$ by $\Tr[Ap(A)]$. By substituting $A=(\rho-\sigma)/2$, we obtain
\begin{equation}\label{eq:overview-sign}
 \Tr[Ap(A)]=\frac12\big(\Tr[\rho p(A)]-\Tr[\sigma p(A)]\big).
\end{equation}
The two terms on the right-hand side can be estimated using the purifications in~\eqref{eq:access-intro}, since, for example,
\[
 \Tr[\rho p(A)]=\bra{\psi_\rho}(p(A)\otimes I_{E_\rho})\ket{\psi_\rho}.
\]
In particular, using quantum singular value transformation (QSVT)~\cite{QSVT}, we can implement a block encoding of $p(A)$ with a number of queries proportional to the degree of $p$. A block encoding of an operator $M$ is a unitary $V$ such that projecting its auxiliary register onto the all-zero state both before and after applying $V$ gives the operator $M/\alpha$, for a known number $\alpha\ge\norm M$. We refer to $\alpha$ as the normalization of the block encoding; see Section~\ref{sec:prelim} for the formal definition. By using amplitude estimation~\cite{AE}, an expectation value of an operator encoded in this manner can be estimated to additive error $\eps$ using $O(\alpha/\eps)$ calls to the block-encoding and state-preparation unitaries, including their inverses and controlled versions, when $\alpha\ge1$.

The difficulty in choosing $p$ is that $\operatorname{sign}(x)$ is discontinuous at $x=0$. Suppose for the moment that $\rank\rho,\rank\sigma\le r$, and let $x_1,\ldots,x_d$ denote the eigenvalues of $A$. Since $\rank A\le\rank\rho+\rank\sigma\le2r$, at most $2r$ of these eigenvalues are nonzero. For any $\Delta>0$, we therefore have
\[
 \sum_{j:\,|x_j|<\Delta}|x_j|\le2r\Delta.
\]
Choose $\Delta=\eps/(16r)$. Then the eigenvalues of $A$ with absolute value smaller than $\Delta$ contribute at most $\eps/8$ to $\Tr|A|$. This allows us to choose a polynomial $p$ satisfying $|p(x)|\le1$ for $x\in[-1,1]$, with the approximation guarantee $|p(x)-\operatorname{sign}(x)|\le\eps/4$ required only on $[-1,-\Delta]\cup[\Delta,1]$. Indeed, since $\Tr|A|\le1$, we have
\[
 \big|\!\Tr|A|-\Tr[Ap(A)]\big|
 \le 2\sum_{j:\,|x_j|<\Delta}|x_j|
     +\frac\eps4\sum_{j:\,|x_j|\ge\Delta}|x_j|
 \le\frac\eps2.
\]
Gily\'en et al.~\cite[Lemma~25]{QSVT} show that such a polynomial can be chosen to have degree $O(\Delta^{-1}\log(1/\eps))$, which is $\Ot(r/\eps)$. Consequently, a block encoding of $p(A)$ with constant normalization uses $\Ot(r/\eps)$ queries to the preparation unitaries in~\eqref{eq:access-intro}. To estimate the right-hand side of~\eqref{eq:overview-sign} to error $\eps/2$, amplitude estimation must use this block encoding $O(1/\eps)$ times. Multiplying the two costs gives $\Ot(r/\eps^2)$ queries, which explains the dependence on $\eps$ in~\eqref{eq:prior-ub}.

There are two reasons why we take a different approach. First, the polynomial $p$ is chosen to approximate $\operatorname{sign}(x)$ even for $|x|$ as small as $\eps/(16r)$, and we incur the corresponding query cost each time the block encoding of $p(A)$ is used. We would instead like to treat different ranges of $|x|$ separately, so that we incur the cost of resolving small values of $|x|$ only when estimating their contribution to $T(\rho,\sigma)$. Second, the inequality $\rank A\le2r$ no longer holds when only $\rho$ is promised to have rank or approximate rank at most $r$. For example, if $\sigma=I/d$ and $\rho$ is pure, then $A$ has rank $d$ for $d>1$. To exploit the approximate rank of just one state, we therefore need a representation of $T(\rho,\sigma)$ that does not require us to bound the number of nonzero eigenvalues of $A$.

Suppose for the moment that $r_{c\eps}(\rho)\le r$. The promise of Theorem~\ref{thm:main} does not specify which state satisfies this inequality. Since $T(\rho,\sigma)=T(\sigma,\rho)$, it suffices to select a suitable ordering of the two states. We describe the selection procedure in Appendix~\ref{sec:screen}, and explain below why it suffices to select a state satisfying a slightly weaker condition. For now, we focus on estimating $T(\rho,\sigma)$ once the ordering has been chosen. Consider the family of Hermitian matrices
\begin{equation}\label{eq:Av}
 A_v\coloneqq\frac{v\rho-\sigma}{2},\qquad 0\le v\le1.
\end{equation}
At $v=0$, we have $A_0=-\sigma/2$, and hence $\Tr|A_0|=\Tr[\sigma]/2=1/2$. At $v=1$, we have $A_1=A$, so $\Tr|A_1|=T(\rho,\sigma)$. In particular,
\[
 T(\rho,\sigma)=\frac12+\big(\!\Tr|A_1|-\Tr|A_0|\big).
\]
Rather than estimating $\Tr|A_1|$ directly, we will estimate the difference $\Tr|A_1|-\Tr|A_0|$. The reason for doing so is that the matrix $A_1$ is obtained from $A_0$ by adding $\rho/2$, and only $\rho$ is assumed to have small approximate rank.

To express this difference in a form suitable for our algorithm, we use the scalar identity
\begin{equation}\label{eq:overview-integral}
 |x|=\frac2\pi\int_0^\infty\frac12\log(1+x^2/s^2)\,\mathrm ds,
\end{equation}
which holds for every $x\in\mathbb R$ and follows by integration by parts. Let $x_j(v)$, for $j\in\{1,\ldots,d\}$, be the eigenvalues of $A_v$. Applying~\eqref{eq:overview-integral} to each $x_j(v)$ and summing over $j$, we obtain
\[
 \Tr|A_v|=\frac2\pi\int_0^\infty
 \sum_{j=1}^d\frac12\log\big(1+x_j(v)^2/s^2\big)\,\mathrm ds.
\]
The sum inside the integral can be written in terms of a determinant. Since $A_v$ is Hermitian, the eigenvalues of $sI+\ii A_v$ are $s+\ii x_j(v)$, and hence
\begin{equation}\label{eq:overview-det}
 \log|\!\det(sI+\ii A_v)|
 =\sum_{j=1}^d\frac12\log\big(s^2+x_j(v)^2\big)
 =d\log s+\sum_{j=1}^d\frac12\log\big(1+x_j(v)^2/s^2\big).
\end{equation}
When we subtract the expressions for $v=1$ and $v=0$, the term $d\log s$ cancels. Thus, defining
\begin{equation}\label{eq:overview-L}
 L(s)\coloneqq\log|\!\det(sI+\ii A_1)|-\log|\!\det(sI+\ii A_0)|,
\end{equation}
we obtain the following representation of the trace distance:
\begin{equation}\label{eq:overview-ratio}
 T(\rho,\sigma)=\frac12+\frac2\pi\int_0^\infty L(s)\,\mathrm ds.
\end{equation}
Equation~\eqref{eq:overview-ratio} separates the estimation problem according to the positive parameter $s$. We refer to $s$ as the integration scale. We will estimate the integral on intervals of the form $[q,2q]$ separately, rather than use a single polynomial that resolves all the eigenvalues of $A$ simultaneously.

\paragraph{Expressing $L(s)$ in terms of quantum expectation values.}
For a fixed $s>0$, our next objective is to obtain a representation of $L(s)$ in terms of quantities that can be estimated using $U_\rho$ and $U_\sigma$. Observe that $L(s)$ is the difference of the function $v\mapsto\log|\!\det(sI+\ii A_v)|$ between $v=1$ and $v=0$. By the fundamental theorem of calculus, we can express this difference as the integral of the derivative with respect to $v$. Since $\partial_v A_v=\rho/2$, applying Jacobi's formula for the derivative of a determinant gives
\begin{equation}\label{eq:overview-direct}
 L(s)=\frac12\int_0^1\Rea\left(\ii\Tr[\rho(sI+\ii A_v)^{-1}]\right)\,\mathrm dv.
\end{equation}
This identity is useful because $\Tr[\rho(sI+\ii A_v)^{-1}]$ is the expectation value of $(sI+\ii A_v)^{-1}$ on the system register of $\ket{\psi_\rho}$, and hence the state on which we need to evaluate the inverse is precisely the state $\rho$ whose approximate rank is assumed to be small.

However, if we estimate~\eqref{eq:overview-direct} using a block encoding of $(sI+\ii A_v)^{-1}$, then the normalization of the block encoding may be as large as $1/s$. For example, if $A_v$ has a zero eigenvalue, the inverse has an eigenvalue $1/s$. As discussed in connection with~\eqref{eq:overview-sign}, the normalization of a block encoding determines how precisely its matrix elements must be estimated by amplitude estimation. Consequently, a normalization of $1/s$ can be expensive when $s$ is small. Our aim is to replace this normalization by one that depends on the approximate rank $r$ rather than on $1/s$.

To achieve this, we introduce a second parameter $u\in[0,1]$ and consider the matrices
\begin{equation}\label{eq:overview-D}
 B_u\coloneqq sI+\frac{u^2}{s}\rho^2,\qquad
 D_{u,v}\coloneqq B_u+\ii A_v.
\end{equation}
Let $\mathcal L(u,v)=\log|\!\det D_{u,v}|$. Observe that $D_{0,v}=sI+\ii A_v$, and hence $L(s)=\mathcal L(0,1)-\mathcal L(0,0)$. In~\eqref{eq:overview-direct}, we expressed this difference by integrating the derivative of $\mathcal L(0,v)$ as $v$ varies from zero to one. Since we are only interested in the difference between the values of $\mathcal L$ at $(0,0)$ and $(0,1)$, we can instead integrate its derivatives along another path connecting these two points. We choose the path from $(0,0)$ to $(1,0)$, then to $(1,1)$, and finally to $(0,1)$.

To see why this choice is useful, note that $\partial_v D_{u,v}=\ii\rho/2$ and $\partial_u D_{u,v}=2u\rho^2/s$. Thus, by Jacobi's formula,
\[
 \partial_v\mathcal L(u,v)=\frac12\Rea\left(\ii\Tr[\rho D_{u,v}^{-1}]\right),
 \qquad
 \partial_u\mathcal L(u,v)=\frac{2u}{s}\Rea\Tr[\rho^2 D_{u,v}^{-1}].
\]
The contribution from the three parts of the path is therefore
\begin{equation}\label{eq:overview-path}
 L(s)={}\frac12\int_0^1\Rea\left(\ii\Tr[\rho D_{1,v}^{-1}]\right)\,\mathrm dv -2\int_0^1\frac{u}{s}\Rea\Tr[\rho^2(D_{u,1}^{-1}-D_{u,0}^{-1})] \,\mathrm du.
\end{equation}
In particular, we only need to estimate $\Tr[\rho D_{1,v}^{-1}]$ and $\Tr[\rho^2 D_{u,v}^{-1}]$ for $u>0$. Both expressions contain factors of $\rho$ or $\rho^2$ and not factors of $\sigma$ outside the inverse. This property is important because only the approximate rank of $\rho$ is assumed to be small.

It remains to explain how the addition of $u^2\rho^2/s$ in~\eqref{eq:overview-D} allows us to estimate these traces without a normalization of $1/s$. Since $B_u$ is positive definite, we can factor $D_{u,v}$ as
\[
 D_{u,v}=B_u^{1/2}\left(I+\ii B_u^{-1/2}A_vB_u^{-1/2}\right)B_u^{1/2}.
\]
Define the matrix
\begin{equation}\label{eq:overview-K}
 K_{u,v}\coloneqq\left(I+\ii B_u^{-1/2}A_vB_u^{-1/2}\right)^{-1},
\end{equation}
so that $D_{u,v}^{-1}=B_u^{-1/2}K_{u,v}B_u^{-1/2}$. Since $B_u^{-1/2}A_vB_u^{-1/2}$ is Hermitian, each of its eigenvalues $x$ gives an eigenvalue $(1+\ii x)^{-1}$ of $K_{u,v}$, with $|(1+\ii x)^{-1}|\le1$. Thus, $\norm{K_{u,v}}\le1$ for all $u,v\in[0,1]$ and $s>0$.

In Lemma~\ref{lem:res}, we show how to construct a block encoding of $K_{u,v}$ with constant normalization using $\Ot(1/s)$ queries for $0<s\le1$. The main idea is to introduce the Hermitian matrix
\[
 \mathcal H_{u,v}=\begin{pmatrix}A_v&u\rho\\u\rho&0\end{pmatrix}.
\]
The inverse of $sI+\ii\mathcal H_{u,v}$ contains $D_{u,v}^{-1}$ in its upper-left block, since the Schur complement of its lower-right block $sI$ is $D_{u,v}$. We show that an appropriate combination of the four blocks of $s(sI+\ii\mathcal H_{u,v})^{-1}$ gives a constant-normalization block encoding of $K_{u,v}$. Importantly, we do not need to implement the three factors in $K_{u,v}=B_u^{1/2}D_{u,v}^{-1}B_u^{1/2}$ separately, which could introduce a normalization that grows as $s$ decreases.

\paragraph{Preparing the states on which $K_{u,v}$ is evaluated.}
Having obtained a block encoding of $K_{u,v}$ with constant normalization, we must now explain how to estimate $\Tr[\rho D_{1,v}^{-1}]$ and $\Tr[\rho^2D_{u,v}^{-1}]$ in the path formula~\eqref{eq:overview-path}. By substituting $D_{u,v}^{-1}=B_u^{-1/2}K_{u,v}B_u^{-1/2}$ and using cyclicity of the trace, we obtain
\begin{align*}
 \Tr[\rho D_{1,v}^{-1}]&=\Tr[B_1^{-1/2}\rho B_1^{-1/2}K_{1,v}],\\
 \frac{u^2}{s}\Tr[\rho^2 D_{u,v}^{-1}]&=\Tr\left[\frac{\rho^2}{\rho^2+h^2I}K_{u,v}\right],\qquad h\coloneqq s/u.
\end{align*}
For the second identity, observe that $B_u=(u^2/s)(\rho^2+h^2I)$ and that $B_u$ commutes with $\rho$. These identities show that the two traces can be written as expectation values of $K_{u,v}$ if we can prepare suitable transformations of the purification $\ket{\psi_\rho}$.

To describe these transformations, define the vector
\begin{equation}\label{eq:overview-filter}
 \ket{w_h}\coloneqq\big((\rho^2+h^2I)^{-1/4}\otimes I_{E_\rho}\big)\ket{\psi_\rho},\qquad h>0.
\end{equation}
The vector $\ket{w_h}$ need not have unit norm. Using the fact that $\Tr_{E_\rho}\ket{\psi_\rho}\!\bra{\psi_\rho}=\rho$, we find that its reduced operator on $S$ is
\begin{equation}\label{eq:overview-marginal}
 \Tr_{E_\rho}\ket{w_h}\!\bra{w_h}
 =\rho(\rho^2+h^2I)^{-1/2}
 =g_h(\rho),\qquad
 g_h(x)\coloneqq\frac{x}{\sqrt{x^2+h^2}}.
\end{equation}
In particular, the squared norm of $\ket{w_h}$ is
\[
 \norm{\ket{w_h}}^2=\Tr[g_h(\rho)]
 =\sum_{j=1}^d\frac{\lambda_j(\rho)}{\sqrt{\lambda_j(\rho)^2+h^2}}.
\]
We denote this quantity by $\mathcal R_h(\rho)$. Notice that $\lambda_j(\rho)/\sqrt{\lambda_j(\rho)^2+h^2}\le\min\{1,\lambda_j(\rho)/h\}$. Using the first bound for $j\le r$ and the second for $j>r$, and using the approximate-rank definition~\eqref{eq:approx-rank} with $r_{c\eps}(\rho)\le r$, we obtain
\begin{equation}\label{eq:overview-effective-tail}
 \mathcal R_h(\rho)\le r+\frac1h\sum_{j>r}\lambda_j(\rho)
 \le r+\frac{c\eps}{h}.
\end{equation}
By~\eqref{eq:overview-effective-tail}, at $h=c\eps/r$, the squared norm of $\ket{w_h}$ is at most $2r$, regardless of the exact rank of $\rho$. Even if $h$ is smaller than $c\eps/r$ by a polylogarithmic factor, the squared norm remains $\Ot(r)$. This is the point at which the approximate rank enters our construction.

To see why this bound is useful, suppose that $R$ is a known upper bound on $\mathcal R_h(\rho)$ for all the values of $h$ used by the algorithm. Instead of attempting to prepare the generally unnormalized vector $\ket{w_h}$, we seek a unitary whose projection onto a designated success subspace prepares the vector
\begin{equation}\label{eq:overview-f}
 \ket{f_h}\coloneqq\frac{\ket{w_h}}{\sqrt{64R}}.
\end{equation}
Since $\norm{\ket{f_h}}^2\le1/64$, it can be the successful component of a normalized quantum state. Moreover, the factor $1/\sqrt{64R}$ is known to us, which will allow us to recover the value of the trace from the corresponding expectation value. Indeed, since the reduced operator of $\ket{f_h}$ on $S$ equals $g_h(\rho)/(64R)$, the identity $g_h(\rho)^2=\rho^2(\rho^2+h^2I)^{-1}$ gives
\begin{equation}\label{eq:overview-p}
 \frac{u^2}{s}\Tr[\rho^2 D_{u,v}^{-1}]
 =64R\bra{f_h}(g_h(\rho)K_{u,v}\otimes I_{E_\rho})\ket{f_h}.
\end{equation}
Similarly, defining $p_s(x)=\sqrt{s}/(x^2+s^2)^{1/4}$ and $\ket{z_s}=(p_s(\rho)\otimes I_{E_\rho})\ket{f_s}$, we have $\ket{z_s}=(B_1^{-1/2}\otimes I_{E_\rho})\ket{\psi_\rho}/\sqrt{64R}$. Consequently,
\begin{equation}\label{eq:overview-e}
 \Tr[\rho D_{1,v}^{-1}]=64R\bra{z_s}(K_{1,v}\otimes I_{E_\rho})\ket{z_s}.
\end{equation}
Since $\norm{g_h(\rho)},\norm{p_s(\rho)}\le1$ and the corresponding scalar functions have definite parity, we can approximate these operators at constant normalization using QSVT. We have therefore reduced the estimation of the two traces in the expression for $L(s)$ to estimating matrix elements of operators of constant normalization on vectors of norm at most one, followed by multiplication by the known factor $64R$. This is the normalization we sought to obtain in place of the factor $1/s$ in~\eqref{eq:overview-direct}.

We next explain why preparing $\ket{f_h}$ does not introduce a new polynomial factor in the query complexity. A direct application of QSVT to prepare $\ket{f_h}$ would require implementing the function
\begin{equation}\label{eq:overview-qh}
 x\longmapsto\frac{(x^2+h^2)^{-1/4}}{\sqrt{64R}}.
\end{equation}
Although $\norm{\ket{f_h}}\le1/8$, the maximum of this function on $[-1,1]$ equals $1/\sqrt{64Rh}$, which can be larger than one when $h$ is small. Thus, the bound on the norm of $\ket{f_h}$ alone does not ensure that this function can be implemented as a normalization-one block encoding.

To overcome this difficulty, we begin at $h_0=1/R$, where the function in~\eqref{eq:overview-qh} is bounded by $1/8$ and can be implemented directly. Suppose that we have already constructed a preparation unitary for $\ket{f_k}$ at a scale $k$, and would like to prepare $\ket{f_t}$ at a smaller scale $t\le k$. The functions defining these two vectors are related by the identity
\begin{equation}\label{eq:overview-transition}
 \big(m_{t,k}(\rho)\otimes I_{E_\rho}\big)\ket{f_k}
 =\sqrt{\frac tk}\ket{f_t},\qquad
 m_{t,k}(x)\coloneqq\left(\frac{1+x^2/k^2}{1+x^2/t^2}\right)^{1/4}.
\end{equation}
Since $t\le k$, we have $0<m_{t,k}(x)\le1$ for real $x$, so the function $m_{t,k}$ can be implemented by QSVT. After applying it to the successful component $\ket{f_k}$, the resulting successful component is $\sqrt{t/k}\ket{f_t}$. To recover $\ket{f_t}$ with its prescribed normalization, we use uniform singular value amplification~\cite{QSVT} to multiply the successful component by $\sqrt{k/t}$, up to a prescribed error. This amplification is possible because the desired output vector satisfies $\norm{\ket{f_t}}\le1/8$.

We repeat this procedure while decreasing the scale from $h_0$ to the desired value $h$. Let $C(h)$ denote the query cost of preparing $\ket{f_h}$. Consider a transition from scale $k$ to scale $t$ with $k/t=b>1$. Implementing the block encoding associated with $m_{t,k}(\rho)$ requires $\Ot(1/t)$ queries, and the subsequent amplification uses the preceding preparation circuit and this block encoding $\Ot(\sqrt b)$ times. Thus, ignoring polylogarithmic factors for the moment, the query cost satisfies a recurrence of the form
\[
 C(t)\lesssim\sqrt b\left(C(k)+\frac1t\right).
\]
Multiplying both sides by $t$ and using $t=k/b$, we obtain
\[
 tC(t)\lesssim\frac1{\sqrt b}\,kC(k)+\sqrt b.
\]
The important observation is that the coefficient of $kC(k)$ decreases as $b$ increases. In Lemma~\ref{lem:filter}, we make this argument precise by accounting for the polylogarithmic factors and choosing $b$ sufficiently large to ensure a geometric contraction in the recurrence. This allows us to prepare $\ket{f_h}$ using $\Ot(1/h)$ queries for $0<h\le1$, provided that the required bound on $\mathcal R_h(\rho)$ holds. Thus, the preparation of $\ket{f_h}$ retains the same dependence on the scale as the construction of the block encoding of $K_{u,v}$.

\paragraph{Determining the integration scales.}
Recall from~\eqref{eq:overview-effective-tail} that, if $r_{c\eps}(X)\le r$, then $\mathcal R_h(X)\le r+c\eps/h$. In particular, choosing $a=c\eps/r$ gives $\mathcal R_a(X)\le2r$. In Appendix~\ref{sec:screen}, we show how to use this fact to select one of the two input states using $\Ot(r/\eps)$ queries. With probability at least $23/24$, the selected state, which we henceforth denote by $\rho$, satisfies $\mathcal R_a(\rho)\le10r$. We do not need to determine whether $r_{c\eps}(\rho)\le r$ itself: the bound on $\mathcal R_a(\rho)$ suffices for the estimation algorithm. If we are already given which input satisfies the one-sided approximate-rank promise, we can skip the selection procedure, because that input satisfies the stronger bound $\mathcal R_a(\rho)\le2r$.

Let us now see how $\mathcal R_a(\rho)\le10r$ allows us to determine how far towards $s=0$ we need to integrate in~\eqref{eq:overview-ratio}. Let $\rho_{\ge a}$ contain the eigenvalues of $\rho$ that are at least $a$, and let $\rho_{<a}=\rho-\rho_{\ge a}$. Every eigenvalue $\lambda_j(\rho)\ge a$ satisfies $g_a(\lambda_j(\rho))\ge1/\sqrt2$, and every eigenvalue $\lambda_j(\rho)<a$ satisfies $\lambda_j(\rho)\le\sqrt2a\,g_a(\lambda_j(\rho))$. Summing over the corresponding eigenvalues gives
\begin{equation}\label{eq:overview-split}
 \rank\rho_{\ge a}\le\sqrt2\mathcal R_a(\rho)\le10\sqrt2r,\qquad
 \Tr[\rho_{<a}]\le\sqrt2a\mathcal R_a(\rho)\le10\sqrt2ra.
\end{equation}
Recall from~\eqref{eq:overview-L} that $L(s)$ is the change in the logarithm of the modulus of a determinant when we add $\rho/2$ to $A_0=-\sigma/2$. In Section~\ref{sec:cutoff}, we bound the change due to $\rho_{\ge a}/2$ using its rank and the change due to $\rho_{<a}/2$ using its trace. For $c=1/10$, we obtain a known dyadic cutoff $s_*$ satisfying
\[
 \int_0^{s_*}|L(s)|\,\mathrm ds<7\eps/6,
 \qquad s_*^{-1}=\Ot(r/\eps).
\]
The integral over $[0,s_*]$ is multiplied by $2/\pi$ in~\eqref{eq:overview-ratio}, so omitting it introduces an error smaller than $\eps$ in $T(\rho,\sigma)$, leaving sufficient room for the estimation errors below. We also show that $\mathcal R_h(\rho)\le R$ for every $h\ge s_*$, where $R=\Ot(r)$ is a known parameter. We can therefore use this value of $R$ to prepare $\ket{f_h}$ at each scale required by the estimation algorithm. Neither $\rho_{\ge a}$ nor $\rho_{<a}$ needs to be constructed.

\paragraph{Obtaining the joint query bound.}
We can now explain how the preceding constructions give the dependence on $r$ and $\eps$ claimed in Theorem~\ref{thm:main}. Having determined the cutoff $s_*$, it remains to estimate the integral of $L(s)$ over $[s_*,\infty)$. As we show in Section~\ref{sec:algorithm}, the integral over $[1,\infty)$ can be estimated separately using $\Ot(1/\eps)$ queries. The main challenge is therefore to estimate the integral over $[s_*,1]$. To this end, we partition $[s_*,1]$ into $N=\log_2(1/s_*)$ intervals of the form $[q,2q]$, where $N=O(\log(2r/\eps))$, and estimate the contribution from each interval separately.

Consider one of these intervals. By changing variables from $s$ to $t=s/q$, its contribution to the integral in~\eqref{eq:overview-ratio} is
\begin{equation}\label{eq:overview-band}
 \int_q^{2q}L(s)\,\mathrm ds=q\int_1^2 L(qt)\,\mathrm dt.
\end{equation}
Recall the path formula~\eqref{eq:overview-path} and the corresponding matrix elements in~\eqref{eq:overview-p} and~\eqref{eq:overview-e}, each with the known factor $64R$. In Section~\ref{sec:algorithm}, we show how to combine these expressions with~\eqref{eq:overview-band} so that the integral over $[q,2q]$ can be written, up to a prescribed numerical error, as a sum of a constant number of terms of the form
\[
 \alpha_q\Rea\bra{0}V_q\ket{0},
 \qquad |\alpha_q|=\Ot(qR),
\]
where $V_q$ is a unitary that uses $\Ot(1/q)$ queries to the input state-preparation unitaries and $\alpha_q$ is known. The unitary $V_q$ incorporates the integration over the parameters by evaluating the corresponding circuits on a coherent superposition of points of a finite integration grid. Since the input-independent gates are not counted as queries in our model, the grid does not introduce a multiplicative factor in the query complexity.

The factor of $q$ in $\alpha_q$ comes from the length of the interval $[q,2q]$ in~\eqref{eq:overview-band}, whereas the factor of $R$ comes from the normalization of $\ket{f_h}$. Since $|\bra{0}V_q\ket{0}|\le1$, amplitude estimation can estimate the contribution $\alpha_q\Rea\bra{0}V_q\ket{0}$ to additive error of order $\eps/N$ with $\Ot(1+qR/\eps)$ calls to $V_q$ and its inverse and controlled versions. Each of these calls uses $\Ot(1/q)$ queries. Consequently, the query cost of estimating the contribution of the interval $[q,2q]$ is
\[
 \widetilde O\left(\frac1q\left(1+\frac{qR}{\eps}\right)\right)
 =\widetilde O\left(\frac1q+\frac R\eps\right).
\]
The important point is that the factor of $q$ in the length of the interval cancels the factor of $1/q$ in the cost of implementing the unitary when accounting for the precision of amplitude estimation. Since $q\ge s_*$, $s_*^{-1}=\Ot(r/\eps)$, and $R=\Ot(r)$, the query cost on each interval is $\Ot(r/\eps)$. Summing over the $N=O(\log(2r/\eps))$ intervals and including the costs of selecting the state and estimating the integral over $[1,\infty)$ gives the desired query complexity of $\Ot(r/\eps)$.

This explains why we call our technique \emph{multiscale spectral perturbation}. Rather than directly estimating a function of the spectrum of $(\rho-\sigma)/2$, we estimate how the spectrum of $-\sigma/2$ changes when we add $\rho/2$ to it. We study this change at different scales by estimating the contribution of each interval $[q,2q]$ to the integral in~\eqref{eq:overview-ratio}. The key observation is that the width $q$ of each interval compensates for the query cost $\Ot(1/q)$ of implementing the corresponding estimation circuit, as seen in~\eqref{eq:overview-band}. This is what allows us to achieve a query complexity that is linear in $1/\eps$, up to polylogarithmic factors.

\paragraph{The algorithm.}
We summarize the preceding construction in Algorithm~\ref{alg:trace-distance}. The selection of the input state is justified in Appendix~\ref{sec:screen}. After selecting the state $\rho$, the algorithm estimates $T(\rho,\sigma)$ through the integral representation in~\eqref{eq:overview-ratio}. To describe the quantities estimated in the algorithm, recall the path representation in~\eqref{eq:overview-path} and define
\[
 E_s(v)\coloneqq\frac12\Rea\left(\ii\Tr[\rho D_{1,v}^{-1}]\right),
 \qquad
 P_s(u,v)\coloneqq\frac{u^2}{s}\Rea\Tr[\rho^2D_{u,v}^{-1}].
\]
With this notation, the path representation becomes
\[
 L(s)=\int_0^1 E_s(v)\,\mathrm dv-2\int_0^1\big(P_s(u,1)-P_s(u,0)\big)\frac{\mathrm du}{u}.
\]
After substituting $u=e^{-z}$ and truncating the integral at a suitable value $Z$, the contribution of each interval $[q,2q]$ can be estimated using three averages, over $s\in[q,2q]$ and either $v\in[0,1]$ or $z\in[0,Z]$. The corresponding circuits are constructed in Sections~\ref{sec:readout} and~\ref{sec:average}, and the accuracy required for each estimate is specified in Section~\ref{sec:cost}.

\begin{algorithm}[H]
\caption{Trace distance estimation}\label{alg:trace-distance}
\begin{algorithmic}[1]
\Require Purified quantum query access to $\rho,\sigma$; precision $0<\eps\le1/4$; integer $r$ with $r_{\min,c\eps}(\rho,\sigma)\le r$, where $c=1/10$.
\Ensure An estimate $\widehat T$ of $T(\rho,\sigma)$ satisfying~\eqref{eq:guarantee}.
\State Set $a\gets c\eps/r$ and $R_0\gets 2r$.
\State Screen each input with parameters $a,R_0$ and failure probability $1/48$ (Appendix~\ref{sec:screen}).\label{line:screen}
\If{neither state is accepted}
    \State \Return $0$.
\EndIf
\State Relabel an accepted state as $\rho$ and the other state as $\sigma$.
\State Set $M_0\gets\log(100/a)$, $N\gets\lceil\log_2(100M_0/a)\rceil$, and $s_*\gets2^{-N}$.\label{line:cutoffs}
\State Set $R\gets\lceil10ra/s_*\rceil$, $u_*\gets s_*\eps/100$, and $Z\gets\log(1/u_*)$.
\State Estimate $J_\infty=\int_1^\infty L(s)\,\mathrm ds$ to error at most $\eps/16$ using~\eqref{eq:tail-readout}, obtaining $\widehat J_\infty$.\label{line:tail}
\For{$j=1,\ldots,N$}\label{line:dyadic}
    \State Set $q\gets2^{-j}$.
    \State Construct the three averaged scalar circuits for $E_s(v)$, $P_s(e^{-z},1)$, and $P_s(e^{-z},0)$ over the grids for $(s,v)$ and $(s,z)$, using~\eqref{eq:mesh} and~\eqref{eq:delta-grid}.
    \State Use amplitude estimation with accuracy~\eqref{eq:xi} on the three circuits, and combine the estimates with the coefficients in~\eqref{eq:interval} to obtain $\widehat I_q$.
\EndFor
\State \Return $\widehat T\gets\tfrac12+\tfrac2\pi(\widehat J_\infty+\sum_{j=1}^N\widehat I_{2^{-j}})$.\label{line:return}
\end{algorithmic}
\end{algorithm}

For line~\ref{line:tail} and the estimates in the loop beginning at line~\ref{line:dyadic}, we reduce the failure probability of each individual amplitude estimation to $1/(12(3N+3))$ by taking medians, as specified in Section~\ref{sec:cost}. The interval $[0,s_*)$ is not estimated, since its contribution to the integral is bounded by~\eqref{eq:small-s}. In particular, the procedure never computes a determinant or constructs a low-rank approximation to either input state.

\paragraph{Matching lower bound.}
The lower bound in Theorem~\ref{thm:main} follows from Wang's lower bound~\eqref{eq:prior-lb}. As explained in Section~\ref{sec:intro}, choosing $d=r$ gives hard instances $(\rho,I/r)$ in which both states have rank at most $r$. These instances satisfy each of the three promises in Table~\ref{tab:bounds}. For bounded $r$, we establish the $\Omega(1/\eps)$ query lower bound in Section~\ref{sec:lower} by comparing two nearby pure-state preparation oracles. Together with our upper bound, these lower bounds establish the optimal joint dependence on $r$ and $\eps$, up to polylogarithmic factors, even under the weaker one-sided approximate-rank promise.

\subsection{Proof overview of the binary quantum decision-value theorem}\label{sec:overview-decision}
We now explain why the algorithm of Theorem~\ref{thm:main} suffices for all the losses in~\eqref{eq:loss}, and how we prove optimality for each of them. The two directions require different reductions.

\paragraph{Reducing decision-value estimation to trace distance estimation.}
Recall from~\eqref{eq:conditional-errors} that $x_M=\Tr[(I-M)\rho]$ and $y_M=\Tr[M\sigma]$ are the two conditional error probabilities associated with the measurement $\{M,I-M\}$. For $a,b\ge0$, consider first the single affine objective $ax_M+by_M$. Substituting the definitions of the two errors gives $ax_M+by_M=a-\Tr[M(a\rho-b\sigma)]$. The largest possible value of the trace on the right is the sum of the positive eigenvalues of $a\rho-b\sigma$, attained by taking $M$ to be the projector onto its positive eigenspace. Since $\Tr[a\rho-b\sigma]=a-b$, this gives the weighted Helstrom identity
\begin{equation}\label{eq:overview-weighted}
 \min_M(ax_M+by_M)=\frac{a+b-\norm{a\rho-b\sigma}_1}{2},
\end{equation}
where the minimum is over $0\preceq M\preceq I$. We therefore need to estimate a weighted trace norm rather than find the projector.

Suppose first that $a,b\in[0,1]$. Consider the density operators $\rho'=a\rho\oplus(1-a)$ and $\sigma'=b\sigma\oplus(1-b)$, where the two scalar blocks act on the same new basis vector. Since $\rho'-\sigma'=(a\rho-b\sigma)\oplus(b-a)$, the trace norm of this difference is the sum of the trace norms of its two blocks. Consequently,
\begin{equation}\label{eq:overview-weighted-distance}
 2T(\rho',\sigma')=\norm{a\rho-b\sigma}_1+|a-b|.
\end{equation}
For larger coefficients we divide $a,b$ by a known common constant and multiply back after estimating the trace distance. We show in Lemma~\ref{lem:weighted} that purification oracles for these states require only a constant number of calls to the original oracles. Moreover, if $r_\eta(\rho)\le r$, the first $r$ eigenvalues of $a\rho$, together with the scalar block, contain at least $1-\eta$ of the trace of $\rho'$. Thus $r_\eta(\rho')\le r+1$. The same argument applies to $\sigma$. This is why the reduction in~\eqref{eq:overview-weighted-distance} preserves the one-sided approximate-rank promise up to adding one to $r$.

Next consider a maximum of affine losses as in~\eqref{eq:loss}. Let $\Delta_k$ be the probability simplex on $k$ elements. Taking the maximum of the $k$ affine functions is equivalent to maximizing their weighted average over $p\in\Delta_k$. Write $a_p=\sum_jp_ja_j$, $b_p=\sum_jp_jb_j$, and $c_p=\sum_jp_jc_j$. Since the objective is affine in the measurement and in $p$, the minimax theorem permits interchanging the two optimizations. With~\eqref{eq:overview-weighted}, we obtain
\begin{equation}\label{eq:overview-minimax}
 V_\ell(\rho,\sigma)=\max_{p\in\Delta_k}
 \left[c_p+\frac{a_p+b_p-\norm{a_p\rho-b_p\sigma}_1}{2}\right].
\end{equation}
For each $p$, the expression in brackets is the minimum over $M$ of an affine function of $p$, and hence it is concave in $p$. Moreover, its Lipschitz constant depends only on the coefficients of the fixed loss function $\ell$, and not on the input states, their dimension, $r$, or $\eps$. By~\eqref{eq:overview-weighted-distance}, we can estimate its value at any $p$ using a trace distance estimator.

It remains to explain how many such evaluations we need. A uniform grid on the simplex would introduce a polynomial dependence on $1/\eps$. Instead, we use concavity. For an interval, one can compare the function at its two trisection points and discard the outer third on the side with the smaller estimated value. Since the values are estimated rather than exact, it is possible that this discards a maximizer. However, at the first iteration in which this happens, concavity implies that the value at one of the two trisection points is within a constant multiple of the evaluation error of the global maximum. Thus it suffices to keep the best estimate from \emph{all} the iterations, not only from the final interval. This observation prevents the errors from accumulating over the logarithmically many iterations.

For a simplex, we first fix the first coordinate and maximize over the remaining coordinates, which gives an optimization problem over a smaller simplex. The resulting optimal value is concave in the first coordinate, so we can apply the same interval procedure recursively. We make this argument precise in Lemma~\ref{lem:concave}, where we show that $O_k(\log^{k-1}(1/\eps))$ evaluations suffice, each with additive error at most $\eps/4^{k-1}$. Since $k$ is fixed, each evaluation requires an accuracy that differs from $\eps$ by only a constant factor. This is important because it allows us to retain the one-sided approximate-rank promise $r_{\min,c_\ell\eps}(\rho,\sigma)\le r$ without requiring a smaller spectral tail that depends on additional logarithmic factors. Thus, each evaluation can be performed using $\Ot(r/\eps)$ queries by Theorem~\ref{thm:main}. Since the number of evaluations is polylogarithmic in $1/\eps$, the total query complexity remains $\Ot(r/\eps)$, as claimed in~\eqref{eq:decision-informal}.

\paragraph{Reducing trace distance estimation to decision-value estimation.}
The upper-bound reduction shows that none of the estimation problems associated with the losses in~\eqref{eq:loss} is harder than trace distance estimation, up to polylogarithmic factors. To establish optimality, however, we must also show that none of the nontrivial estimation problems is easier than trace distance estimation, in the worst case. The distinction between trivial and nontrivial losses is important here. For example, if $\ell(x,y)=x$, then taking $M=I$ always gives zero loss, regardless of the input states. To characterize such losses, recall from~\eqref{eq:endpoint-loss} that $\ell_{\rm orth}=\ell(0,0)$ and $\ell_{\rm same}=\min_{0\le x\le1}\ell(x,1-x)$. By monotonicity, $\ell(x_M,y_M)\ge\ell_{\rm orth}$ for every measurement. On the other hand, by considering measurements of the form $M=(1-x)I$, we obtain
\[
 \ell_{\rm orth}\le V_\ell(\rho,\sigma)\le\ell_{\rm same}.
\]
If these two numbers are equal, then the decision value is independent of the input states and can therefore be determined without making any queries. We henceforth consider the case $\ell_{\rm same}>\ell_{\rm orth}$.

Our goal is to construct two new density operators $\rho'$ and $\sigma'$ from the original density operators $\rho$ and $\sigma$ such that their decision value satisfies $V_\ell(\rho',\sigma')=A_\ell-B_\ell T(\rho,\sigma)$, where $A_\ell$ and $B_\ell>0$ are known constants depending only on $\ell$. If we can construct such states using a constant number of queries to the original preparation oracles, then any algorithm for estimating their decision value can be used to estimate $T(\rho,\sigma)$. To understand how we construct these states, recall that the loss depends on two error probabilities, $x$ and $y$. Instead of controlling these two probabilities individually, we seek to control their weighted sum $ax+by$, while allowing the individual probabilities to vary. For fixed positive coefficients $a$ and $b$, define
\begin{equation}\label{eq:overview-g}
 g(s)=\min_{x,y\ge0:\,ax+by=s}\ell(x,y),
\end{equation}
where we extend $\ell$ to the nonnegative quadrant using the same affine functions as in~\eqref{eq:loss}. In other words, $g(s)$ is the smallest loss that can be achieved when the weighted sum of the two errors is fixed at $s$. Our strategy is to construct the states $\rho'$ and $\sigma'$ so that the smallest achievable weighted sum is an affine function of $T(\rho,\sigma)$, and so that the corresponding minimum loss $g(s)$ is attainable. If $g$ is also affine over the relevant interval, then the desired relation between $V_\ell(\rho',\sigma')$ and $T(\rho,\sigma)$ follows.

The first step is therefore to identify an interval on which $g$ is affine with strictly positive slope. In Lemma~\ref{lem:support}, we show that, for every nontrivial loss $\ell$, there exist positive constants $a,b,s_0,w$, and $\kappa$, depending only on $\ell$, such that
\[
 g(s)=g(s_0)+\kappa(s-s_0),\qquad s\in[s_0,s_0+w].
\]
The idea behind the proof is to examine the boundary of a sublevel set of $\ell$ and construct a supporting line $ax+by=s_0$ that touches this boundary at a point with both coordinates positive. The piecewise-affine structure of $\ell$ then allows us to identify the desired interval. Moreover, we show that $s_0+w<\min\{a,b\}$ and that, for every $s$ in this interval, there exists a minimizing pair in~\eqref{eq:overview-g} satisfying $ax,by\ge w/2$. These additional properties will allow us to construct valid density operators for which the minimum loss $g(s)$ is attainable.

To arrange the desired error sum, we first symmetrize the hard instance by defining
\[
 \bar\rho=(\rho\oplus\sigma)/2,\qquad \bar\sigma=(\sigma\oplus\rho)/2.
\]
Their trace distance is still $T(\rho,\sigma)$, and an optimal measurement for equal-prior discrimination can now be chosen with both conditional errors equal to $e=(1-T(\rho,\sigma))/2$. Indeed, if $M$ is an optimal measurement on the original states, take $M\oplus(I-M)$ on the enlarged space. The two errors then both equal the average of the original two errors.

We embed these states into a larger system with three orthogonal flag states $\ket c,\ket{f_0},\ket{f_1}$. The states in Lemma~\ref{lem:reverse} are
\begin{align*}
 \rho'&=\frac wa\bar\rho+\frac{s_0}{a}\ket c\!\bra c+
 \left(1-\frac{s_0+w}{a}\right)\ket{f_0}\!\bra{f_0},\\
 \sigma'&=\frac wb\bar\sigma+\frac{s_0}{b}\ket c\!\bra c+
 \left(1-\frac{s_0+w}{b}\right)\ket{f_1}\!\bra{f_1}.
\end{align*}
The terms in each state act on mutually orthogonal subspaces. The weights $w/a$ and $w/b$ make the contribution of the subspace on which $\bar\rho$ and $\bar\sigma$ are defined to $ax+by$ equal to $w$ times the sum of its two conditional errors. The common flag $\ket c$ contributes exactly $s_0$ to $ax+by$, regardless of the decision made on that flag. The two flag states $\ket{f_0}$ and $\ket{f_1}$ contribute no error if they are identified correctly. It follows that every measurement satisfies
\[
 ax+by\ge s_0+w(1-T(\rho,\sigma)).
\]
Moreover, using the symmetric optimal measurement on the subspace on which $\bar\rho$ and $\bar\sigma$ are defined, identifying the flag states $\ket{f_0}$ and $\ket{f_1}$ perfectly, and deciding at random on the common flag yields the whole segment
\begin{equation}\label{eq:overview-attainable}
 ax=we+s_0t,\qquad by=we+s_0(1-t),\qquad 0\le t\le1.
\end{equation}
Let $s=s_0+2we$. The pairs in~\eqref{eq:overview-attainable} are precisely the nonnegative pairs with $ax+by=s$ and $ax,by\ge we$. Since $we\le w/2$, the minimizing pair guaranteed by Lemma~\ref{lem:support} belongs to this segment. Thus the lower bound $g(s)$ on the loss is attained. Using the affine dependence of $g$ on this interval gives
\begin{equation}\label{eq:overview-reverse-affine}
 V_\ell(\rho',\sigma')=g(s_0)+\kappa w(1-T(\rho,\sigma)).
\end{equation}
This is the desired reverse reduction, with $B_\ell=\kappa w>0$.

The purification oracles of $\rho',\sigma'$ are obtained from those of $\rho,\sigma$ using known flag rotations and controlled preparations, as detailed in Lemma~\ref{lem:reverse}. Neither the optimal measurement operator on the subspace on which $\bar\rho$ and $\bar\sigma$ are defined nor the minimizing pair for $g(s)$ needs to be computed to construct these oracles. On the hard trace distance instances of Section~\ref{sec:lower}, both states have rank at most $r$, so the new states have rank at most $2r+2$. Estimating their decision value to error $B_\ell\eps$ then gives an estimate of the original trace distance to error $\eps$. Because $B_\ell$ is a fixed positive constant, the existing lower bound transfers up to constant factors in the rank and precision. For bounded ranks we use rank-one states that interpolate between identical and orthogonal states; the different endpoint losses imply a precision lower bound by the hybrid argument of Section~\ref{sec:reverse}. This gives the lower bound in~\eqref{eq:decision-informal} for every nontrivial fixed loss, without requiring a separate hard instance for each operational quantity.

\subsection{Applications to distinguishability measures and related quantities}\label{sec:applications}
Having established the optimal query complexity of estimating binary quantum decision values, we now illustrate the generality of Theorem~\ref{thm:decision} by recovering the results in Table~\ref{tab:decisions}. For each quantity, it suffices to identify an appropriate loss function $\ell$ in~\eqref{eq:loss}, establish its nontriviality, and relate the quantity to $V_\ell(\rho,\sigma)$. In this way, we obtain the optimal worst-case query complexity of $\widetilde\Theta(r/\eps)$ for additive-error estimation of each quantity under the one-sided approximate-rank promise, with its additional parameters held fixed.

\paragraph{Asymmetric quantum hypothesis testing.}
For a fixed $0<\alpha<1$, the optimal type-II error subject to type-I error at most $\alpha$ is
\begin{equation}\label{eq:beta}
 \beta_\alpha(\rho,\sigma)\coloneqq
 \min_{0\preceq M\preceq I:\,\Tr[M\rho]\ge1-\alpha}\Tr[M\sigma].
\end{equation}
In the notation of~\eqref{eq:conditional-errors}, the constraint is $x_M\le\alpha$ and the objective is $y_M$. We express this constrained minimization as a loss of the form~\eqref{eq:loss}. For any fixed $\lambda\ge1/\alpha$,
\begin{equation}\label{eq:penalty}
 \beta_\alpha(\rho,\sigma)=\min_{0\preceq M\preceq I}\{y_M+\lambda(x_M-\alpha)_+\},
\end{equation}
where $z_+=\max\{z,0\}$. To verify the identity, observe that for feasible measurements the penalty vanishes, so the right-hand side is at most $\beta_\alpha$. For any infeasible measurement, write $x=x_M>\alpha$, $y=y_M$ and set $t=(x-\alpha)/x$. The operator $M'=(1-t)M+tI$ has $x_{M'}=(1-t)x=\alpha$ and $y_{M'}=y+t(1-y)\le y+(x-\alpha)/\alpha$. This operator has type-II error no larger than the penalized value of $M$. Therefore $\beta_\alpha$ is at most every penalized value, proving the other inequality in~\eqref{eq:penalty}.

The loss in~\eqref{eq:penalty} can be written as $\ell(x,y)=\max\{y,y+\lambda x-\lambda\alpha\}$ and is therefore of the form~\eqref{eq:loss}. Moreover, $\ell_{\rm orth}=0$ and $\ell_{\rm same}=1-\alpha>0$, where the latter follows from~\eqref{eq:beta} by taking $\rho=\sigma$. Thus, Theorem~\ref{thm:decision} establishes the optimal query complexity of estimating $\beta_\alpha(\rho,\sigma)$ for every fixed $\alpha\in(0,1)$. This result concerns additive-error estimation of $\beta_\alpha(\rho,\sigma)$ itself, rather than of the hypothesis-testing relative entropy $-\log_2\beta_\alpha(\rho,\sigma)$.

\paragraph{Quantum hockey-stick divergence.}
For fixed $\gamma\ge1$, the quantum hockey-stick divergence is defined
by Sharma and Warsi~\cite{SW} as
\begin{equation}\label{eq:hockey}
 E_\gamma(\rho\Vert\sigma)\coloneqq\Tr[(\rho-\gamma\sigma)_+],
\end{equation}
where $H_+$ retains the positive eigenvalues of a Hermitian matrix $H$. As in the derivation of~\eqref{eq:overview-weighted}, this is the maximum of $\Tr[M(\rho-\gamma\sigma)]$ over $0\preceq M\preceq I$. Therefore,
\begin{equation}\label{eq:hockey-loss}
 E_\gamma(\rho\Vert\sigma)=1-\min_M(x_M+\gamma y_M).
\end{equation}
In particular, $E_1(\rho\Vert\sigma)=T(\rho,\sigma)$. The divergence in~\eqref{eq:hockey} is used in quantum differential privacy: the inequality $\Tr[M\rho]\le\gamma\Tr[M\sigma]+\delta$ for every operator $0\preceq M\preceq I$ is equivalent to $E_\gamma(\rho\Vert\sigma)\le\delta$~\cite{HRF,HT,NGW}. For a given pair of channel output states, our result thus estimates this directed privacy leakage, not a supremum over all possible neighboring inputs. For the loss $\ell(x,y)=x+\gamma y$, we have $\ell_{\rm orth}=0$ and $\ell_{\rm same}=1$ for every $\gamma\ge1$. Thus, the loss is nontrivial, and the identity in~\eqref{eq:hockey-loss} transfers the matching query upper and lower bounds of Theorem~\ref{thm:decision} to quantum hockey-stick divergence estimation for every fixed $\gamma\ge1$.

\paragraph{Bayesian, minimax, and robust discrimination.}
For prior $p\in(0,1)$ on $\rho$, the minimum of the Bayesian loss $\ell(x,y)=px+(1-p)y$ gives the optimal average discrimination error, and its complement gives the optimal guessing probability. For this loss, we have $\ell_{\rm orth}=0$ and $\ell_{\rm same}=\min\{p,1-p\}>0$. Similarly, for the minimax loss $\ell(x,y)=\max\{x,y\}$, we have $\ell_{\rm orth}=0$ and $\ell_{\rm same}=1/2$. More generally, if the prior is unknown but belongs to a fixed finite set $\{p_1,\ldots,p_k\}\subset(0,1)$, the robust discrimination error is obtained by minimizing the loss $\ell(x,y)=\max_{j\in[k]}\{p_jx+(1-p_j)y\}$. In this case, $\ell_{\rm orth}=0$ and $\ell_{\rm same}\ge\max_{j\in[k]}\min\{p_j,1-p_j\}>0$. Finally, the weighted trace norm $\norm{a\rho-b\sigma}_1$ is recovered from the loss $\ell(x,y)=ax+by$ using~\eqref{eq:overview-weighted}, for which $\ell_{\rm orth}=0$ and $\ell_{\rm same}=\min\{a,b\}>0$ whenever $a,b>0$. Thus, all these losses belong to the class in~\eqref{eq:loss} and satisfy $\ell_{\rm same}>\ell_{\rm orth}$. It follows from Theorem~\ref{thm:decision} that estimating each of the corresponding quantities has optimal query complexity $\widetilde\Theta(r/\eps)$ under the one-sided approximate-rank promise, with all additional parameters fixed.

\paragraph{Binary conditional min-entropy.}
Consider the classical--quantum state $\omega_{XB}=p\ket0\!\bra0\otimes\rho+(1-p)\ket1\!\bra1\otimes\sigma$ with fixed $p\in(0,1)$. The operational identity for conditional min-entropy~\cite{KRS} gives
\[
 H_{\min}(X|B)_\omega=-\log_2 p_{\rm guess}(X|B)_\omega,
 \qquad p_{\rm guess}(X|B)_\omega=1-V_\ell(\rho,\sigma)
\]
for $\ell(x,y)=px+(1-p)y$. To transfer additive-error bounds in both directions, note that $p_{\rm guess}\in[1/2,1]$ because one can always guess the more likely label. For $u,v\in[1/2,1]$ and $h,h'\in[0,1]$, the mean-value theorem gives
\begin{equation}\label{eq:minentropy-lipschitz}
 |\log_2 u-\log_2 v|\le\frac2{\log 2}|u-v|,
 \qquad |2^{-h}-2^{-h'}|\le(\log 2)|h-h'|.
\end{equation}
Clipping estimates to their respective intervals cannot increase their errors. These inequalities show that estimating the conditional min-entropy and estimating the Bayesian decision value reduce to one another with only constant-factor changes in accuracy. Hence the same upper and lower bounds apply under the one-sided approximate-rank promise on the two conditional states $\rho,\sigma$. We do not require a rank bound on the full classical--quantum state.

\paragraph{Organization.}
In Section~\ref{sec:prelim}, we formally state our two main results and describe the quantum primitives that we will use in their proofs. We then proceed with the proof of the query upper bound for trace distance estimation, following the approach described in Section~\ref{sec:overview-trace}. We begin in Section~\ref{sec:representation} by deriving an integral representation of the trace distance and expressing its integrand in terms of the normalized inverse. In Section~\ref{sec:inverse}, we show how to construct a block encoding of this inverse, and in Section~\ref{sec:filter}, we show how to prepare the filtered purifications on which we evaluate it. Having developed these circuits, we bring them together in Section~\ref{sec:algorithm} to estimate the trace distance and establish the query upper bound. In Section~\ref{sec:lower}, we establish the matching lower bound and obtain the corresponding results under the two exact-rank promises. Finally, we turn to binary quantum decision-value estimation in Section~\ref{sec:decision}, where we prove our second main result through reductions to and from trace distance estimation.

\section*{Use of AI tools}

The author formulated the research questions and developed the main algorithmic ideas. In particular, rather than directly estimating the trace norm of $(\rho-\sigma)/2$, the author proposed estimating how the spectrum of $-\sigma/2$ changes when we add $\rho/2$ to it. This led to the integral representation in~\eqref{eq:log-det-integral} and the idea of estimating the contribution from different integration scales separately, thereby exploiting the approximate rank of only one of the two input states. The algorithm and its mathematical analysis were developed through an iterative process in which the author proposed ideas and detailed proof sketches, used ChatGPT to explore and develop these ideas, and refined the arguments through multiple rounds of discussion and technical checks. ChatGPT was also used to assist in writing and revising the manuscript. Throughout this process, several technical errors were identified and corrected, and the author independently reviewed and checked the proofs multiple times. Responsibility for the final manuscript and its claims rests with the author.

\section*{Acknowledgments}

This work was supported by the U.S. Department of Energy, Office of Science, National Quantum Information Science Research Centers, Co-design Center for Quantum Advantage (C2QA) under contract number DE-SC0012704, and by the U.S. National Science Foundation National Quantum Virtual Laboratory (NQVL), Erasure Qubits and Dynamic Circuits for Quantum Advantage (ERASE), under grant number OSI-2435244.

\clearpage
\section{Preliminaries and main results}\label{sec:prelim}
Throughout, $\norm M$ denotes the operator norm of a matrix $M$, $\norm M_1$ denotes its trace norm, and $\norm{\ket x}$ denotes the Euclidean norm of a vector $\ket x$. For Hermitian matrices, we write $M\preceq N$ if $N-M$ is positive semidefinite. All logarithms are natural unless a base is specified.

\paragraph{Access model.}
We use the purified quantum query access model introduced in~\eqref{eq:access-intro}. In particular, the algorithm must work for every choice of purifications $\ket{\psi_\rho}$ and $\ket{\psi_\sigma}$ and every choice of the actions of $U_\rho$ and $U_\sigma$ away from the all-zero input, provided that~\eqref{eq:access-intro} holds. The algorithm is given the register layout, the dimension $d$, and the parameters $r$ and $\eps$. We count each application of $U_\rho$, $U_\rho^\dagger$, $U_\sigma$, $U_\sigma^\dagger$, or a controlled version of any of these unitaries as one query. Gates independent of the unknown oracles are not counted, and the query complexity is the maximum number of queries over all possible measurement outcomes. In particular, we make no assumption about access to the eigenbases of $\rho$ and $\sigma$ or to the complex conjugates of the oracles.

Recall the definition of $r_\eta(X)$ in~\eqref{eq:approx-rank}. The following characterization follows from the optimal trace-distance approximation formula of Ezzell, Holmes, and Coles~\cite[Eq.~(56)]{EHC}.
\begin{lemma}\label{lem:approx-meaning}
For every density operator $X$ and integer $1\le k\le d$,
\begin{equation}\label{eq:approx-equivalence}
 \min_{\omega:\,\rank\omega\le k}T(X,\omega)=\sum_{j>k}\lambda_j(X),
\end{equation}
where the minimum is taken over density operators $\omega$ on the same space as $X$.
\end{lemma}
\begin{proof}
Let $\omega$ be any density operator with $\rank\omega\le k$, and let $P$ be the projector onto its support. Consider the two-outcome measurement $\{P,I-P\}$. The probability of observing $I-P$ on $\omega$ is zero, whereas the probability of observing it on $X$ is $\Tr[(I-P)X]$. By the operational characterization of the trace distance, we obtain
\[
 T(X,\omega)\ge\Tr[(I-P)X]=1-\Tr[PX].
\]
To upper bound $\Tr[PX]$, let $\ket{x_j}$ denote an eigenvector of $X$ with eigenvalue $\lambda_j(X)$. Then
\[
 \Tr[PX]=\sum_{j=1}^d\lambda_j(X)\bra{x_j}P\ket{x_j}.
\]
Since $P$ is a projector with $\rank P\le k$, we have $0\le\bra{x_j}P\ket{x_j}\le1$ and $\sum_j\bra{x_j}P\ket{x_j}=\Tr[P]\le k$. The weighted sum is therefore at most $\sum_{j=1}^k\lambda_j(X)$, since the eigenvalues are arranged in nonincreasing order. This proves that $T(X,\omega)\ge\sum_{j>k}\lambda_j(X)$.

To attain this lower bound, choose $P$ to project onto the first $k$ eigenvectors of $X$, and set $m=\sum_{j>k}\lambda_j(X)$ and $\omega=PXP/(1-m)$. The denominator is positive since $k\ge1$ and $X$ is a density operator. In the eigenbasis of $X$, the eigenvalues of $\omega-X$ on the support of $P$ are $m\lambda_j(X)/(1-m)$, while those on the support of $I-P$ are $-\lambda_j(X)$. The positive eigenvalues sum to $m$ and the absolute values of the negative eigenvalues sum to $m$. Thus $T(X,\omega)=m$, as desired.
\end{proof}

We can now state the main result under the one-sided approximate-rank promise~\eqref{eq:min-approx}.
\begin{theorem}[Trace distance estimation under a one-sided approximate-rank promise]\label{thm:main}
There exists a universal constant $c>0$ such that the following holds. Let $0<\eps\le1/4$ and let $r\ge1$ be an integer. Given purified quantum query access to density operators $\rho$ and $\sigma$ satisfying
\begin{equation}\label{eq:promise}
 r_{\min,c\eps}(\rho,\sigma)=\min\{r_{c\eps}(\rho),r_{c\eps}(\sigma)\}\le r,
\end{equation}
and given $r$ and $\eps$, there is a quantum algorithm that outputs a real number $\widehat T$ satisfying
\begin{equation}\label{eq:guarantee}
 \Pr\big[|\widehat T-T(\rho,\sigma)|\le\eps\big]\ge2/3
\end{equation}
using $\Ot(r/\eps)$ queries. The algorithm is not given which state satisfies the one-sided approximate-rank promise, and the suppressed factors are polylogarithmic in $r$ and $1/\eps$, independently of the dimensions of the system and environment registers.

Moreover, let $Q_T(r,\eps)$ denote the optimal worst-case query complexity of this problem, with the worst case taken over all finite dimensions and valid input oracles satisfying~\eqref{eq:promise}. Then, for every integer $r\ge1$ and $0<\eps\le\eps_0$ for a universal constant $\eps_0>0$,
\begin{equation}\label{eq:optimal}
 Q_T(r,\eps)=\widetilde\Theta(r/\eps).
\end{equation}
\end{theorem}
We prove the upper bound with $c=1/10$; this constant is not optimized. If $r>d$, the promise holds trivially and the algorithm may use $d$ in place of $r$. We prove the upper bound in Sections~\ref{sec:representation}--\ref{sec:algorithm}, assuming the ordering supplied by Appendix~\ref{sec:screen}, and the lower bound in Section~\ref{sec:lower}.

Recall the loss class~\eqref{eq:loss}, the decision value~\eqref{eq:decision-value}, and the endpoints~\eqref{eq:endpoint-loss}. We now state the second main theorem in the same access model.
\begin{theorem}[Binary quantum decision-value estimation]\label{thm:decision}
Fix $k\ge1$ and a loss $\ell$ as in~\eqref{eq:loss}. There exist constants $c_\ell,\eps_\ell>0$, depending only on the fixed loss, such that the following holds for all integers $r\ge1$ and $0<\eps\le\eps_\ell$. Given purified quantum query access to two density operators satisfying
\begin{equation}\label{eq:decision-promise}
 r_{\min,c_\ell\eps}(\rho,\sigma)\le r,
\end{equation}
and given $r,\eps$, let $Q_\ell(r,\eps)$ denote the optimal worst-case number of queries required to output an estimate $\widehat V$ satisfying $\Pr[|\widehat V-V_\ell(\rho,\sigma)|\le\eps]\ge2/3$. The worst case is over all finite dimensions and all valid purification oracles under~\eqref{eq:decision-promise}. Then
\begin{equation}\label{eq:decision-optimal}
 Q_\ell(r,\eps)=
 \begin{cases}
 0,&\ell_{\rm same}=\ell_{\rm orth},\\
 \widetilde\Theta(r/\eps),&\ell_{\rm same}>\ell_{\rm orth}.
 \end{cases}
\end{equation}
In the first case the value is constant for all input pairs, regardless of the promise or precision. In the second case the constants and the powers of the suppressed logarithms may depend on $\ell$ but not on $r,\eps$ or the input dimensions. The algorithm need not know which state satisfies~\eqref{eq:decision-promise}.
\end{theorem}
We prove the upper bound in Section~\ref{sec:decision-upper} and the lower bound and the constant-valued case in Section~\ref{sec:reverse}. In contrast to Theorem~\ref{thm:main}, which requires the quantum circuits in Sections~\ref{sec:representation}--\ref{sec:algorithm}, the proof of Theorem~\ref{thm:decision} needs no additional matrix-function estimation algorithm.

\subsection{Quantum primitives}\label{sec:primitives}
Recall from the discussion following~\eqref{eq:overview-sign} that we will use block encodings to implement matrix functions of $\rho$ and $\sigma$. More precisely, an $\alpha$-normalized block encoding of a square matrix $M$, with error $\delta$, is a unitary $U$ satisfying
\begin{equation}\label{eq:be}
 \norm{\alpha(\bra0\otimes I)U(\ket0\otimes I)-M}\le\delta,
\end{equation}
where $\ket0$ is the all-zero state of a designated auxiliary register. We also use rectangular blocks, for which the input and output subspaces are specified by known projectors. For example, if the input subspace is the line spanned by the all-zero state of all registers, then the projected block is a vector rather than a square matrix. We refer to such a vector as the \emph{successful column} of the unitary. When we refer to the inverse of a block-encoding unitary $U$, we mean $U^\dagger$, not an implementation of $M^{-1}$.

\paragraph{Block encodings from purified quantum query access.}\phantomsection\label{prim:block}
Let $X\in\{\rho,\sigma\}$ and write its purification as $\ket{\psi_X}=\sum_j\ket j\ket{e_j}$, where the vectors $\ket{e_j}$ in the environment register need not be normalized or orthogonal. On auxiliary registers $S',E_X$, apply $U_X$ to prepare $\ket{\psi_X}$, swap $S'$ with the input system $S$, and then apply $U_X^\dagger$ to $S',E_X$. For an input $\ket k$ on $S$, projecting $S',E_X$ onto zero after these operations gives
\begin{equation}\label{eq:density-block}
 \sum_j\ket j\bra{\psi_X}(\ket k\ket{e_j})
 =\sum_j\langle e_k|e_j\rangle\ket j=X\ket k.
\end{equation}
The last equality follows from $X=\Tr_{E_X}\ket{\psi_X}\!\bra{\psi_X}$. Thus this circuit is an exact normalization-one block encoding of $X$ using two queries~\cite{QSVT}.

\phantomsection\label{prim:combine}We will also use block encodings of products and sums. If $U_1,U_2$ encode $M_1,M_2$ at normalizations $\alpha_1,\alpha_2$, then applying $U_2$ followed by $U_1$, with separate block ancillas, encodes $M_1M_2$ at normalization $\alpha_1\alpha_2$. To encode $\sum_j c_j M_j$, where $M_j$ has normalization $\alpha_j$, we prepare an index register with squared amplitudes $|c_j|\alpha_j/\alpha$, where $\alpha=\sum_j|c_j|\alpha_j$, select the encoding of $M_j$ with the phase of $c_j$, and unprepare the index register. The all-zero block is then $\sum_j c_j M_j/\alpha$. We may increase $\alpha$ to any prescribed larger value by including an additional block that is zero. We use these constructions with a constant number of terms, so their query costs are of the order of the sum of the costs of their constituent encodings.

\paragraph{Quantum singular value transformation.}\phantomsection\label{prim:qsvt}
Suppose that $M$ is a Hermitian contraction for which we have an exact normalization-one block encoding. QSVT~\cite{QSVT} allows us to implement a real polynomial $p(M)$, at normalization one, whenever $p$ has definite parity and $|p(x)|\le1$ on $[-1,1]$. The number of calls to the encoding of $M$ and its adjoint is $O(1+\deg p)$. An extra ancilla can be used to obtain the real polynomial block. For even polynomials, the singular-value transformation agrees with the even spectral function of $M$; for odd polynomials, it retains the signs of the eigenvalues of $M$. In particular, by separately encoding a bounded real even function and a bounded real odd function and combining their polynomial encodings, we can implement their complex linear combination at constant normalization. The approximation degrees for the specific functions that arise in our algorithm are established in Appendix~\ref{app:polynomial}.

\paragraph{Uniform singular value amplification.}\phantomsection\label{prim:amp}
We will use the following consequence of~\cite[Theorem~30]{QSVT}. Suppose that $L$ is a projected block of a unitary $U$ and that a known factor $\gamma>1$ satisfies $\gamma\norm L\le1/2$. For any $0<\zeta<1/10$, we can construct a unitary whose corresponding block approximates $\gamma L$ to operator error $\zeta$ using $O(\gamma\log(2\gamma/\zeta))$ applications of $U$ and $U^\dagger$. The reflections about the input and output subspaces are known. When $L$ is a column, its only possible nonzero singular value is its Euclidean norm. Hence, in this case, it suffices to check $\gamma\norm L\le1/2$. This is the form of the theorem that we will use to prepare the vectors in~\eqref{eq:overview-filter} with a known normalization.

\paragraph{Amplitude estimation.}\phantomsection\label{prim:ae}
Given a unitary $U$ and a known success projector $\Pi$, quantum amplitude estimation~\cite{AE} estimates the probability $\norm{\Pi U\ket0}^2$ to additive error $\xi$ using $O(1+1/\xi)$ applications of $U$, $U^\dagger$, and their controlled versions, with probability at least $2/3$. We also use this procedure to estimate a scalar matrix element $m=\bra0 U\ket0$: a Hadamard test produces a success probability $(1+\Rea m)/2$ or $(1+\Ima m)/2$, depending on the choice of the control-qubit phase. Thus each part of $m$ can be estimated to error $\xi$ with the same order of query cost. To reduce the failure probability to $\nu$, we take the median of $O(\log(1/\nu))$ independent estimates. All controlled circuit constructions below are permitted by the access model, since additional known control conditions can be computed into a single control bit.

\section{An integral representation using a one-sided perturbation}\label{sec:representation}
We begin the proof of Theorem~\ref{thm:main} with the integral representation motivated in Section~\ref{sec:overview-trace}. Since the trace distance is symmetric, we may relabel the two input states before estimating it. The algorithm selects this ordering using the procedure in Appendix~\ref{sec:screen}; we specify the property guaranteed by that procedure in Section~\ref{sec:filter}. For now, the identities below hold for any ordering of $\rho$ and $\sigma$. Our objective is to express the trace distance as an integral whose integrand can be estimated by evaluating matrix functions on a purification of $\rho$.

\subsection{The difference of log determinants}

Recall from~\eqref{eq:Av} that $A_v=(v\rho-\sigma)/2$ for $0\le v\le1$. By the triangle inequality for the trace norm, we have $\norm{A_v}_1\le(v+1)/2\le1$. In particular, since $A_0=-\sigma/2$ and $A_1=(\rho-\sigma)/2$, we have $\Tr|A_0|=1/2$ and $\Tr|A_1|=T(\rho,\sigma)$. Our objective is to express the difference $\Tr|A_1|-\Tr|A_0|$ as an integral, so that we can estimate the change caused by adding $\rho/2$ to $A_0$.

To this end, we first establish the scalar integral identity used in~\eqref{eq:overview-integral}. For every $x\in\mathbb R\setminus\{0\}$, integration by parts gives
\begin{align*}
 \int_0^\infty\frac12\log(1+x^2/s^2)\,\mathrm ds
 &=\left[\frac{s}{2}\log(1+x^2/s^2)\right]_0^\infty+\int_0^\infty\frac{x^2}{s^2+x^2}\,\mathrm ds\\
 &=|x|\int_0^\infty\frac{1}{1+t^2}\,\mathrm dt
 =\frac{\pi}{2}|x|.
\end{align*}
In the second equality, we used the fact that the boundary term vanishes as $s\to0^+$ and as $s\to\infty$, and made the substitution $t=s/|x|$. The last equality follows from $[\arctan t]_0^\infty=\pi/2$. The identity also holds for $x=0$, since both sides are then zero.

For a Hermitian matrix $H\in\mathbb C^{d\times d}$ and $s>0$, define
\begin{equation}\label{eq:Ls}
 L_s(H)\coloneqq\frac12\Tr[\log(I+H^2/s^2)].
\end{equation}
Since $H$ is Hermitian, we have $\Tr|H|=\sum_{j=1}^d|\lambda_j(H)|$ and $L_s(H)=\frac12\sum_{j=1}^d\log(1+\lambda_j(H)^2/s^2)$. Applying the scalar integral identity to each eigenvalue of $H$ and interchanging the finite sum and the integral gives $\Tr|H|=(2/\pi)\int_0^\infty L_s(H)\,\mathrm ds$. Applying this identity to $A_1$ and $A_0$, and using $\Tr|A_1|-\Tr|A_0|=T(\rho,\sigma)-1/2$, we obtain
\begin{equation}\label{eq:integral}
 T(\rho,\sigma)=\frac12+\frac2\pi\int_0^\infty L(s)\,\mathrm ds,
 \qquad L(s)\coloneqq L_s(A_1)-L_s(A_0).
\end{equation}

We next express $L(s)$ in terms of determinants, which will allow us to use a formula for the derivative of a determinant. Since the eigenvalues of $sI+\ii H$ are $s+\ii\lambda_j(H)$, we have
\begin{align*}
 \log|\!\det(sI+\ii H)|
 &=\frac12\sum_{j=1}^d\log(s^2+\lambda_j(H)^2)\\
 &=d\log s+\frac12\sum_{j=1}^d\log(1+\lambda_j(H)^2/s^2)\\
 &=d\log s+L_s(H).
\end{align*}
Consequently, the term $d\log s$ cancels when we take the difference between $L_s(A_1)$ and $L_s(A_0)$, giving $L(s)=\log|\!\det(sI+\ii A_1)|-\log|\!\det(sI+\ii A_0)|$. Substituting this expression into~\eqref{eq:integral}, we obtain
\begin{equation}\label{eq:log-det-integral}
 T(\rho,\sigma)=\frac12+\frac2\pi\int_0^\infty\left(\log|\!\det(sI+\ii A_1)|-\log|\!\det(sI+\ii A_0)|\right)\,\mathrm ds.
\end{equation}
Thus, to estimate the trace distance, it suffices to estimate the change in the function $v\mapsto\log|\!\det(sI+\ii A_v)|$ as $v$ varies from zero to one and integrate this change over $s$. In the following subsection, we express this change in terms of traces that can be estimated using the purifications of the input states.

\subsection{Changing the path of integration}\label{sec:path}

Fix $s>0$. Recall that $L(s)=\log|\!\det(sI+\ii A_1)|-\log|\!\det(sI+\ii A_0)|$, where $A_v=(v\rho-\sigma)/2$. Since $A_v$ is Hermitian, the matrix $sI+\ii A_v$ is invertible for every $v\in[0,1]$. By the fundamental theorem of calculus, we can express $L(s)$ as the integral of the derivative of $\log|\!\det(sI+\ii A_v)|$ with respect to $v$. For an invertible differentiable matrix $D(v)$, Jacobi's formula gives
\[
 \frac{\mathrm d}{\mathrm dv}\log|\!\det D(v)|=\Rea\Tr[D(v)^{-1}D'(v)].
\]
This identity follows by applying Jacobi's formula to $\det D(v)$ and differentiating $\log|\!\det D(v)|=\frac12\log((\det D(v))\overline{\det D(v)})$, so it does not require choosing a branch of the complex logarithm. Applying the identity with $D(v)=sI+\ii A_v$ and using $\partial_v A_v=\rho/2$, we obtain
\[
 L(s)=\frac12\int_0^1\Rea\left(\ii\Tr[\rho(sI+\ii A_v)^{-1}]\right)\,\mathrm dv.
\]
This representation allows us to express $L(s)$ in terms of expectation values of $(sI+\ii A_v)^{-1}$ on the system register of $\ket{\psi_\rho}$. However, the norm of this inverse can be as large as $1/s$. Thus, estimating these expectation values directly using a block encoding with normalization $1/s$ introduces a factor of $1/s$ into the number of calls to the block encoding required by amplitude estimation. This is particularly expensive at small integration scales. Our objective is to obtain a representation in which the normalization of the scalar matrix elements to be estimated is instead controlled by the approximate rank.

To achieve this, we modify the Hermitian part of $sI+\ii A_v$ by adding a positive semidefinite matrix that depends only on $\rho$. More precisely, as motivated in the proof overview, we introduce a parameter $u\in[0,1]$ and define
\begin{equation}\label{eq:D}
 B_u\coloneqq sI+\frac{u^2}{s}\rho^2,\qquad D_{u,v}\coloneqq B_u+\ii A_v,\qquad K_{u,v}\coloneqq B_u^{1/2}D_{u,v}^{-1}B_u^{1/2}.
\end{equation}
We will see below that the addition of $u^2\rho^2/s$ allows us to absorb the dependence on $1/s$ into bounded functions of $\rho$. The parameter $u$ allows us to introduce and subsequently remove this additional term while preserving the difference of log determinants that we seek to estimate.

We first establish two properties of the matrices in~\eqref{eq:D}. Since $B_u\succeq sI$, we have $\Rea\bra x D_{u,v}\ket x=\bra x B_u\ket x\ge s\norm{\ket x}^2$ for every vector $\ket x$. By the Cauchy--Schwarz inequality, $\norm{\ket x}\norm{D_{u,v}\ket x}\ge|\bra x D_{u,v}\ket x|\ge s\norm{\ket x}^2$, and hence $\norm{D_{u,v}\ket x}\ge s\norm{\ket x}$. It follows that $D_{u,v}$ is invertible and $\norm{D_{u,v}^{-1}}\le1/s$. Moreover, factoring $D_{u,v}$ as $B_u^{1/2}(I+\ii B_u^{-1/2}A_vB_u^{-1/2})B_u^{1/2}$ gives
\begin{equation}\label{eq:K-contraction}
 K_{u,v}=(I+\ii B_u^{-1/2}A_vB_u^{-1/2})^{-1},\qquad \norm{K_{u,v}}\le1.
\end{equation}
The norm bound follows because $B_u^{-1/2}A_vB_u^{-1/2}$ is Hermitian, so every eigenvalue of $K_{u,v}$ is of the form $(1+\ii x)^{-1}$ for some $x\in\mathbb R$, with $|(1+\ii x)^{-1}|\le1$. We will use the bound on $\norm{D_{u,v}^{-1}}$ to control integration errors and the bound on $\norm{K_{u,v}}$ to construct a block encoding with constant normalization.

\begin{figure}[ht]
\centering
\begin{tikzpicture}[x=1.15cm,y=0.85cm,>=Stealth, every node/.style={font=\small}]
 \draw[->,gray] (-.6,0)--(5.9,0) node[right] {$u$};
 \draw[->,gray] (0,-.45)--(0,3.9) node[above] {$v$};
 \draw[dashed,gray,thick,->] (0,.15)--(0,3.07);
 \draw[blue!65!black,very thick,->] (0,0)--(4.9,0);
 \draw[blue!65!black,very thick,->] (5,0)--(5,3.1);
 \draw[blue!65!black,very thick,->] (5,3.25)--(.15,3.25);
 \foreach \x/\y in {0/0,5/0,5/3.25,0/3.25}{\fill[blue!65!black] (\x,\y) circle (2pt);}
 \node[below left] at (0,0) {$(0,0)$};\node[below] at (5,0) {$(1,0)$};
 \node[above] at (5,3.25) {$(1,1)$};\node[above left] at (0,3.25) {$(0,1)$};
 \node[below] at (2.5,-.1) {$2P_s(u,0)/u$};
 \node[above] at (2.5,3.4) {$-2P_s(u,1)/u$};
 \node[right] at (5.1,1.6) {$E_s(v)$};
 \node[align=center,gray] at (2.05,1.6) {Direct path\\replaced by\\three sides};
\end{tikzpicture}
\caption{The original integration path (dashed gray) and the modified integration path (solid blue) connecting $(0,0)$ and $(0,1)$. The modified path consists of three sides, whose contributions to $L(s)$ are given in~\eqref{eq:path}. Note that the top side is traversed in decreasing $u$.}
\label{fig:path}
\end{figure}
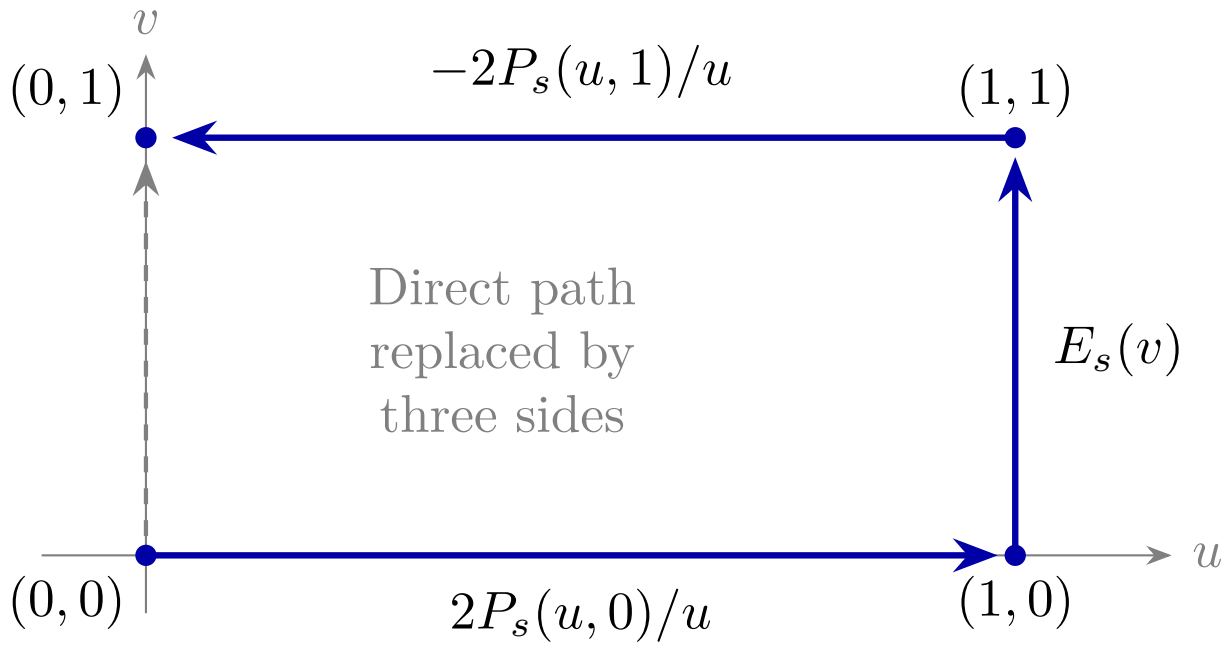

Let $\mathcal L(u,v)\coloneqq\log|\!\det D_{u,v}|$. Since $D_{0,v}=sI+\ii A_v$, we have $L(s)=\mathcal L(0,1)-\mathcal L(0,0)$. In the original representation of $L(s)$, we integrate the derivative of $\mathcal L(0,v)$ along the path from $(0,0)$ to $(0,1)$. However, by the fundamental theorem of calculus, integrating the derivatives of $\mathcal L$ along any piecewise continuously differentiable path connecting these two points gives the same difference. We instead choose the path $(0,0)\to(1,0)\to(1,1)\to(0,1)$, illustrated in Figure~\ref{fig:path}. Along the first side, we introduce the additional term $\rho^2/s$ while keeping $v=0$; along the second side, we vary $v$ from zero to one while keeping this term fixed; and along the third side, we remove the additional term while keeping $v=1$.

To express the change in $\mathcal L$ along each of these sides, we apply Jacobi's formula using $\partial_v D_{u,v}=\ii\rho/2$ and $\partial_u D_{u,v}=2u\rho^2/s$. Define
\begin{align}
 E_s(v)&\coloneqq\partial_v\mathcal L(1,v)=\tfrac12\Rea\big(\ii\Tr[\rho D_{1,v}^{-1}]\big),\label{eq:E}\\
 P_s(u,v)&\coloneqq\tfrac u2\partial_u\mathcal L(u,v)=\Rea\Tr[(u^2/s)\rho^2D_{u,v}^{-1}].\label{eq:P-direct}
\end{align}
The factor $u/2$ in the definition of $P_s(u,v)$ is chosen so that the operator multiplying $D_{u,v}^{-1}$ in~\eqref{eq:P-direct} is precisely the additional term $(u^2/s)\rho^2$ in $B_u$. By the fundamental theorem of calculus, the changes in $\mathcal L$ along the first and second sides are $2\int_0^1P_s(u,0)\,\mathrm du/u$ and $\int_0^1E_s(v)\,\mathrm dv$, respectively. Along the third side, since $u$ decreases from one to zero, the change is $-2\int_0^1P_s(u,1)\,\mathrm du/u$. Adding the changes along the three sides gives
\begin{equation}\label{eq:path}
 L(s)=\int_0^1 E_s(v)\,\mathrm dv-2\int_0^1[P_s(u,1)-P_s(u,0)]\,\frac{\mathrm du}{u}.
\end{equation}
Although the second integral contains a factor of $1/u$, it converges at $u=0$. Indeed, using the bound $\norm{D_{u,v}^{-1}}\le1/s$ in~\eqref{eq:P-direct}, we obtain $|P_s(u,v)|\le(u^2/s)\Tr[\rho^2]\norm{D_{u,v}^{-1}}\le u^2/s^2$, where the last inequality follows from $\Tr[\rho^2]\le1$.

It remains to explain why the representation in~\eqref{eq:path} is better suited to quantum estimation than the original representation of $L(s)$. For $u>0$, let $h=s/u$, so that $B_u=(u^2/s)(\rho^2+h^2I)$. Substituting $D_{u,v}^{-1}=B_u^{-1/2}K_{u,v}B_u^{-1/2}$ into~\eqref{eq:P-direct} and using cyclicity of the trace gives
\begin{align}
 P_s(u,v)&=\Rea\Tr[(u^2/s)B_u^{-1/2}\rho^2B_u^{-1/2}K_{u,v}]\notag\\
 &=\Rea\Tr[\rho^2(\rho^2+h^2I)^{-1}K_{u,v}].\label{eq:P}
\end{align}
Here we used the fact that $B_u$ is a function of $\rho$ and therefore commutes with $\rho$. Similarly, substituting the expression for $D_{1,v}^{-1}$ into~\eqref{eq:E} and using cyclicity of the trace gives
\[
 E_s(v)=\tfrac12\Rea\big(\ii\Tr[B_1^{-1/2}\rho B_1^{-1/2}K_{1,v}]\big).
\]
Since $B_1=(\rho^2+s^2I)/s$, the operator $B_1^{-1/2}\rho B_1^{-1/2}$ equals $s\rho(\rho^2+s^2I)^{-1}$.

The advantage of adding $u^2\rho^2/s$ is now apparent. Instead of estimating expectation values of an inverse whose norm can be as large as $1/s$, we need to estimate traces involving the contraction $K_{u,v}$ multiplied by the operators $\rho^2(\rho^2+h^2I)^{-1}$ and $s\rho(\rho^2+s^2I)^{-1}$. Both operators are bounded functions of $\rho$, with respective eigenvalues $\lambda_j(\rho)^2/(\lambda_j(\rho)^2+h^2)$ and $s\lambda_j(\rho)/(\lambda_j(\rho)^2+s^2)$. In particular, these eigenvalues are small when $\lambda_j(\rho)$ is small relative to the corresponding scale. This property will allow us to exploit the one-sided approximate-rank promise without requiring any rank restriction on $\sigma$.

In the following section, we first construct a block encoding of $K_{u,v}$ with constant normalization. We then show how to estimate the traces above by preparing suitable transformations of the purification of $\rho$.

\section{Implementing the normalized inverse}\label{sec:inverse}

We now construct a block encoding of $K_{u,v}=B_u^{1/2}D_{u,v}^{-1}B_u^{1/2}$ with constant normalization. Although $\norm{K_{u,v}}\le1$, encoding its three factors separately can introduce a normalization that grows as $s$ decreases. As motivated in the proof overview, we avoid this difficulty by expressing $K_{u,v}$ in terms of the blocks of the inverse of a larger matrix.

\begin{lemma}[Normalized inverse]\label{lem:res}
Let $0<s\le1$, $0<u\le1$, $0\le v\le1$, and $0<\delta<1/10$. The matrix $K_{u,v}$ in~\eqref{eq:D} has a block encoding with known constant normalization and operator error at most $\delta$, using
\[
 O\!\left(s^{-1}\polylog\frac{2}{s\delta}\right)
\]
queries to the preparation unitaries for $\rho$ and $\sigma$. The same bound holds for the inverse and controlled encoding circuits.
\end{lemma}

\begin{proof}
Fix $s,u,v$ and write $B,D,K$ for $B_u,D_{u,v},K_{u,v}$, respectively. Recall that $D=sI+(u^2/s)\rho^2+\ii A_v$, where $A_v=(v\rho-\sigma)/2$. The key idea is to obtain the term $(u^2/s)\rho^2$ through a Schur complement rather than by directly encoding $D$. To this end, introduce the following matrices acting on the system and an additional qubit:
\begin{equation}\label{eq:H}
 H=\begin{pmatrix}A_v&u\rho\\u\rho&0\end{pmatrix},
 \qquad G=s(sI+\ii H)^{-1}.
\end{equation}
Notice that $H$ is Hermitian and $\norm H\le\norm{A_v}+u\norm\rho\le2$. By the definition of $H$, we have
\[
 sI+\ii H=\begin{pmatrix}sI+\ii A_v&\ii u\rho\\\ii u\rho&sI\end{pmatrix}.
\]
The Schur complement of the lower-right block $sI$ is $(sI+\ii A_v)-(\ii u\rho)(sI)^{-1}(\ii u\rho)=sI+(u^2/s)\rho^2+\ii A_v=D$. Thus, applying the block matrix inversion formula and multiplying by $s$ gives
\begin{equation}\label{eq:G-blocks}
 G=\begin{pmatrix}
 sD^{-1}&-\ii D^{-1}u\rho\\
 -\ii u\rho D^{-1}&I-(u^2/s)\rho D^{-1}\rho
 \end{pmatrix}.
\end{equation}
Notice that this identity does not require $D^{-1}$ and $\rho$ to commute.

The upper-left block of $G$ gives $sD^{-1}$, whereas the remaining blocks contain products of $D^{-1}$ with $u\rho$ on the left, on the right, or on both sides. Our objective is to combine these blocks to obtain the factors of $B^{1/2}$ in $K=B^{1/2}D^{-1}B^{1/2}$ without encoding $B^{1/2}$ directly. To this end, define
\begin{align}
 J&\coloneqq\begin{pmatrix}G_{11}&\ii G_{12}\\\ii G_{21}&I-G_{22}\end{pmatrix}
 =\begin{pmatrix}sD^{-1}&uD^{-1}\rho\\u\rho D^{-1}&(u^2/s)\rho D^{-1}\rho\end{pmatrix}\notag\\
 &=CD^{-1}C^\dagger,\qquad C\coloneqq\begin{pmatrix}\sqrt s I\\u\rho/\sqrt s\end{pmatrix}.
 \label{eq:J}
\end{align}
The significance of this factorization is that $C^\dagger C=sI+(u^2/s)\rho^2=B$. Consequently, defining $V\coloneqq CB^{-1/2}$ gives an isometry, since $V^\dagger V=B^{-1/2}C^\dagger CB^{-1/2}=I$. Moreover, using~\eqref{eq:J}, we obtain
\begin{align}
 V^\dagger JV
 &=B^{-1/2}C^\dagger CD^{-1}C^\dagger CB^{-1/2}\notag\\
 &=B^{1/2}D^{-1}B^{1/2}=K.\label{eq:K-VJV}
\end{align}
Thus, it suffices to construct block encodings of $J$ and $V$. Importantly, we do not need to encode $C$ itself, which contains a factor of $1/\sqrt s$. To see why the isometry $V$ is easier to encode, let $h=s/u$ and recall that $B=(u^2/s)(\rho^2+h^2I)$. Substituting this expression into the definition of $V$ gives
\begin{equation}\label{eq:V}
 V=\begin{pmatrix}h(\rho^2+h^2I)^{-1/2}\\\rho(\rho^2+h^2I)^{-1/2}\end{pmatrix}.
\end{equation}
The two blocks of $V$ are bounded functions of $\rho$, which can therefore be implemented using QSVT.

Having established~\eqref{eq:K-VJV}, we now describe how to construct the block encodings of $J$ and $V$ and bound their query costs. We begin with $J$, whose construction requires a block encoding of $G$. Observe from~\eqref{eq:H} that $H=\ket0\!\bra0\otimes A_v+uX_{\rm flag}\otimes\rho$, where $X_{\rm flag}$ is the Pauli $X$ operator on the additional qubit. Since $A_v=(v\rho-\sigma)/2$, the \hyperref[prim:combine]{linear-combination construction} applied to the encodings of $\rho$ and $\sigma$ gives a normalization-one block encoding of $A_v$. Applying the same construction to the two terms in $H$ gives a normalization-two block encoding of $H$. Both constructions require $O(1)$ queries.

Since $G=s(sI+\ii H)^{-1}$, we seek to implement the scalar function
\begin{equation}\label{eq:res-functions}
 \frac{s}{s+\ii x}=\frac{s^2}{s^2+x^2}-\ii\frac{sx}{s^2+x^2},\qquad x\in[-2,2].
\end{equation}
The functions $a_s(x)=s^2/(s^2+x^2)$ and $b_s(x)=sx/(s^2+x^2)$ are even and odd, respectively, and satisfy $|a_s(x)|,|b_s(x)|\le1$ for $x\in\mathbb R$. Since we have a normalization-one block encoding of $H/2$, Lemma~\ref{lem:approx} gives bounded polynomial approximations to these functions, after substituting $x=2y$, with uniform error at most $\eta$ and degree $O(s^{-1}\log(2/(s\eta)))$. Applying QSVT to implement the two polynomials and combining their encodings gives a block encoding of $G$ at normalization $2$.

By fixing the input and output values of the additional qubit, we obtain block encodings of each of the four blocks $G_{ij}$ at the same normalization, without making further queries. To construct $J$, we tensor these blocks with the corresponding matrix units on a qubit, include the phases appearing in~\eqref{eq:J}, and add the identity in the lower-right block. Since each block of $G$ has normalization $2$ and the identity has normalization one, the resulting linear combination gives a block encoding of $J$ at normalization $4\cdot2+1=9$.

Next, consider the two scalar functions appearing in~\eqref{eq:V}, namely $v_h(x)=h/\sqrt{x^2+h^2}$ and $g_h(x)=x/\sqrt{x^2+h^2}$. These functions are even and odd, respectively, and satisfy $|v_h(x)|,|g_h(x)|\le1$ for $x\in\mathbb R$. Since $h=s/u\ge s$, Lemma~\ref{lem:approx} gives bounded polynomial approximations to these functions with uniform error at most $\eta$ and degree $O(s^{-1}\log(2/(s\eta)))$. Applying QSVT to the normalization-one block encoding of $\rho$ gives normalization-one block encodings of the two blocks of $V$. Combining them with the two output values of an additional qubit gives a rectangular block encoding of $V$ at normalization $2$. Taking the adjoint of this circuit gives a block encoding of $V^\dagger$ at the same normalization.

We now apply the block encodings of $V$, $J$, and $V^\dagger$, in that order, using separate block ancillas. By~\eqref{eq:K-VJV} and the product construction for block encodings, the resulting circuit encodes $K$ at normalization $2\cdot9\cdot2=36$, which is independent of $s,u,v$ and the input states.

It remains to bound the approximation error of the resulting block encoding. From~\eqref{eq:J} and the definition of $V$, we have $J=VKV^\dagger$. Since $V$ is an isometry and $\norm K\le1$, it follows that $\norm V=1$ and $\norm J\le1$. Let $\widetilde V$ and $\widetilde J$ denote the matrices encoded by the approximate circuits, before division by their respective normalizations. If $\norm{\widetilde V-V},\norm{\widetilde J-J}\le\eta$, then $\norm{\widetilde V},\norm{\widetilde J}\le1+\eta$. Adding and subtracting intermediate products in which one factor at a time is replaced by its exact counterpart gives
\begin{align*}
 \norm{\widetilde V^\dagger\widetilde J\widetilde V-V^\dagger JV}
 &\le\eta(1+\eta)^2+\eta(1+\eta)+\eta\\
 &\le3\eta(1+\eta)^2.
\end{align*}
Since the polynomial approximation errors enter the constructions of $\widetilde V$ and $\widetilde J$ with constant coefficients and a constant number of terms, choosing each of these errors to be $c_0\delta$ for a sufficiently small universal constant $c_0>0$ ensures that the resulting block encoding of $K$ has operator error at most $\delta$.

Finally, the construction uses a constant number of polynomial encodings, each of degree $O(s^{-1}\log(2/(s\delta)))$. Since the block encodings of $H/2$ and $\rho$ each require $O(1)$ queries, the claimed query bound follows. All the circuits are unitary, so their adjoints and controlled versions have the same query cost.
\end{proof}

The construction in Lemma~\ref{lem:res} does not require any restriction on the ranks of $\rho$ and $\sigma$. We next show how to exploit the one-sided approximate-rank promise by preparing the vectors on which we evaluate the block encoding of $K_{u,v}$.

\section{Preparing filtered purifications}\label{sec:filter}
In the preceding section, we showed how to construct a block encoding of $K_{u,v}=B_u^{1/2}D_{u,v}^{-1}B_u^{1/2}$ with constant normalization. Recall from Section~\ref{sec:path} that the two functions we need to estimate are
\[
 E_s(v)=\frac12\Rea\left(\ii\Tr[B_1^{-1/2}\rho B_1^{-1/2}K_{1,v}]\right),\qquad P_s(u,v)=\Rea\Tr[\rho^2(\rho^2+h^2I)^{-1}K_{u,v}],
\]
where $B_1=(\rho^2+s^2I)/s$ and $h=s/u$ for $u>0$. Consider the expression for $P_s(u,v)$. We can write the matrix multiplying $K_{u,v}$ as $g_h(\rho)^2$, where $g_h(x)=x/\sqrt{x^2+h^2}$. If we could prepare a vector whose reduced operator on the system register is $g_h(\rho)$, then we could estimate $\Tr[g_h(\rho)^2K_{u,v}]$ by evaluating $g_h(\rho)K_{u,v}$ on this vector. In Section~\ref{sec:readout}, we will see that the same vector, with $h=s$, can also be used to estimate $E_s(v)$.

We first determine which operator we need to apply to the purification to obtain such a vector. We use a general density operator $X$ in place of $\rho$, since we will also use the preparation circuit to select one of the two input states in Appendix~\ref{sec:screen}. Recall that $\Tr_{E_X}\ket{\psi_X}\!\bra{\psi_X}=X$. For any operator $F$ on the system register, the reduced operator of $(F\otimes I)\ket{\psi_X}$ is $FXF^\dagger$. In particular, by choosing $F=(X^2+h^2I)^{-1/4}$, which commutes with $X$, we obtain the vector $\ket{w_{h,X}}=((X^2+h^2I)^{-1/4}\otimes I)\ket{\psi_X}$ with reduced operator
\[
 \Tr_{E_X}\ket{w_{h,X}}\!\bra{w_{h,X}}=(X^2+h^2I)^{-1/4}X(X^2+h^2I)^{-1/4}=X(X^2+h^2I)^{-1/2}.
\]
This is the operator $g_h(X)$ that we wanted. However, the squared norm of $\ket{w_{h,X}}$ is $\Tr[g_h(X)]$, which can be greater than one. We refer to this quantity as the \emph{regularized rank} of $X$ at scale $h$, as in the proof overview, and recall its definition:
\begin{equation}\label{eq:effective}
 \mathcal R_h(X)\coloneqq\Tr[X(X^2+h^2I)^{-1/2}]=\sum_{j=1}^d\frac{\lambda_j(X)}{\sqrt{\lambda_j(X)^2+h^2}}.
\end{equation}
We will use a known upper bound on $\mathcal R_h(X)$ to scale the vector so that it can be prepared by a quantum circuit. To this end, we first show how the regularized rank depends on $h$ and how it is related to the approximate rank of $X$.

For each eigenvalue $\lambda_j(X)$, the summand in~\eqref{eq:effective} is nonincreasing in $h$, and hence so is $\mathcal R_h(X)$. Moreover, for $0<t\le h$ and $x\ge0$, we have $\sqrt{x^2+h^2}\le(h/t)\sqrt{x^2+t^2}$. Applying this inequality to the denominator of each summand in~\eqref{eq:effective} gives
\begin{equation}\label{eq:effective-scale}
 \mathcal R_t(X)\le\frac ht\mathcal R_h(X).
\end{equation}
Thus, when we decrease the scale from $h$ to $t$, the regularized rank increases by at most a factor of $h/t$.

Recall that $r_\eta(X)\le r$ means that $\sum_{j>r}\lambda_j(X)\le\eta$, where the eigenvalues of $X$ are arranged in nonincreasing order. In the sum defining $\mathcal R_h(X)$, we can bound each of the first $r$ summands by $1$ and each of the remaining summands by $\lambda_j(X)/h$. Consequently, if $r_\eta(X)\le r$, then
\begin{equation}\label{eq:effective-tail}
 \mathcal R_h(X)\le r+\frac1h\sum_{j>r}\lambda_j(X)\le r+\frac\eta h.
\end{equation}
The bound depends on the sum of the eigenvalues beyond the first $r$, rather than on how many of them are nonzero. In our problem, at least one of the two input states satisfies $r_{c\eps}(X)\le r$. By choosing $h=c\eps/r$ in~\eqref{eq:effective-tail}, we obtain $\mathcal R_h(X)\le2r$ for this state. We therefore define
\begin{equation}\label{eq:screen-params}
 c=1/10,\qquad a=c\eps/r,\qquad R_0=2r.
\end{equation}
Although at least one of the two input states satisfies $\mathcal R_a(X)\le R_0$, we do not know which one. In Appendix~\ref{sec:screen}, we show how to select one of the two states using $\Ot(r/\eps)$ queries and relabel it as $\rho$ so that, with probability at least $23/24$,
\begin{equation}\label{eq:certified}
 \mathcal R_a(\rho)\le10r.
\end{equation}
For the remainder of the proof of the upper bound, we assume that the selection procedure succeeds, so that $\mathcal R_a(\rho)\le10r$. The selected state need not satisfy $r_{c\eps}(\rho)\le r$, since monotonicity and~\eqref{eq:effective-scale} allow us to bound $\mathcal R_h(\rho)$ at any scale $h>0$ using only the bound at scale $a$. Even if the selection procedure fails, the query bound still holds because the number of queries used by the subsequent circuits depends only on known parameters.

\subsection{Preparing a filtered vector with known normalization}
Suppose that we know an upper bound $R\ge1$ on $\mathcal R_h(X)$. Since the squared norm of $\ket{w_{h,X}}$ is $\mathcal R_h(X)$, dividing this vector by $\sqrt{64R}$ gives a vector whose norm is at most $1/8$. We define the filtered vector as
\begin{equation}\label{eq:filtered}
 \ket{f_{h,X}}\coloneqq\frac1{\sqrt{64R}}\big((X^2+h^2I)^{-1/4}\otimes I\big)\ket{\psi_X}.
\end{equation}
Its reduced operator is therefore
\begin{equation}\label{eq:filtered-marginal}
 \Tr_{E_X}\ket{f_{h,X}}\!\bra{f_{h,X}}=\frac{g_h(X)}{64R},\qquad g_h(x)\coloneqq\frac{x}{\sqrt{x^2+h^2}}.
\end{equation}
Recall that one of our objectives is to estimate $\Tr[g_h(\rho)^2K_{u,v}]$. Using the reduced operator above and the cyclicity of the trace, we have
\[
 \Tr[g_h(\rho)^2K_{u,v}]=64R\bra{f_{h,\rho}}(g_h(\rho)K_{u,v}\otimes I)\ket{f_{h,\rho}}.
\]
The factor $64R$ is known, which is why we seek to prepare $\ket{f_{h,X}}$ rather than the normalized vector $\ket{w_{h,X}}/\norm{\ket{w_{h,X}}}$. In the latter case, recovering the trace would require knowing $\mathcal R_h(X)$ itself.

Since $\ket{f_{h,X}}$ has norm at most $1/8$, we cannot prepare it as the entire output of a unitary, but we can prepare it as a part of the output corresponding to auxiliary qubits being zero. More precisely, we want a unitary $Q_h$ for which $(\bra0_A\otimes I)Q_h\ket0$ approximates $\ket{f_{h,X}}$, where $A$ denotes the auxiliary register and the input $\ket0$ is the all-zero state of all registers. Recall from Section~\ref{sec:primitives} that we call this projected vector the successful column of $Q_h$. No measurement of the auxiliary register is needed. This allows us to use the unitary and its adjoint later when estimating the matrix element above.

The following lemma gives the query cost of constructing $Q_h$. We formulate it for general values of $a$ and $R$, since we will use it both in Section~\ref{sec:cutoff} and in Appendix~\ref{sec:screen}. If $\mathcal R_a(X)\le R$, then by monotonicity we have $\mathcal R_h(X)\le R$ for every $h\ge a$.

\begin{lemma}[Filtered purification]\label{lem:filter}
Let $X$ be a density operator, let $R\ge1$, and let $0<a\le1$ be a lower bound on the scale such that $\mathcal R_a(X)\le R$. For every $h\ge a$ and $0<\delta<1/10$, there is a unitary whose successful column approximates $\ket{f_{h,X}}$ in~\eqref{eq:filtered} to Euclidean norm error at most $\delta$, using
\begin{equation}\label{eq:filter-cost}
 O\!\left(\max\{1,1/h\}\polylog\frac{2R}{a\delta}\right)
\end{equation}
queries to the preparation oracle $U_X$. Its adjoint and controlled versions have the same query cost.
\end{lemma}
\begin{proof}
We first consider whether we can prepare the vector directly using QSVT. Since $\mathcal R_a(X)\le R$ and $h\ge a$, we have
\begin{equation}\label{eq:filter-norm-bound}
 \norm{\ket{f_{h,X}}}^2=\frac{\mathcal R_h(X)}{64R}\le\frac{\mathcal R_a(X)}{64R}\le\frac1{64}.
\end{equation}
However, recall that QSVT requires the polynomial approximating the function to be bounded by one on $[-1,1]$. To see whether we can satisfy this requirement, write the vector in~\eqref{eq:filtered} as
\begin{equation}\label{eq:qh}
 \ket{f_{h,X}}=(q_h(X)\otimes I)\ket{\psi_X},\qquad q_h(x)\coloneqq\frac{(x^2+h^2)^{-1/4}}{\sqrt{64R}}.
\end{equation}
The maximum of $q_h(x)$ on $[-1,1]$ is $q_h(0)=1/\sqrt{64Rh}$. Thus, even though the vector itself has norm at most $1/8$, the function $q_h$ can exceed one when $h$ is small, so a direct application of QSVT does not suffice for all $h$.

Let $h_0=1/R$ and suppose first that $h\ge h_0$, in which case $|q_h(x)|\le1/8$ on $[-1,1]$. By Lemma~\ref{lem:approx} in Appendix~\ref{app:polynomial}, there is a real even polynomial $p_h$, bounded by one on $[-1,1]$, such that
\[
 \max_{x\in[-1,1]}|p_h(x)-q_h(x)|\le\delta,\qquad \deg p_h=O\left(\max\{1,1/h\}\log\frac{2}{\delta\min\{1,h\}}\right).
\]
Recall from~\eqref{eq:density-block} that we can construct a normalization-one block encoding of $X$ using one query each to $U_X$ and $U_X^\dagger$. Applying QSVT to this block encoding gives a normalization-one block encoding of $p_h(X)$ using $O(1+\deg p_h)$ queries. To construct $Q_h$, we first prepare $\ket{\psi_X}$ using $U_X$ and then apply the block encoding of $p_h(X)$ to the system register with its auxiliary qubits initialized to zero. The successful column is $(p_h(X)\otimes I)\ket{\psi_X}$. Since all eigenvalues of $X$ lie in $[0,1]$ and $\norm{\ket{\psi_X}}=1$, the error in this vector satisfies
\[
 \norm{(p_h(X)\otimes I)\ket{\psi_X}-\ket{f_{h,X}}}\le\norm{p_h(X)-q_h(X)}\le\delta.
\]
Since $h\ge a$ and $a\le1$, the degree bound gives the query bound in~\eqref{eq:filter-cost}. This proves the lemma for $h\ge h_0$.

Suppose now that $a\le h<h_0$. We already know how to construct $Q_{h_0}$, but we cannot necessarily construct $Q_h$ in the same way. We will instead decrease the scale from $h_0$ to $h$ in several steps, using the circuit at each scale to construct the circuit at the next scale. In these steps, we will use a smaller error $\zeta\in(0,1/10)$ in place of $\delta$ for every polynomial approximation and amplification, including the preparation at $h_0$, so that the total error is at most $\delta$. We determine $\zeta$ after describing how to construct the circuit at a smaller scale.

Consider two consecutive scales $k$ and $t$, where $a\le h\le t<k\le h_0$, and suppose that we have already constructed $Q_k$. We would like to use it to prepare $\ket{f_{t,X}}$. Recall that $\ket{f_{k,X}}=(q_k(X)\otimes I)\ket{\psi_X}$ and $\ket{f_{t,X}}=(q_t(X)\otimes I)\ket{\psi_X}$. Thus, if we could apply the function $q_t/q_k$ to the system register of the first vector, we would obtain the second vector. By the definition of $q_h$ in~\eqref{eq:qh},
\[
 \frac{q_t(x)}{q_k(x)}=\left(\frac{x^2+k^2}{x^2+t^2}\right)^{1/4}.
\]
The maximum of this function on $[-1,1]$ is $\sqrt{k/t}$, which is greater than one. To use QSVT, we divide the function by this maximum and define
\begin{equation}\label{eq:m}
 m_{t,k}(x)\coloneqq\sqrt{\frac tk}\frac{q_t(x)}{q_k(x)}=\left(\frac{1+x^2/k^2}{1+x^2/t^2}\right)^{1/4}.
\end{equation}
Since $t\le k$, we have $0<m_{t,k}(x)\le1$ for all real $x$. Moreover, $m_{t,k}(x)q_k(x)=\sqrt{t/k}\,q_t(x)$, so applying $m_{t,k}(X)$ to the system register of $\ket{f_{k,X}}$ gives
\begin{equation}\label{eq:transition}
 (m_{t,k}(X)\otimes I)\ket{f_{k,X}}=\sqrt{\frac tk}\ket{f_{t,X}}.
\end{equation}
We have therefore obtained the desired vector up to a known factor of $\sqrt{t/k}$. If we can multiply this vector by $\sqrt{k/t}$, we can recover $\ket{f_{t,X}}$ with the normalization in~\eqref{eq:filtered}. We will use uniform singular value amplification to do this without measuring any auxiliary qubits.

We now describe the circuit for this step. We use a block encoding of $m_{t,k}(X)/2$, instead of $m_{t,k}(X)$, so that the amplification factor will be at least two even when $t$ is close to $k$. By Lemma~\ref{lem:approx} and QSVT, we can construct a normalization-one block encoding whose block $\widetilde M_{t,k}$ satisfies $\norm{\widetilde M_{t,k}-m_{t,k}(X)/2}\le\zeta$. Let $\ket{\widetilde f_{k,X}}$ denote the successful column of $Q_k$, which approximates $\ket{f_{k,X}}$. We first apply $Q_k$ to the all-zero input and then apply the block encoding of $m_{t,k}(X)/2$ to the system register, using a separate auxiliary register for this block encoding. Projecting both auxiliary registers onto zero gives the vector
\begin{equation}\label{eq:transition-column}
 \ket{v_{t,k}}=(\widetilde M_{t,k}\otimes I)\ket{\widetilde f_{k,X}}.
\end{equation}
To see why this equality holds, note that the second circuit does not act on the auxiliary qubits of $Q_k$, so only the part of $Q_k\ket0$ in which those qubits are zero contributes to the projection. If both circuits were exact, then by~\eqref{eq:transition} we would have $\ket{v_{t,k}}=\sqrt{t/k}\ket{f_{t,X}}/2$. Hence the factor by which we need to amplify this vector is
\begin{equation}\label{eq:gain}
 \gamma_{t,k}\coloneqq2\sqrt{k/t}.
\end{equation}
Recall from Section~\ref{sec:primitives} that, given a unitary with successful column $\ket w$, uniform singular value amplification allows us to construct another unitary whose successful column differs from $\gamma\ket w$ by at most $\zeta$, provided $\gamma\norm{\ket w}\le1/2$. The construction uses $O(\gamma\log(2\gamma/\zeta))$ applications of the original unitary and its adjoint. In our case, the input projector projects onto the all-zero input state and the output projector projects both auxiliary registers onto zero, so the required reflections do not use any queries to $U_X$. Thus, if $\gamma_{t,k}\norm{\ket{v_{t,k}}}\le1/2$, we can construct $Q_t$ with a successful column that approximates $\gamma_{t,k}\ket{v_{t,k}}$ to error $\zeta$.

If the two circuits used to prepare $\ket{v_{t,k}}$ were exact, then $\gamma_{t,k}\ket{v_{t,k}}=\ket{f_{t,X}}$, whose norm is at most $1/8$. Since both circuits are approximate, we must show that their errors are small enough that $\gamma_{t,k}\norm{\ket{v_{t,k}}}\le1/2$ still holds. We must do so at each step before using the amplification theorem.

Let $b\ge2$ be an integer that we will choose when bounding the query cost. Starting at $h_0=1/R$, define $h_j=\max\{h,h_{j-1}/b\}$ and stop at the first $J$ for which $h_J=h$. Each step therefore decreases the scale by a factor of $b$, except possibly the last one, for which $1<h_{J-1}/h_J\le b$. Since $b\ge2$ and $a\le h<h_0\le1$, we have $J\le J_{\max}\coloneqq1+\lceil\log_2(1/a)\rceil$. This upper bound holds for any choice of $b\ge2$.

Let $e_k\coloneqq\norm{\ket{\widetilde f_{k,X}}-\ket{f_{k,X}}}$ denote the error in the vector prepared at scale $k$. At the initial scale, we have $e_{h_0}\le\zeta$ by the direct preparation described above. Consider a step from $k$ to $t$ and write $\gamma=\gamma_{t,k}=2\sqrt{k/t}$. Recall that the vector before amplification is $\ket{v_{t,k}}=(\widetilde M_{t,k}\otimes I)\ket{\widetilde f_{k,X}}$, whereas $\ket{f_{t,X}}=\gamma(m_{t,k}(X)/2\otimes I)\ket{f_{k,X}}$. Adding and subtracting $\gamma(m_{t,k}(X)/2\otimes I)\ket{\widetilde f_{k,X}}$, we obtain
\begin{align*}
 \gamma\ket{v_{t,k}}-\ket{f_{t,X}}={}&\gamma\big((\widetilde M_{t,k}-m_{t,k}(X)/2)\otimes I\big)\ket{\widetilde f_{k,X}}\\
 &+\gamma(m_{t,k}(X)/2\otimes I)(\ket{\widetilde f_{k,X}}-\ket{f_{k,X}}).
\end{align*}
The first term arises from approximating $m_{t,k}(X)/2$, and the second arises from the error in the vector prepared at scale $k$. Since $\norm{\ket{\widetilde f_{k,X}}}\le1$, $\norm{\widetilde M_{t,k}-m_{t,k}(X)/2}\le\zeta$, and $\norm{m_{t,k}(X)/2}\le1/2$, the triangle inequality gives
\begin{equation}\label{eq:filter-preamp-error}
 \norm{\gamma\ket{v_{t,k}}-\ket{f_{t,X}}}\le\gamma\zeta+\frac\gamma2e_k=2\sqrt{\frac kt}\,\zeta+\sqrt{\frac kt}\,e_k.
\end{equation}
This bound does not assume that we can perform the amplification at the current step. If $\gamma\norm{\ket{v_{t,k}}}\le1/2$, then the amplification introduces an additional error of at most $\zeta$, and by the triangle inequality the error after this step satisfies
\begin{equation}\label{eq:recurrence-error}
 e_t\le\sqrt{\frac kt}\,e_k+2\sqrt{\frac kt}\,\zeta+\zeta.
\end{equation}
Although $e_k$ is multiplied by $\sqrt{k/t}$ at each step, multiplying both sides of this inequality by $\sqrt t$ removes the ratio of scales. More precisely, since $t\le k\le h_0\le1$, we have
\begin{equation}\label{eq:weighted-error}
 \sqrt t\,e_t\le\sqrt k\,e_k+(2\sqrt k+\sqrt t)\zeta\le\sqrt k\,e_k+3\zeta.
\end{equation}
Thus, if we can perform all $J$ amplifications, we can bound $\sqrt h\,e_h$ by the initial error $\sqrt{h_0}e_{h_0}\le\zeta$ plus $3J\zeta$. Since $h\ge a$, the resulting error is at most $(1+3J)\zeta/\sqrt a$. This motivates our choice
\begin{equation}\label{eq:filter-zeta}
 \zeta\coloneqq\frac{\delta\sqrt a}{100(J_{\max}+1)}.
\end{equation}
We next show that this choice also ensures that we can perform every amplification.

We prove by induction that the amplification condition holds at each step and that $\sqrt{h_j}e_{h_j}\le(1+3j)\zeta$ for $j=0,\ldots,J$. The bound for $j=0$ follows from $e_{h_0}\le\zeta$ and $h_0\le1$. Suppose that the claim holds through scale $k=h_{j-1}$ and consider the next scale $t=h_j$. Multiplying~\eqref{eq:filter-preamp-error} by $\sqrt t$ and applying the induction hypothesis gives
\[
 \sqrt t\,\norm{\gamma\ket{v_{t,k}}-\ket{f_{t,X}}}\le\sqrt k\,e_k+2\sqrt k\,\zeta\le(1+3(j-1)+2)\zeta.
\]
Dividing by $\sqrt t\ge\sqrt a$ and using $j\le J\le J_{\max}$, we find that $\norm{\gamma\ket{v_{t,k}}-\ket{f_{t,X}}}$ is at most
\begin{equation}\label{eq:error-sum}
 \frac{3(J+1)\zeta}{\sqrt a}\le\frac{3(J_{\max}+1)\zeta}{\sqrt a}=\frac{3\delta}{100}<\min\{\delta,1/100\}.
\end{equation}
Recall that $\norm{\ket{f_{t,X}}}\le1/8$ by~\eqref{eq:filter-norm-bound}. Therefore, before performing the amplification, we have
\[
 \gamma\norm{\ket{v_{t,k}}}\le\norm{\ket{f_{t,X}}}+\norm{\gamma\ket{v_{t,k}}-\ket{f_{t,X}}}\le\frac18+\frac1{100}<\frac12.
\]
We can consequently perform the amplification to construct $Q_t$, and~\eqref{eq:weighted-error} gives $\sqrt t\,e_t\le\sqrt k\,e_k+3\zeta\le(1+3j)\zeta$, completing the induction. At the final scale $h=h_J$, we have
\[
 e_h\le\frac{(1+3J)\zeta}{\sqrt h}\le\frac{3(J+1)\zeta}{\sqrt a}\le\delta.
\]
We note that the error bounds up to~\eqref{eq:error-sum} require only that the amplifications at the preceding steps satisfy the condition of the amplification theorem, and that the bound in~\eqref{eq:error-sum} also bounds $e_{h_j}$ after any step at which that condition holds. We will use these observations in Appendix~\ref{sec:screen}, where we check the amplification condition by estimating $\norm{\ket{v_{t,k}}}^2$ rather than using the bound on $\norm{\ket{f_{t,X}}}$.

It remains to choose $b$ and bound the number of queries. Let $C_t$ denote the number of queries to $U_X$, including its adjoint and controlled versions, used by $Q_t$. Recall that, in a step from $k$ to $t$, the circuit before amplification consists of $Q_k$ followed by a block encoding of $m_{t,k}(X)/2$. By Lemma~\ref{lem:approx}, the polynomial approximating $m_{t,k}(x)/2$ has degree $O(t^{-1}\log(2/(t\zeta)))$ for $t\le k\le1$. Since two queries suffice for a normalization-one block encoding of $X$, the circuit before amplification uses at most $C_k+C_1t^{-1}\log(2/(t\zeta))$ queries, for a universal constant $C_1$. Uniform singular value amplification with $\gamma_{t,k}=2\sqrt{k/t}\le2\sqrt b$ uses $O(\gamma_{t,k}\log(2\gamma_{t,k}/\zeta))$ applications of this circuit and its adjoint. Thus,
\begin{equation}\label{eq:recurrence}
 C_t\le D_b\big(C_k+C_1t^{-1}\log(2/(t\zeta))\big),\qquad D_b=C_2\sqrt b\log(2b/\zeta),
\end{equation}
where $C_2$ is a sufficiently large universal constant. We want to choose $b$ so that repeatedly applying $Q_k$ in this way does not increase the cost of $Q_t$ beyond $1/t$ times polylogarithmic factors.

To determine such a choice, consider a step in which $t=k/b$. Multiplying both sides of~\eqref{eq:recurrence} by $t$ gives
\[
 tC_t\le\frac{D_b}{b}kC_k+C_1D_b\log\frac{2}{t\zeta}.
\]
If we choose $b$ so that $D_b/b\le1/2$ and $D_b$ is polylogarithmic in the problem parameters, then the first term is at most half the bound on $kC_k$ from the preceding step, while the second is polylogarithmic. Since $D_b/b=C_2\log(2b/\zeta)/\sqrt b$, both conditions are satisfied by choosing
\begin{equation}\label{eq:filter-b}
 b=\left\lceil C_3\log^4(2/\zeta)\right\rceil,
\end{equation}
where $C_3$ is a sufficiently large universal constant, so that $b\ge2$. Using $t\ge a$, we obtain
\begin{equation}\label{eq:contract-cost}
 tC_t\le\frac12 kC_k+C_1D_b\log(2/(a\zeta)).
\end{equation}
Let $B=C_1D_b\log(2/(a\zeta))$. Applying this inequality successively for the first $j$ steps, provided each decreases the scale by a factor of $b$, gives
\[
 h_jC_{h_j}\le2^{-j}h_0C_{h_0}+B\sum_{i=0}^{j-1}2^{-i}\le h_0C_{h_0}+2B.
\]
Recall that the initial circuit at scale $h_0=1/R$ is constructed directly using QSVT with error $\zeta$, so $h_0C_{h_0}=O(\log(2R/\zeta))$. By our choice of $b$, the quantity $B$ is polylogarithmic in $2R/(a\zeta)$, and hence so is $h_jC_{h_j}$. The repeated use of the preceding preparation circuit therefore contributes only polylogarithmic factors to the query cost beyond $1/h_j$.

If the last step decreases the scale by less than a factor of $b$, then $k/b<t=h<k$. In this case, we cannot use~\eqref{eq:contract-cost}, but multiplying~\eqref{eq:recurrence} by $t$ and using $t\le k$ and $t\ge a$ gives
\[
 tC_t\le D_b\big(kC_k+C_1\log(2/(a\zeta))\big).
\]
Since $kC_k$ is polylogarithmic by the preceding argument (or by the initial preparation bound if this is the first step), and since $D_b$ is also polylogarithmic, this last step preserves the desired query bound. Therefore, in either case, we have
\[
 C_h=O\left(h^{-1}\polylog\frac{2R}{a\zeta}\right).
\]
Finally, substituting $\zeta=\delta\sqrt a/(100(J_{\max}+1))$, where $J_{\max}=1+\lceil\log_2(1/a)\rceil$, gives $\log(1/\zeta)=O(\log(2R/(a\delta)))$. This establishes the query bound in~\eqref{eq:filter-cost} for $a\le h<h_0$, and together with the direct construction for $h\ge h_0$, proves the bound for every $h\ge a$. All the circuits used to construct $Q_h$ are unitary, and we do not measure the auxiliary qubits, so the adjoint and controlled versions of $Q_h$ have the same query cost.
\end{proof}

\section{Completing the upper bound}\label{sec:algorithm}
Recall from Section~\ref{sec:representation} that
\[
 T(\rho,\sigma)=\frac12+\frac2\pi\int_0^\infty L(s)\,\mathrm ds,\qquad L(s)=L_s(A_1)-L_s(A_0),
\]
where $A_v=(v\rho-\sigma)/2$ and $L_s(H)=\tfrac12\Tr[\log(I+H^2/s^2)]$. In Sections~\ref{sec:inverse} and~\ref{sec:filter}, we constructed a block encoding of the normalized inverse and circuits for preparing filtered purifications. We now use these circuits to estimate the integral of $L(s)$.

The query bounds for the two circuits increase as the scale $s$ decreases. We therefore first find a scale $s_*>0$ such that omitting the integral over $[0,s_*]$ introduces a sufficiently small error. This also gives us a bound $R$ on the regularized rank at every scale used in the algorithm, which we need in order to prepare the filtered purifications with known normalization. We then estimate the integral over $[1,\infty)$ separately and use the two circuits to estimate the integral over $[s_*,1]$. Throughout the section, we assume that the state-selection procedure succeeds, so that $\mathcal R_a(\rho)\le10r$ with $a=\eps/(10r)$, as established in~\eqref{eq:certified}.

\subsection{Bounding the contribution from small integration scales}\label{sec:cutoff}
We wish to choose $s_*$ so that $\int_0^{s_*}|L(s)|\,\mathrm ds$ is small. Recall that $A_0=-\sigma/2$ and $A_1=A_0+\rho/2$. If $\rho$ had rank at most $r$, then $A_1$ would differ from $A_0$ by a matrix of rank at most $r$. Here, however, $\rho$ can have full rank. To use the bound $\mathcal R_a(\rho)\le10r$, we will write $\rho$ as the sum of two positive semidefinite matrices: one containing the eigenvalues of $\rho$ that are at least $a$, and the other containing the remaining eigenvalues. We will show that the first matrix has small rank and the second has small trace. The following lemma allows us to bound the change in $L_s(H)$ separately for each of these two matrices.

\begin{lemma}[Stability under a positive perturbation]\label{lem:stability}
Let $H$ be Hermitian and $P\succeq0$. For every $b>0$,
\begin{equation}\label{eq:stability}
 \int_0^b|L_s(H+P)-L_s(H)|\,\mathrm ds\le\frac\pi2\Tr[P].
\end{equation}
If, in addition, $\rank P\le k$, then for every $s>0$,
\begin{equation}\label{eq:det-rank}
 |L_s(H+P)-L_s(H)|\le k\log(1+\norm P/s).
\end{equation}
\end{lemma}
\begin{proof}
We first prove~\eqref{eq:stability}. Let $x_j$ and $y_j$ denote the eigenvalues of $H$ and $H+P$, respectively, in nonincreasing order. Since $P\succeq0$, the min-max principle gives $y_j\ge x_j$ for every $j$. The difference we wish to bound is a sum of differences of scalar functions evaluated at these eigenvalues:
\[
 L_s(H+P)-L_s(H)=\sum_j\left[\tfrac12\log(1+y_j^2/s^2)-\tfrac12\log(1+x_j^2/s^2)\right].
\]
Since the derivative of $\tfrac12\log(1+t^2/s^2)$ with respect to $t$ is $t/(s^2+t^2)$, we can write each difference as an integral from $x_j$ to $y_j$. The triangle inequality then gives
\begin{align*}
 |L_s(H+P)-L_s(H)|
 &\le \sum_j\left|\int_{x_j}^{y_j}\frac{t}{s^2+t^2}\,\mathrm dt\right|\\
 &\le \sum_j\int_{x_j}^{y_j}\frac{|t|}{s^2+t^2}\,\mathrm dt.
\end{align*}
We can now integrate both sides over $s\in(0,b)$. Since $y_j\ge x_j$ and the integrands on the right are nonnegative, extending the integral over $s$ to $(0,\infty)$ can only increase the right-hand side, and Tonelli's theorem allows us to interchange the order of integration. Since $\int_0^\infty |t|/(s^2+t^2)\,\mathrm ds=\pi/2$ for $t\ne0$, and the integrand is zero for $t=0$, we obtain
\begin{align*}
 \int_0^b|L_s(H+P)-L_s(H)|\,\mathrm ds
 &\le\sum_j\int_{x_j}^{y_j}\int_0^\infty\frac{|t|}{s^2+t^2}\,\mathrm ds\,\mathrm dt\\
 &\le\frac\pi2\sum_j(y_j-x_j)=\frac\pi2\Tr[P].
\end{align*}
The last equality follows because the sums of the eigenvalues of $H+P$ and $H$ are their traces. This proves~\eqref{eq:stability}.

To prove~\eqref{eq:det-rank}, recall that $L_s(H)=\log|\!\det(sI+\ii H)|-d\log s$, where $d$ is the dimension of $H$. The terms $d\log s$ cancel when we take the difference, so
\[
 L_s(H+P)-L_s(H)=\log\left|\frac{\det(sI+\ii(H+P))}{\det(sI+\ii H)}\right|.
\]
We want to bound this ratio using the rank of $P$, rather than the dimension $d$. Factoring $sI+\ii H$ from the right of $sI+\ii(H+P)$ gives
\begin{equation}\label{eq:ratio-factor}
 \frac{\det(sI+\ii(H+P))}{\det(sI+\ii H)}
 =\det\big(I+\ii P(sI+\ii H)^{-1}\big).
\end{equation}
The inverse exists and has operator norm at most $1/s$, since $H$ is Hermitian. Let $M=\ii P(sI+\ii H)^{-1}$. Since $\rank M\le\rank P\le k$, at most $k$ eigenvalues of $M$, counted with algebraic multiplicity, are nonzero. Each eigenvalue $\lambda$ of $M$ satisfies $|\lambda|\le\norm M\le\norm P/s$. Hence
\[
 |\!\det(I+M)|=\prod_j|1+\lambda_j(M)|\le(1+\norm P/s)^k.
\]
Taking the logarithm gives $L_s(H+P)-L_s(H)\le k\log(1+\norm P/s)$. To obtain the other inequality, observe that the determinant argument above used only that $H$ and $H+P$ are Hermitian and that $\rank P\le k$, not that $P\succeq0$. We may therefore interchange $H$ and $H+P$ and replace $P$ by $-P$, which gives $L_s(H)-L_s(H+P)\le k\log(1+\norm P/s)$. Combining the two inequalities proves~\eqref{eq:det-rank}.
\end{proof}

We now apply Lemma~\ref{lem:stability} to the two parts of $\rho/2$. Write $\rho=\sum_j\lambda_j(\rho)\ket{\phi_j}\!\bra{\phi_j}$ and define
\[
 \rho_{\ge a}=\sum_{j:\,\lambda_j(\rho)\ge a}\lambda_j(\rho)\ket{\phi_j}\!\bra{\phi_j},\qquad \rho_{<a}=\rho-\rho_{\ge a}.
\]
Recall that $\mathcal R_a(\rho)=\sum_j g_a(\lambda_j(\rho))$, where $g_a(x)=x/\sqrt{x^2+a^2}$, and that $\mathcal R_a(\rho)\le10r$. For $x\ge a$, we have $g_a(x)\ge1/\sqrt2$, so each eigenvalue of $\rho$ that is at least $a$ contributes at least $1/\sqrt2$ to the regularized rank. For $0\le x<a$, we have $x\le\sqrt2a g_a(x)$. Summing the first inequality over the eigenvalues in $\rho_{\ge a}$ and the second over those in $\rho_{<a}$ gives
\begin{equation}\label{eq:split}
 \rank\rho_{\ge a}\le10\sqrt2r,
 \qquad \Tr[\rho_{<a}]\le10\sqrt2ra.
\end{equation}
Thus we can use the rank bound in the lemma when adding $\rho_{\ge a}/2$ to $A_0$ and the trace bound when adding $\rho_{<a}/2$ to the resulting matrix. More precisely, set $H=-\sigma/2$, $P=\rho_{\ge a}/2$, and $Q=\rho_{<a}/2$. Then $A_0=H$ and $A_1=H+P+Q$, and adding and subtracting $L_s(H+P)$ gives
\begin{equation}\label{eq:split-L}
 L(s)=\big[L_s(H+P)-L_s(H)\big]
      +\big[L_s(H+P+Q)-L_s(H+P)\big].
\end{equation}
By~\eqref{eq:det-rank}, the absolute value of the first difference is at most $10\sqrt2r\log(1+1/(2s))$, since $\rank P\le10\sqrt2r$ and $\norm P\le1/2$. By~\eqref{eq:stability}, the integral of the absolute value of the second difference over $[0,s_*]$ is at most $(\pi/4)\Tr[\rho_{<a}]$. Thus, for every $0<s_*\le1$, we obtain
\begin{align}
 \int_0^{s_*}|L(s)|\,\mathrm ds
 &\le10\sqrt2r\int_0^{s_*}\log(1+1/(2s))\,\mathrm ds+\frac\pi4\Tr[\rho_{<a}]\notag\\
 &\le10\sqrt2r s_*\big[1+\log(2/s_*)\big]+\frac{5\sqrt2\pi}{2}ra.\label{eq:cutoff-bound}
\end{align}
In the second line, we used~\eqref{eq:split} and the inequality $\log(1+1/(2s))\le\log(2/s)$ for $s\le1$, and integrated $\log(2/s)$ explicitly.

We now choose $s_*$. Since $a=\eps/(10r)$, the second term in~\eqref{eq:cutoff-bound} is $\sqrt2\pi\eps/4$. For small $s_*$, the first term is of order $rs_*\log(1/s_*)$, so we can make it a small multiple of $\eps$ by choosing $s_*$ to be of order $a/\log(1/a)$ with a sufficiently small constant. We also choose $s_*$ to be a power of $1/2$ so that we can later partition $[s_*,1]$ into intervals of the form $[q,2q]$. In particular, we set
\begin{equation}\label{eq:cutoff-choice}
 M_0=\log(100/a),\qquad N=\left\lceil\log_2(100M_0/a)\right\rceil,\qquad s_*=2^{-N}.
\end{equation}
The choice~\eqref{eq:cutoff-choice} gives the $N$ dyadic intervals $[q,2q]$ with $q=2^{-j}$, $j=1,\ldots,N$, used in Algorithm~\ref{alg:trace-distance}. Moreover,
\begin{equation}\label{eq:cutoff}
 \frac{a}{200M_0}<s_*\le\frac{a}{100M_0},\qquad
 s_*^{-1}=O\big((r/\eps)\log(2r/\eps)\big).
\end{equation}
Since $a\le1/40$, we have $M_0>8$. The lower bound on $s_*$ gives $1+\log(2/s_*)\le1+\log(400M_0/a)\le3M_0$. Substituting this inequality and the upper bound on $s_*$ into~\eqref{eq:cutoff-bound}, we find that
\begin{equation}\label{eq:small-s}
 \int_0^{s_*}|L(s)|\,\mathrm ds
 \le\left(\frac{3\sqrt2}{100}+\frac{\sqrt2\pi}{4}\right)\eps<\frac{7\eps}{6}.
\end{equation}
Thus omitting $[0,s_*]$ changes the integral of $L(s)$ by less than $7\eps/6$, which contributes less than $7\eps/(3\pi)$ to the error in $T(\rho,\sigma)$ because the integral is multiplied by $2/\pi$. We emphasize that the algorithm does not need to construct $\rho_{\ge a}$ or $\rho_{<a}$; we used them only to bound the error.

We next determine the bound $R$ needed to normalize the filtered vectors $\ket{f_{h,\rho}}$ from~\eqref{eq:filtered}. For the integral over $[s_*,1]$, the values of $h$ that we will use are $h=s$ and $h=s/u$ with $0<u\le1$, so in both cases $h\ge s_*$. It therefore suffices to find a known upper bound on $\mathcal R_{s_*}(\rho)$, since the regularized rank is nonincreasing in $h$. We know that $\mathcal R_a(\rho)\le10r$ and, by~\eqref{eq:effective-scale}, decreasing the scale from $a$ to $s_*\le a$ increases the regularized rank by at most $a/s_*$. Thus $\mathcal R_{s_*}(\rho)\le10ra/s_*$, and we set
\begin{equation}\label{eq:R}
 R=\left\lceil10r\frac a{s_*}\right\rceil=O(rM_0),
\end{equation}
Then $\mathcal R_h(\rho)\le R$ for every $h\ge s_*$, and we can apply Lemma~\ref{lem:filter} with $s_*$ in place of its lower scale $a$. In particular, the factor $1/\sqrt{64R}$ in the definition of the filtered vector is now known and is the same for all values of $s$ and $u$ used below.

\subsection{Estimating the path derivatives}\label{sec:readout}
Recall from~\eqref{eq:path} that
\[
 L(s)=\int_0^1 E_s(v)\,\mathrm dv-2\int_0^1[P_s(u,1)-P_s(u,0)]\,\frac{\mathrm du}{u}.
\]
We will first show how to estimate $E_s(v)$ and $P_s(u,v)$ for given values of $s,u,v$, using the block encoding of $K_{u,v}$ and the circuits for preparing filtered purifications. Recall that we chose $R$ in~\eqref{eq:R} so that $\mathcal R_h(\rho)\le R$ for every $h\ge s_*$. This allows us to use Lemma~\ref{lem:filter} at both $h=s$ and $h=s/u$ when $s_*\le s\le1$ and $0<u\le1$.

\begin{lemma}[Scalar matrix elements]\label{lem:read}
Let $s_*\le s\le1$, $0<u\le1$, $0\le v\le1$, and $0<\delta<1/10$. Set $\beta_E=1152R$ and $\beta_P=2304R$. There exist unitaries $U_E(s,v)$ and $U_P(s,u,v)$ such that
\begin{align*}
 \left|\Rea\bra0 U_E(s,v)\ket0-\frac{E_s(v)}{\beta_E}\right|&\le\delta,\\
 \left|\Rea\bra0 U_P(s,u,v)\ket0-\frac{P_s(u,v)}{\beta_P}\right|&\le\delta.
\end{align*}
Each unitary, including its inverse and controlled versions, uses
\begin{equation}\label{eq:scalar-cost}
 O\!\left(s^{-1}\polylog\frac{2R}{s_*\delta}\right)
\end{equation}
queries.
\end{lemma}
\begin{proof}
We begin with $P_s(u,v)$. Let $h=s/u$ and recall from~\eqref{eq:P} that
\[
 P_s(u,v)=\Rea\Tr[g_h(\rho)^2K_{u,v}],\qquad g_h(x)=\frac{x}{\sqrt{x^2+h^2}}.
\]
In the preceding section, we defined the filtered purification $\ket{f_{h,\rho}}$ and showed that
\[
 \ket{f_{h,\rho}}=\frac{1}{\sqrt{64R}}\big((\rho^2+h^2I)^{-1/4}\otimes I\big)\ket{\psi_\rho},\qquad
 \Tr_E[\ket{f_{h,\rho}}\!\bra{f_{h,\rho}}]=\frac{g_h(\rho)}{64R}.
\]
Thus the filtered purification already gives us one of the two factors of $g_h(\rho)$ in the trace defining $P_s(u,v)$. Applying the other factor together with $K_{u,v}$ on the system register gives
\begin{align}
 64R\bra{f_{h,\rho}}(g_h(\rho)K_{u,v}\otimes I)\ket{f_{h,\rho}}
 &=\Tr[g_h(\rho)K_{u,v}g_h(\rho)]\notag\\
 &=\Tr[g_h(\rho)^2K_{u,v}],\label{eq:p-matrix}
\end{align}
where the second equality follows from cyclicity of the trace. Hence
\begin{equation}\label{eq:p}
 P_s(u,v)=64R\Rea\bra{f_{h,\rho}}(g_h(\rho)K_{u,v}\otimes I)\ket{f_{h,\rho}}.
\end{equation}

We next express $E_s(v)$ in terms of a filtered purification. Recall that $D_{1,v}^{-1}=B_1^{-1/2}K_{1,v}B_1^{-1/2}$ and $B_1=sI+\rho^2/s$, so
\[
 E_s(v)=\tfrac12\Rea\big(\ii\Tr[\rho B_1^{-1/2}K_{1,v}B_1^{-1/2}]\big),\qquad B_1^{-1/2}=\sqrt s(\rho^2+s^2I)^{-1/2}.
\]
Since $\Tr_E[\ket{\psi_\rho}\!\bra{\psi_\rho}]=\rho$, we can obtain the trace above by applying $B_1^{-1/2}$ to the system register of $\ket{\psi_\rho}$ and then taking a matrix element of $K_{1,v}$ on the resulting vector. To prepare this vector with a known normalization, we start with $\ket{f_{s,\rho}}$, which already contains a factor of $(\rho^2+s^2I)^{-1/4}$. We only need to apply $p_s(\rho)$, where $p_s(x)=\sqrt s/(x^2+s^2)^{1/4}$. Define
\begin{align}
 \ket{z_s}&\coloneqq(p_s(\rho)\otimes I)\ket{f_{s,\rho}}\notag\\
 &=\frac1{\sqrt{64R}}\big(\sqrt s(\rho^2+s^2I)^{-1/2}\otimes I\big)\ket{\psi_\rho}\notag\\
 &=\frac1{\sqrt{64R}}(B_1^{-1/2}\otimes I)\ket{\psi_\rho}.\label{eq:z}
\end{align}
In particular, $0<p_s(x)\le1$ for $x\in[-1,1]$, so we can use QSVT to obtain a block encoding of $p_s(\rho)$ at normalization one. From~\eqref{eq:z}, we have
\begin{align}
 64R\bra{z_s}(K_{1,v}\otimes I)\ket{z_s}
 &=\Tr[B_1^{-1/2}K_{1,v}B_1^{-1/2}\rho]\notag\\
 &=\Tr[D_{1,v}^{-1}\rho].\label{eq:z-trace}
\end{align}
It follows that
\begin{equation}\label{eq:e}
 E_s(v)=32R\Rea\big(\ii\bra{z_s}(K_{1,v}\otimes I)\ket{z_s}\big).
\end{equation}

We now explain how to construct the unitaries in the statement of the lemma from~\eqref{eq:p} and~\eqref{eq:e}. The vectors $\ket{f_{h,\rho}}$ and $\ket{z_s}$ have norm at most one, but are not necessarily normalized. They are obtained by projecting the auxiliary qubits of a preparation circuit onto zero. If we simply apply a block encoding between the preparation circuit and its inverse, then the other components of the output can also contribute to the matrix element. We therefore introduce an additional qubit to exclude these components.

More precisely, let $U_{\rm prep}$ be a preparation unitary, let $\Pi=\ket0\!\bra0_A\otimes I$ denote the projector onto zero in its auxiliary register $A$, and write $\ket{\chi}=\Pi U_{\rm prep}\ket0$. Here $\ket{\chi}$ includes the auxiliary register $A$ in the state $\ket0_A$. Let $U_M$ be a block encoding of $M$ at normalization $\alpha$, acting on the system register and its own auxiliary qubits. Start by applying $U_{\rm prep}$ and then flip an additional qubit, initially in $\ket0$, if $A$ is not in $\ket0_A$. The resulting state, with the additional qubit written first, is
\[
 \ket0\Pi U_{\rm prep}\ket0+\ket1(I-\Pi)U_{\rm prep}\ket0.
\]
Next apply $U_M$ and then $U_{\rm prep}^\dagger$, leaving the additional qubit unchanged. Let $V$ denote the unitary shown in Figure~\ref{fig:scalar-circuit}. When computing $\bra0 V\ket0$, projecting the additional qubit onto $\ket0$ eliminates the second term, and projecting the auxiliary register of $U_M$ onto zero gives $M/\alpha$. Since $M$ acts only on the system register, $[M\otimes I,\Pi]=0$, and hence
\begin{equation}\label{eq:scalarblock}
 \bra0 V\ket0=\frac1\alpha\bra0 U_{\rm prep}^\dagger(M\otimes I)\Pi U_{\rm prep}\ket0
 =\frac1\alpha\bra{\chi}(M\otimes I)\ket{\chi}.
\end{equation}
The projections here only describe the matrix element of $V$; we do not perform any measurements. We can thus estimate $\Rea\bra0 V\ket0$ using amplitude estimation, as described in Section~\ref{sec:primitives}.

\begin{figure}[ht]
\centering
\begin{tikzpicture}[x=1cm,y=1cm,every node/.style={font=\small}]
 \foreach \reg/\y in {C/0,A/-.7,E/-1.4,S/-2.1,B/-2.8}{
  \draw (0,\y)--(10,\y);
  \node[left] at (0,\y) {$\ket{0}_{\reg}$};
  \node[right] at (10,\y) {$\bra{0}_{\reg}$};
 }

 \draw[fill=white] (1,-2.37) rectangle (2.65,-.43);
 \node at (1.825,-1.4) {$U_{\rm prep}$};

 \draw (3.85,-.7)--(3.85,0);
 \draw[fill=white] (3.25,-.96) rectangle (4.45,-.44);
 \node at (3.85,-.7) {$A\ne0$};
 \draw[fill=white] (3.85,0) circle (.15);
 \draw (3.70,0)--(4,0) (3.85,-.15)--(3.85,.15);

 \draw[fill=white] (5.05,-3.07) rectangle (6.55,-1.83);
 \node at (5.8,-2.45) {$U_M$};

 \draw[fill=white] (7.35,-2.37) rectangle (9,-.43);
 \node at (8.175,-1.4) {$U_{\rm prep}^{\dagger}$};
\end{tikzpicture}
\caption{Circuit for the unitary $V$ in~\eqref{eq:scalarblock}. The registers $S$ and $E$ contain the system and environment, $A$ and $B$ are the auxiliary registers of $U_{\rm prep}$ and $U_M$, respectively, and $C$ is an additional qubit. The controlled flip on $C$ is applied if $A$ is not in $\ket0_A$. The input and output zero states specify the matrix element $\bra0 V\ket0$; no measurements are performed in the circuit.}
\label{fig:scalar-circuit}
\end{figure}
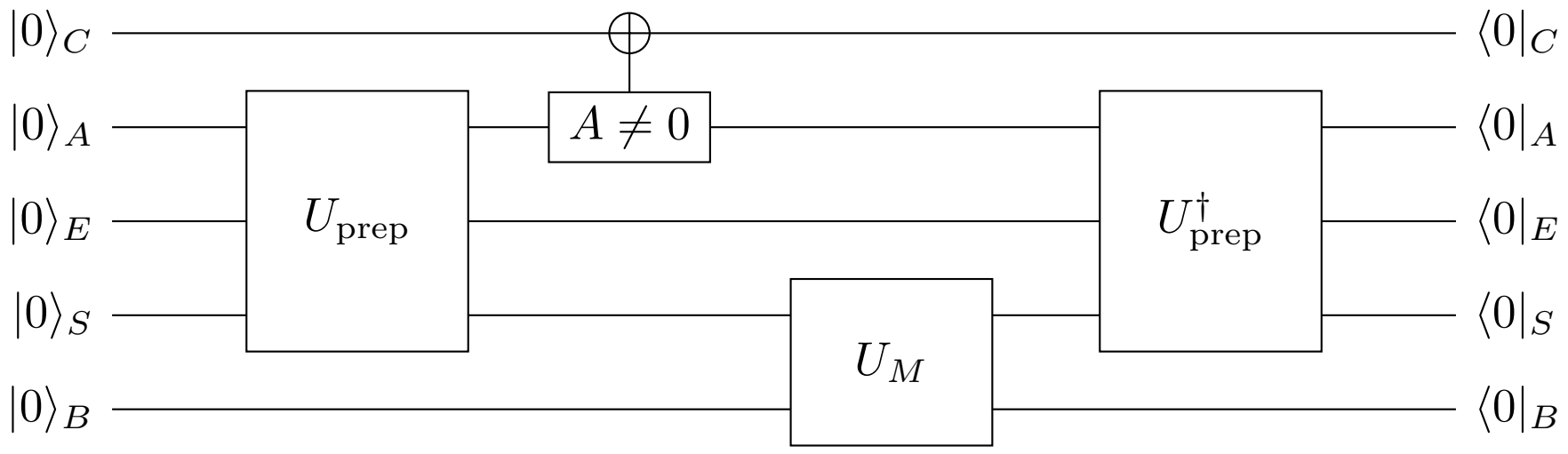

To construct $U_P(s,u,v)$, we use the preparation circuit for $\ket{f_{h,\rho}}$ from Lemma~\ref{lem:filter} as $U_{\rm prep}$. By Lemma~\ref{lem:res}, we have a block encoding of $K_{u,v}$ at normalization $36$, and using QSVT we obtain a block encoding of $g_h(\rho)$ at normalization one. Applying the two block encodings in this order, with separate auxiliary registers, gives a block encoding of $g_h(\rho)K_{u,v}$ at normalization $36$. Taking $M=g_h(\rho)K_{u,v}$ and $\alpha=36$ in~\eqref{eq:scalarblock} gives, if the vector and block encodings are exact,
\[
 \Rea\bra0 U_P(s,u,v)\ket0=\frac1{36}\Rea\bra{f_{h,\rho}}(g_h(\rho)K_{u,v}\otimes I)\ket{f_{h,\rho}}=\frac{P_s(u,v)}{2304R},
\]
where we have omitted the auxiliary register $A$ in the middle expression, since it is in $\ket0_A$.

For $U_E(s,v)$, we first apply the preparation circuit for $\ket{f_{s,\rho}}$ and then a block encoding of $p_s(\rho)$ at normalization one with a separate auxiliary register. The projection of both auxiliary registers onto zero gives an approximation to $\ket{z_s}$, so we use these two operations together as $U_{\rm prep}$. Taking $M=\ii K_{1,v}$ and $\alpha=36$ in~\eqref{eq:scalarblock} gives, if the vector and block encodings are exact,
\[
 \Rea\bra0 U_E(s,v)\ket0=\frac1{36}\Rea\big(\ii\bra{z_s}(K_{1,v}\otimes I)\ket{z_s}\big)=\frac{E_s(v)}{1152R}.
\]
The block encoding of $\ii K_{1,v}$ is obtained by multiplying the unitary encoding $K_{1,v}$ by $\ii$.

It remains to bound the errors and query costs of the two unitaries. Let each preparation circuit and block encoding have error at most $\eta$, measured in Euclidean norm for the prepared vector and operator norm for the encoded operator. We first bound the error in~\eqref{eq:scalarblock}. Suppose that $\ket{\widetilde\chi}$ and $\widetilde M/\alpha$ approximate $\ket{\chi}$ and $M/\alpha$ to error at most $2\eta$ each. Since $\norm{\ket{\chi}},\norm{\ket{\widetilde\chi}},\norm{M/\alpha}\le1$, we have
\begin{align*}
 &\left|\bra{\widetilde\chi}(\widetilde M/\alpha\otimes I)\ket{\widetilde\chi}-\bra{\chi}(M/\alpha\otimes I)\ket{\chi}\right|\\
 &\quad\le \norm{(\widetilde M-M)/\alpha}\norm{\ket{\widetilde\chi}}^2\\
 &\qquad\quad+\norm{M/\alpha}\big(\norm{\ket{\widetilde\chi}}+\norm{\ket{\chi}}\big)\norm{\ket{\widetilde\chi}-\ket{\chi}}\\
 &\quad\le 6\eta.
\end{align*}
For $U_P(s,u,v)$, the prepared vector has error at most $\eta$, and the error of the product of the two normalized blocks is at most $2\eta$. Indeed, if $M_1,M_2$ and their approximations $\widetilde M_1,\widetilde M_2$ have norm at most one, then $\norm{\widetilde M_1\widetilde M_2-M_1M_2}\le\norm{\widetilde M_1-M_1}+\norm{\widetilde M_2-M_2}$. For $U_E(s,v)$, the same triangle inequality applied to the preparation of $\ket{z_s}$ gives a vector error at most $2\eta$, and the normalized block encoding of $\ii K_{1,v}$ has error at most $\eta$. Both cases therefore satisfy the assumptions of the bound above. We choose $\eta=\delta/6$, which gives the two inequalities in the statement of the lemma.

We now count the queries with this choice of $\eta$. The polynomial approximations of $g_h$ and $p_s$ in Lemma~\ref{lem:approx} have degree $O(s^{-1}\log(2/(s\eta)))$, since $h\ge s$ and $s\le1$. Thus QSVT implements their block encodings using the same order of queries. Lemma~\ref{lem:res} gives the block encoding of $K_{u,v}$ with $O(s^{-1}\polylog(2/(s\eta)))$ queries. Since $\mathcal R_{s_*}(\rho)\le R$, Lemma~\ref{lem:filter}, with $a=s_*$, gives the preparation circuits for $\ket{f_{h,\rho}}$ and $\ket{f_{s,\rho}}$ using $O(s^{-1}\polylog(2R/(s_*\eta)))$ queries, where we used $\max\{1,1/h\}\le1/s$. Each of these circuits and its inverse is applied at most a constant number of times in constructing either $U_P(s,u,v)$ or $U_E(s,v)$. Substituting $\eta=\delta/6$ gives~\eqref{eq:scalar-cost}. The same query bound holds for the inverse and controlled versions because the access model provides the inverse and controlled versions of the input oracles.
\end{proof}

\subsection{\texorpdfstring{The integral over $[1,\infty)$ and the cutoff in $u$}{The integral over [1, infinity) and the cutoff in u}}
Lemma~\ref{lem:read} gives us the unitaries needed to estimate the integral of $L(s)$ over $[s_*,1]$. We first consider the integral over $[1,\infty)$, because in this case we can integrate explicitly and use QSVT without preparing filtered purifications. Recall that $L(s)=L_s(A_1)-L_s(A_0)$, where $A_v=(v\rho-\sigma)/2$ and $L_s(H)=\tfrac12\Tr[\log(I+H^2/s^2)]$. Integrating the function of an eigenvalue $x$ of $H$ gives
\begin{equation}\label{eq:j}
 j(x)\coloneqq\int_1^\infty\tfrac12\log(1+x^2/s^2)\,\mathrm ds
 =x\arctan x-\tfrac12\log(1+x^2).
\end{equation}
The second equality follows by integration by parts, using $\lim_{s\to\infty}s\log(1+x^2/s^2)=0$ and $\int_1^\infty x^2/(s^2+x^2)\,\mathrm ds=x\arctan x$. Both sides vanish at $x=0$. Since $L_s(A_v)$ is a finite sum of this scalar logarithmic function over the eigenvalues of $A_v$, integrating term by term gives $\int_1^\infty L_s(A_v)\,\mathrm ds=\Tr[j(A_v)]$. Consequently,
\begin{equation}\label{eq:tail}
 J_\infty\coloneqq\int_1^\infty L(s)\,\mathrm ds=\Tr[j(A_1)]-\Tr[j(A_0)].
\end{equation}
To estimate $\Tr[j(A_v)]$, we would like to express the trace in terms of matrix elements on $\ket{\psi_\rho}$ and $\ket{\psi_\sigma}$. Since $A_v=(v\rho-\sigma)/2$, writing $j(x)=x\varphi(x)$ allows us to do this directly. Define $\varphi(x)=j(x)/x$ for $x\ne0$ and $\varphi(0)=0$. Then
\begin{equation}\label{eq:tail-readout}
 \Tr[j(A_v)]=\Tr[A_v\varphi(A_v)]=\tfrac12\big(v\Tr[\rho\varphi(A_v)]-\Tr[\sigma\varphi(A_v)]\big).
\end{equation}
We can approximate $\varphi$ using a polynomial of low degree. Indeed, $j$ is even, $j(0)=j'(0)=0$, and $j'(x)=\arctan x$, so $\varphi$ is odd and analytic in a fixed complex neighborhood of $[-1,1]$. Also, $|\varphi(x)|=|x^{-1}\int_0^x\arctan t\,\mathrm dt|\le\arctan(1)<1$ for $0<|x|\le1$. Using the polynomial approximation argument in Appendix~\ref{app:polynomial} with a fixed Bernstein ellipse, we obtain a real odd polynomial $p$ of degree $O(\log(1/\eps))$ such that $|p(x)-\varphi(x)|\le\eps/128$ and $|p(x)|\le1$ on $[-1,1]$.

Since $\norm{A_v}\le\norm{A_v}_1\le1$ for $0\le v\le1$, we have
\[
 |\Tr[j(A_v)]-\Tr[A_vp(A_v)]|\le\norm{A_v}_1\norm{\varphi(A_v)-p(A_v)}\le\eps/128.
\]
From the block encodings of $\rho$ and $\sigma$ at normalization one, the sum construction in Section~\ref{sec:primitives} gives an exact block encoding of $A_v$ at normalization one using $O(1)$ queries. Applying QSVT to this block encoding gives a block encoding of $p(A_v)$ at normalization one. Thus, for $X\in\{\rho,\sigma\}$, applying $U_X$, then the block encoding of $p(A_v)$ on the system register, and then $U_X^\dagger$ gives a unitary whose matrix element between $\ket0$ and itself is
\[
 \bra{\psi_X}(p(A_v)\otimes I)\ket{\psi_X}=\Tr[Xp(A_v)].
\]
We use amplitude estimation to estimate each required trace to error $\eps/128$. For $v=1$ we need both traces in~\eqref{eq:tail-readout}, whereas for $v=0$ we only need the trace with $\sigma$. The sum of the absolute values of their coefficients is at most one for either value of $v$, so the estimate of $\Tr[j(A_v)]$ has error at most $\eps/128+\eps/128=\eps/64$. Taking the difference in~\eqref{eq:tail} gives an estimate $\widehat J_\infty$ satisfying $|\widehat J_\infty-J_\infty|\le\eps/32<\eps/16$ when all three estimates succeed. Each application of the block encoding uses $O(\log(1/\eps))$ queries, and amplitude estimation uses $O(1/\eps)$ applications. The total query cost, including the repetitions for reducing the failure probability specified in Section~\ref{sec:cost}, is $\Ot(1/\eps)$.

We now return to the integral over $[s_*,1]$. Recall that
\[
 L(s)=\int_0^1 E_s(v)\,\mathrm dv-2\int_0^1[P_s(u,1)-P_s(u,0)]\,\frac{\mathrm du}{u}.
\]
The first integral is an average over $[0,1]$. For the second integral, substituting $u=e^{-z}$ removes the factor $1/u$, but the resulting integration interval is $[0,\infty)$. We want to replace this interval by a finite interval so that we can estimate the integral by averaging over a finite grid. To do so, we first bound the contribution from small values of $u$. Recall from~\eqref{eq:P-direct} that $P_s(u,v)=\Rea\Tr[(u^2/s)\rho^2D_{u,v}^{-1}]$. Since $\norm{D_{u,v}^{-1}}\le1/s$ and $\Tr[\rho^2]\le1$, we have
\begin{equation}\label{eq:P-bound}
 |P_s(u,v)|\le\frac{u^2}{s}\Tr[\rho^2]\norm{D_{u,v}^{-1}}\le\frac{u^2}{s^2}.
\end{equation}
This bound tends to zero quadratically as $u$ decreases, so we may omit the integral over $(0,u_*)$ for a sufficiently small $u_*>0$. We choose $u_*=s_*\eps/100$, which gives, for every $s\in[s_*,1]$,
\begin{align}
 2\int_0^{u_*}|P_s(u,1)-P_s(u,0)|\frac{\mathrm du}{u}
 &\le\frac4{s^2}\int_0^{u_*}u\,\mathrm du\notag\\
 &=\frac{2u_*^2}{s^2}\le\frac{2\eps^2}{10^4}<\eps/16.\label{eq:small-u}
\end{align}
Integrating over $s\in[s_*,1]$ gives the same upper bound, since $1-s_*\le1$. Let $Z=\log(1/u_*)$. Substituting $u=e^{-z}$ in the integral over $[u_*,1]$ gives $\mathrm du/u=-\mathrm dz$ and reverses the limits of integration. Thus, we can replace $L(s)$ by
\begin{equation}\label{eq:L-truncated}
 L_*(s)\coloneqq\int_0^1 E_s(v)\,\mathrm dv-2\int_0^Z[P_s(e^{-z},1)-P_s(e^{-z},0)]\,\mathrm dz
\end{equation}
with $|\int_{s_*}^1[L(s)-L_*(s)]\,\mathrm ds|\le\eps/16$. By~\eqref{eq:cutoff} and $u_*=s_*\eps/100$, both $N=\log_2(1/s_*)$ and $Z=\log(100/(s_*\eps))$ are $O(\log(2r/\eps))$.

\subsection{Coherent averaging over the integration parameters}\label{sec:average}
It remains to estimate $\int_{s_*}^1 L_*(s)\,\mathrm ds$. Recall that $s_*=2^{-N}$ and that constructing either unitary in Lemma~\ref{lem:read} uses $\Ot(1/s)$ queries. We partition $[s_*,1]$ into the $N$ intervals $[q,2q]$ with $q=2^{-j}$ for $j=1,\ldots,N$, so that within any one interval the cost of constructing the unitaries is at most $\Ot(1/q)$. The reason for using these intervals is that each has width $q$, so the smaller $q$ is, the less accurately we need to estimate the average of the integrand over $[q,2q]$. We will use this observation when choosing the precision of amplitude estimation in Section~\ref{sec:cost}.

Substituting the expression for $L_*(s)$ from~\eqref{eq:L-truncated}, we obtain
\begin{align}
 I_q&\coloneqq\int_q^{2q}L_*(s)\,\mathrm ds\notag\\
 &=q\E_{s,v}[E_s(v)]-2qZ\E_{s,z}[P_s(e^{-z},1)]\notag\\
 &\qquad+2qZ\E_{s,z}[P_s(e^{-z},0)],\label{eq:interval}
\end{align}
where $s$, $v$, and $z$ are independent and uniformly distributed on $[q,2q]$, $[0,1]$, and $[0,Z]$, respectively. The factors $q$ and $qZ$ are the areas of the corresponding integration domains. For example, $qZ\E_{s,z}[P_s(e^{-z},1)]=\int_q^{2q}\int_0^Z P_s(e^{-z},1)\,\mathrm dz\,\mathrm ds$. Recall from Lemma~\ref{lem:read} that $\Rea\bra0 U_E(s,v)\ket0$ approximates $E_s(v)/\beta_E$ and $\Rea\bra0 U_P(s,e^{-z},v)\ket0$ approximates $P_s(e^{-z},v)/\beta_P$, where $\beta_E=1152R$ and $\beta_P=2304R$. Since these normalizations are independent of $s,v,z$, we can estimate the three normalized averages and multiply them by $q\beta_E$, $-2qZ\beta_P$, and $2qZ\beta_P$, respectively.

To estimate a continuous average, we first replace it by an average over a finite grid. We divide each coordinate interval into equally long subintervals and choose the midpoint of each rectangular cell as a grid point. We will bound the error of this approximation below, but first we show how to estimate the average over the grid with a single application of amplitude estimation rather than one application for every grid point.

Let $n_{\rm g}$ be the number of grid points in one of the two domains $[q,2q]\times[0,1]$ and $[q,2q]\times[0,Z]$, and let $V_j$ for $j=0,\ldots,n_{\rm g}-1$ denote the unitary from Lemma~\ref{lem:read} for the $j$th grid point and the function being averaged. By choosing the number of subintervals in each coordinate to be a power of two, we can use Hadamard gates to construct a unitary $W_{n_{\rm g}}$ satisfying $W_{n_{\rm g}}\ket0=n_{\rm g}^{-1/2}\sum_{j=0}^{n_{\rm g}-1}\ket j$. We apply $W_{n_{\rm g}}$ to the index register, apply $V_j$ controlled on $\ket j$, and then apply $W_{n_{\rm g}}^\dagger$. The resulting unitary is
\begin{equation}\label{eq:average-unitary}
 U_{\rm av}=(W_{n_{\rm g}}^\dagger\otimes I)\left(\sum_{j=0}^{n_{\rm g}-1}\ket j\!\bra j\otimes V_j\right)(W_{n_{\rm g}}\otimes I).
\end{equation}
Taking the matrix element on the state $\ket0$ of all registers gives
\begin{align}
 \bra0 U_{\rm av}\ket0
 &=\frac1{n_{\rm g}}\sum_{i,j=0}^{n_{\rm g}-1}\langle i|j\rangle\bra0 V_j\ket0\notag\\
 &=\frac1{n_{\rm g}}\sum_{j=0}^{n_{\rm g}-1}\bra0 V_j\ket0.\label{eq:average-block}
\end{align}
Thus amplitude estimation applied to $U_{\rm av}$ gives an estimate of $n_{\rm g}^{-1}\sum_{j=0}^{n_{\rm g}-1}\Rea\bra0 V_j\ket0$. We next choose the grid so that this average approximates the corresponding continuous average, and then show how to implement $U_{\rm av}$ without a query cost proportional to $n_{\rm g}$.

To choose the grid, we need to bound how much the integrands change within a rectangular cell. Recall that
\[
 E_s(v)=\tfrac12\Rea(\ii\Tr[\rho D_{1,v}^{-1}]),\qquad
 P_s(e^{-z},v)=\Rea\Tr[(e^{-2z}/s)\rho^2D_{e^{-z},v}^{-1}],
\]
where $D_{u,v}=sI+(u^2/s)\rho^2+\ii(v\rho-\sigma)/2$. Throughout the integration domains, $s\ge s_*$, $u=e^{-z}\le1$, and $\norm{D_{u,v}^{-1}}\le1/s_*$. Since $\norm\rho\le1$, the derivatives of $D_{u,v}$ satisfy
\begin{align}
 \norm{\partial_s D_{u,v}}&=\norm{I-(u^2/s^2)\rho^2}\le1+s_*^{-2},\notag\\
 \norm{\partial_z D_{e^{-z},v}}&=\norm{-2(u^2/s)\rho^2}\le2/s_*,\notag\\
 \norm{\partial_v D_{u,v}}&=\norm{\ii\rho/2}\le1/2.\label{eq:derivative-bounds}
\end{align}
Differentiating $DD^{-1}=I$ gives $\partial D^{-1}=-D^{-1}(\partial D)D^{-1}$, where $\partial$ denotes the derivative with respect to any of the integration variables of $D$ and $D$ denotes the corresponding matrix above. Thus $\norm{\partial D^{-1}}\le s_*^{-2}\norm{\partial D}$. Using $|\Tr[AB]|\le\norm A_1\norm B$ and $\Tr[\rho]=1$, we obtain
\[
 |\partial E_s(v)|\le\tfrac12s_*^{-2}\norm{\partial D_{1,v}},
\]
for the derivatives with respect to $s$ and $v$. For the derivatives of $P_s(e^{-z},v)$ with respect to $s$ and $z$, the product rule and $\Tr[\rho^2]\le1$ give
\[
 |\partial P_s(e^{-z},v)|\le s_*^{-1}|\partial(e^{-2z}/s)|+(e^{-2z}/s)s_*^{-2}\norm{\partial D_{e^{-z},v}}.
\]
Since $e^{-2z}/s\le s_*^{-1}$, $|\partial_s(e^{-2z}/s)|\le s_*^{-2}$, and $|\partial_z(e^{-2z}/s)|\le2s_*^{-1}$, substituting~\eqref{eq:derivative-bounds} yields
\begin{align*}
 |\partial_s E_s(v)|&\le\tfrac12s_*^{-2}(1+s_*^{-2}),&
 |\partial_v E_s(v)|&\le\tfrac14s_*^{-2},\\
 |\partial_s P_s(e^{-z},v)|&\le2s_*^{-3}+s_*^{-5},&
 |\partial_z P_s(e^{-z},v)|&\le2s_*^{-2}+2s_*^{-4}.
\end{align*}
All four derivatives are therefore bounded in absolute value by $B_*=100(1+s_*^{-1})^6$, independently of the dimension of the input states.

Suppose each coordinate interval is divided into equally long subintervals of length at most $\Delta$. A point in a rectangular cell differs from its midpoint by at most $\Delta/2$ in each coordinate. By varying one coordinate at a time and integrating the corresponding derivative, the difference between the function values at these two points is at most $B_*\Delta/2+B_*\Delta/2=B_*\Delta$. Since all the cells have equal area, the difference between the continuous average and the average of the function values at the midpoints is also at most $B_*\Delta$. We choose
\begin{equation}\label{eq:mesh}
 \Delta=\frac{\eps}{10^6(1+Z)^2(1+s_*^{-1})^6},
\end{equation}
and divide each coordinate interval into the smallest power-of-two number of equal subintervals for which the subinterval length is at most $\Delta$. By~\eqref{eq:interval}, the error in $I_q$ from replacing its three continuous averages by grid averages is at most $q(1+4Z)B_*\Delta$. Since $\sum_q q=1-s_*\le1$, the total error over the $N$ intervals is at most
\[
 \sum_q q(1+4Z)B_*\Delta\le\frac{(1+4Z)\eps}{10^4(1+Z)^2}<\eps/16.
\]

We next show that the number of grid points does not enter the query complexity of $U_{\rm av}$. By Lemma~\ref{lem:read}, if we construct each $V_j$ with approximation error $\delta$, its query cost is at most $O(q^{-1}\polylog(2R/(s_*\delta)))$, because $s\ge q$ for all grid points. We want to implement the controlled unitary $\sum_j\ket j\!\bra j\otimes V_j$ in~\eqref{eq:average-unitary} using a number of queries of this same order, rather than the sum of the query costs of all the $V_j$.

To do so, we allocate enough auxiliary qubits to implement any of the $V_j$ and write each circuit as a sequence of oracle calls separated by gates that do not depend on the input oracles. We pad the sequences with empty positions so that each has the same number of positions for oracle calls. Consider the first position. Depending on the value of the index register, the circuit may require one of $U_\rho,U_\rho^\dagger,U_\sigma,U_\sigma^\dagger$, or it may require no oracle call. We use controlled swaps to bring the required registers into the registers on which the appropriate oracle acts. For each of the four oracles, we compute into a control qubit whether that oracle should be applied, using the index and any control qubits of the original circuit, apply the controlled oracle, and uncompute the control condition. We then undo the swaps. This uses at most four queries at the first position, regardless of $n_{\rm g}$. We apply the same procedure at every subsequent position, and between positions we apply the input-independent gates of the corresponding circuit controlled on the index. Thus the total number of queries is at most four times the maximum number of oracle calls in any $V_j$. The two gates $W_{n_{\rm g}}$ and $W_{n_{\rm g}}^\dagger$ require no queries. Consequently, $U_{\rm av}$ and its inverse and controlled versions use $O(q^{-1}\polylog(2R/(s_*\delta)))$ queries. This argument bounds only the query complexity; the number of input-independent gates may depend on $n_{\rm g}$.

We now choose $\delta$. Recall that $\Rea\bra0 V_j\ket0$ approximates the normalized integrand at the $j$th grid point to error at most $\delta$. By~\eqref{eq:average-block}, the error in the normalized grid average is also at most $\delta$. To recover $I_q$ in~\eqref{eq:interval}, the three normalized averages are multiplied by $q\beta_E$, $-2qZ\beta_P$, and $2qZ\beta_P$. With $\beta_E=1152R$ and $\beta_P=2304R$, we have
\begin{equation}\label{eq:coefficient-bound}
 \beta_E+4Z\beta_P=(1152+9216Z)R\le C_0R(1+Z),\qquad C_0=2^{14}.
\end{equation}
Hence the error in $I_q$ due to the error $\delta$ of each $V_j$ is at most $q(\beta_E+4Z\beta_P)\delta\le C_0Rq(1+Z)\delta$. We allow a total error of $\eps/32$ from this source over all intervals. Since $\sum_q q\le1$, it suffices to choose
\begin{equation}\label{eq:delta-grid}
 \delta=\min\left\{1/20,\frac{\eps}{32C_0R(1+Z)}\right\}.
\end{equation}
Indeed, $C_0R(1+Z)\delta\sum_q q\le\eps/32$.

If the input-independent gates are implemented to finite precision, we can choose their accuracies without increasing the number of queries. For a circuit with $l$ gates $G_1,\ldots,G_l$ and approximations $\widetilde G_1,\ldots,\widetilde G_l$, replacing the gates one at a time gives $\norm{\widetilde G_l\cdots\widetilde G_1-G_l\cdots G_1}\le\sum_{i=1}^l\norm{\widetilde G_i-G_i}$. Thus we can approximate the input-independent gates sufficiently accurately that each $U_{\rm av}$ has additional operator norm error at most $\eps/(32C_0R(1+Z))$, contributing at most $\eps/32$ to the sum of the estimates of $I_q$. Similarly, if the grid coordinates are represented to finite precision, we can choose their accuracies using the derivative bound $B_*$ so that the total error from the grid averages, including this coordinate error, remains below $\eps/16$. These approximations do not change the query bound.

\subsection{Query complexity and success probability}\label{sec:cost}
For each interval $[q,2q]$, we have constructed three unitaries of the form $U_{\rm av}$ in~\eqref{eq:average-unitary}. We now estimate $\Rea\bra0 U_{\rm av}\ket0$ for each of these unitaries using amplitude estimation. By~\eqref{eq:interval}, the three estimates are multiplied by $q\beta_E$, $-2qZ\beta_P$, and $2qZ\beta_P$, respectively. If each estimate has additive error at most $\xi_q$, the resulting error in $I_q$ is at most
\[
 q(\beta_E+4Z\beta_P)\xi_q\le C_0Rq(1+Z)\xi_q.
\]
There are $N$ intervals, and we allow a total error of $\eps/8$ due to amplitude estimation over these intervals. It thus suffices to make the right-hand side at most $\eps/(8N)$ for each $q$. Since $|\Rea\bra0 U_{\rm av}\ket0|\le1$, we can take
\begin{equation}\label{eq:xi}
 \xi_q=\min\left\{1,\frac{\eps}{8C_0NRq(1+Z)}\right\}.
\end{equation}
If $\xi_q=1$, we use zero as the estimate without making any queries, and otherwise amplitude estimation uses $O(1+1/\xi_q)$ applications of $U_{\rm av}$ and its inverse and controlled versions. The important point is that we can use a larger value of $\xi_q$ when $q$ is smaller, because the coefficient $q$ multiplying the averages decreases with $q$.

There are at most three estimates for each of the $N$ intervals and three for $J_\infty$ in~\eqref{eq:tail-readout}. Thus there are at most $m=3N+3$ estimates. For each estimate, we take the median of $O(\log(12m))$ independent runs of amplitude estimation so that its failure probability is at most $1/(12m)$. Conditional on successful state selection, we have $\mathcal R_a(\rho)\le10r$, and all the bounds established in this section apply. By the union bound, the probability that at least one of the $m$ estimates fails, conditional on successful state selection, is at most $m/(12m)=1/12$. Since state selection fails with probability at most $1/24$ by Appendix~\ref{sec:screen}, the probability that state selection succeeds and all estimates have the required accuracies is at least $1-1/24-1/12=7/8>2/3$.

Suppose that state selection and all estimates succeed. Let $\widehat I_q$ denote the estimate of $I_q$ and $\widehat J_\infty$ the estimate of $J_\infty$. Recall that $T(\rho,\sigma)=\tfrac12+\tfrac2\pi\int_0^\infty L(s)\,\mathrm ds$. Our algorithm returns
\begin{equation}\label{eq:output}
 \widehat T=\frac12+\frac2\pi\left(\widehat J_\infty+\sum_q\widehat I_q\right).
\end{equation}
To bound $|\widehat T-T(\rho,\sigma)|$, we first recall the errors in approximating the integral itself. By~\eqref{eq:small-s}, $\int_0^{s_*}|L(s)|\,\mathrm ds<7\eps/6$. We also showed that $|\widehat J_\infty-J_\infty|\le\eps/16$ and, by~\eqref{eq:small-u}, $|\int_{s_*}^1[L(s)-L_*(s)]\,\mathrm ds|\le\eps/16$. For the remaining integral $\int_{s_*}^1 L_*(s)\,\mathrm ds=\sum_q I_q$, we bounded the total error due to the grid averages by $\eps/16$ using~\eqref{eq:mesh}, and the error due to approximating the unitaries by $\eps/16$ using~\eqref{eq:delta-grid} and the finite precision of the input-independent gates. Finally,~\eqref{eq:xi} bounds the total error due to amplitude estimation by $\sum_q\eps/(8N)=\eps/8$. Combining these bounds gives
\begin{equation}\label{eq:total-error}
 |\widehat T-T(\rho,\sigma)|\le\frac2\pi\left(\frac{7\eps}{6}+4\frac\eps{16}+\frac\eps8\right)=\frac{37}{12\pi}\eps<\eps.
\end{equation}
This proves the guarantee~\eqref{eq:guarantee} with probability at least $2/3$.

It remains to count the queries. For one interval $[q,2q]$, the construction in Section~\ref{sec:average} gives the following query cost for each application of $U_{\rm av}$:
\[
 O\!\left(q^{-1}\polylog\frac{2R}{s_*\delta}\right).
\] Recall from~\eqref{eq:cutoff} and~\eqref{eq:R} that $s_*^{-1}=O((r/\eps)\log(2r/\eps))$ and $R=O(r\log(2r/\eps))$. Also, $N,Z=O(\log(2r/\eps))$ and $\delta^{-1}=O(R(1+Z)/\eps)$ by~\eqref{eq:delta-grid}. Thus the query cost of applying $U_{\rm av}$ is $\Ot(1/q)$, with the suppressed factors polylogarithmic in $r$ and $1/\eps$. On the other hand,~\eqref{eq:xi} gives $1+1/\xi_q=O(1+NRq(1+Z)/\eps)$. Accounting for the three averages and the $O(\log(12m))$ repetitions, the query cost for this interval is therefore
\begin{equation}\label{eq:interval-cost}
 \Ot\left(\frac1q\left[1+\frac{NRq(1+Z)}\eps\right]\right)
 =\Ot\left(\frac1q+\frac{NR(1+Z)}\eps\right).
\end{equation}
This is where the choice of the intervals $[q,2q]$ becomes important: the factor $1/q$ in the cost of applying $U_{\rm av}$ cancels the factor $q$ in the number of applications needed to estimate the contribution of this interval to the integral. In particular, the second term in~\eqref{eq:interval-cost} is independent of $q$.

Summing over $q=2^{-j}$ for $j=1,\ldots,N$, and using $\sum_{j=1}^N2^j<2/s_*$, we obtain
\[
 \Ot\left(\frac1{s_*}+\frac{N^2R(1+Z)}\eps\right)=\Ot(r/\eps),
\]
where the last equality uses the bounds on $s_*^{-1}$, $R$, $N$, and $Z$ above. Including the $\Ot(r/\eps)$ queries for state selection in Appendix~\ref{sec:screen} and the $\Ot(1/\eps)$ queries for estimating $J_\infty$ gives a total of $\Ot(r/\eps)$ queries. The circuits, grids, and precisions used after selecting $\rho$ are determined by known parameters, so the number of queries is bounded by the same quantity even if state selection or amplitude estimation fails. Together with the worst-case query bound for state selection, this proves the upper bound in Theorem~\ref{thm:main}.

\section{Optimality and consequences for exact rank}\label{sec:lower}
In the preceding sections, we showed that $\Ot(r/\eps)$ queries suffice to estimate $T(\rho,\sigma)$ under the promise $r_{\min,c\eps}(\rho,\sigma)\le r$. Recall from~\eqref{eq:approx-rank} that $r_{c\eps}(X)\le r_0(X)=\rank X$ for every density operator $X$, so
$
 r_{\min,c\eps}(\rho,\sigma)\le r_{\min}\le r_{\max}.
$
where $r_{\min}=\min\{\rank\rho,\rank\sigma\}$ and $r_{\max}=\max\{\rank\rho,\rank\sigma\}$. Thus, the upper bound holds under all three promises in Table~\ref{tab:bounds}. To obtain a lower bound that also holds under all three promises, it suffices to consider input states satisfying $r_{\max}\le r$. We first prove the lower bound for sufficiently large $r$ and then prove it for the remaining values of $r$.

Recall Wang's lower bound~\cite[Theorems~1.5 and 5.14]{Wang}, which we discussed in the introduction. For sufficiently large $d$ and $0<\eps\le\eps_0$, where $\eps_0>0$ is a universal constant, estimating $T(\rho,I/d)$ to additive error $\eps$ requires
\[
 \Omega\left(\frac{d^2}{\eps^2\log^2d\max\{1,\eps^2\log^2d\}}\right)
\]
samples of $\rho$. The sample-to-query lifting theorem of Tang, Wright, and Zhandry~\cite{TWZ} gives a query lower bound from the square root of this sample lower bound. In particular, the resulting query lower bound is
\[
 \Omega\left(\frac{d}{\eps\log d+\eps^2\log^2d}\right),
\]
as stated in~\eqref{eq:prior-lb}. The formulation of the lifting theorem in~\cite[Definition~1.1 and Theorem~1.1]{CWZ} applies to the purified quantum query access model used here, in which the algorithm can query the preparation unitary, its inverse, and their controlled versions.

To apply this lower bound to our problem, let $d=r$ and $\sigma=I/r$. Since both states are density operators on an $r$-dimensional space, $\rank\rho\le r$ and $\rank\sigma=r$. Moreover, we can choose $U_\sigma$ to be a known unitary that prepares the purification
\[
 U_\sigma\ket0=\frac1{\sqrt r}\sum_{j=1}^r\ket j\ket j.
\]
Suppose that we have an algorithm for estimating $T(\rho,\sigma)$ under the promise $r_{\max}\le r$. On input $(\rho,I/r)$, we can run this algorithm and implement every query to $U_\sigma$, its inverse, or their controlled versions using known gates, without querying $U_\rho$. Thus, an algorithm that uses at most $Q$ queries to the two input oracles gives an algorithm for estimating $T(\rho,I/r)$ using at most $Q$ queries to the oracle for $\rho$. Wang's lower bound therefore applies to the problem under the promise $r_{\max}\le r$. Since every pair of states satisfying this promise also satisfies~\eqref{eq:promise}, the optimal worst-case query complexity of the latter problem satisfies
\begin{equation}\label{eq:lower-large}
 Q_T(r,\eps)\in\Omega\left(\frac{r}{\eps\log r+\eps^2\log^2r}\right).
\end{equation}
Since $\eps\le1$, the denominator is at most $\eps(\log r+\log^2r)$, which gives the lower bound $\widetilde\Omega(r/\eps)$ under both promises.

It remains to prove the lower bound for the values of $r$ for which Wang's lower bound does not apply. Since these values of $r$ are bounded by a universal constant, it suffices to prove a query lower bound of $\Omega(1/\eps)$ for $r=1$. Consider the pure states $\rho=\ket0\!\bra0$ and $\sigma_\theta=\ket{\psi_\theta}\!\bra{\psi_\theta}$, where
\[
 \ket{\psi_\theta}=\cos\theta\ket0+\sin\theta\ket1,
 \qquad 0\le\theta\le\pi/2.
\]
In the computational basis, we have
\[
 \rho-\sigma_\theta=
 \begin{pmatrix}
 \sin^2\theta&-\sin\theta\cos\theta\\
 -\sin\theta\cos\theta&-\sin^2\theta
 \end{pmatrix}.
\]
This matrix has eigenvalues $\pm\sin\theta$, so $T(\rho,\sigma_\theta)=\sin\theta$. Now let $\theta_0=\pi/4$ and $\theta_1=\pi/4+4\eps$. For sufficiently small $\eps$, we have $\cos\theta>1/2$ for every $\theta\in[\theta_0,\theta_1]$, and therefore
\[
 T(\rho,\sigma_{\theta_1})-T(\rho,\sigma_{\theta_0})
 =\int_{\theta_0}^{\theta_1}\cos\theta\,\mathrm d\theta>2\eps.
\]
Consequently, given an additive-$\eps$ estimate of $T(\rho,\sigma_{\theta_i})$, we can determine $i\in\{0,1\}$ by comparing the estimate with $(\sin\theta_0+\sin\theta_1)/2$. An algorithm that satisfies the estimation guarantee~\eqref{eq:guarantee} thus determines $i$ with probability at least $2/3$ for both values of $i$.

We now bound the number of queries needed to distinguish the two inputs. For $i\in\{0,1\}$, choose the preparation unitary for $\sigma_{\theta_i}$ to be
\[
 U_i=\begin{pmatrix}
 \cos\theta_i&-\sin\theta_i\\
 \sin\theta_i&\cos\theta_i
 \end{pmatrix},
\]
so that $U_i\ket0=\ket{\psi_{\theta_i}}$. The operator norm of the difference between these unitaries is
\[
 \norm{U_0-U_1}=2\sin\left(\frac{\theta_1-\theta_0}{2}\right)\le4\eps.
\]
The same bound holds for the difference between $U_0^\dagger$ and $U_1^\dagger$ and for the corresponding controlled unitaries. We use the same preparation unitary for $\rho$ in both cases.

Consider an algorithm that uses at most $Q$ queries, and defer all measurements until the end of the algorithm, padding the query sequence if necessary. Let $\ket{\Phi_i}$ be its final state before measurement when the input is $(\rho,\sigma_{\theta_i})$. To bound $\norm{\ket{\Phi_0}-\ket{\Phi_1}}$, consider replacing the queries for the first input by the corresponding queries for the second input, one at a time. Each replacement of a query changes the state vector by at most $4\eps$: for any normalized vector $\ket\xi$, we have $\norm{(U_0-U_1)\ket\xi}\le\norm{U_0-U_1}\le4\eps$, and the same inequality holds for inverse and controlled queries. All subsequent unitaries preserve the Euclidean norm of the difference between the two vectors. Since there are at most $Q$ queries and the oracle for $\rho$ is unchanged, the triangle inequality gives
\[
 \norm{\ket{\Phi_0}-\ket{\Phi_1}}\le4Q\eps.
\]
On the other hand, let $0\preceq M\preceq I$ be the measurement operator corresponding to the algorithm deciding that $i=1$. For the algorithm to succeed with probability at least $2/3$ on both inputs, we must have $\bra{\Phi_0}M\ket{\Phi_0}\le1/3$ and $\bra{\Phi_1}M\ket{\Phi_1}\ge2/3$. By the measurement characterization of the trace distance, it follows that
\[
 \frac13\le T(\ket{\Phi_0}\!\bra{\Phi_0},\ket{\Phi_1}\!\bra{\Phi_1})
 \le\norm{\ket{\Phi_0}-\ket{\Phi_1}}\le4Q\eps,
\]
where the second inequality follows from $1-|\langle\Phi_0|\Phi_1\rangle|^2\le 2-2\Re\langle\Phi_0|\Phi_1\rangle=\norm{\ket{\Phi_0}-\ket{\Phi_1}}^2$. Thus, $Q\ge1/(12\eps)$, which proves the desired $\Omega(1/\eps)$ lower bound.

Since $\rank\rho=\rank\sigma_{\theta_i}=1$, the two inputs satisfy $r_{\max}\le r$ for every $r\ge1$. For the bounded values of $r$ considered above, $\Omega(1/\eps)$ is also $\Omega(r/\eps)$, with a universal constant. Combining the two cases proves the lower bound $\widetilde\Omega(r/\eps)$ under the promise $r_{\max}\le r$ for every integer $r\ge1$ and sufficiently small $\eps>0$. The same lower bound holds under~\eqref{eq:promise}, and together with the upper bound in Section~\ref{sec:algorithm}, this completes the proof of Theorem~\ref{thm:main}.

We now state the consequences for the two exact-rank promises.
\begin{corollary}[Smaller exact rank]\label{cor:min}
Let $Q_{\min}(r,\eps)$ denote the optimal worst-case query complexity of trace distance estimation in the purified quantum query access model under the promise $\min\{\rank\rho,\rank\sigma\}\le r$. For every integer $r\ge1$ and sufficiently small positive $\eps$,
\begin{equation}\label{eq:min-optimal}
 Q_{\min}(r,\eps)=\widetilde\Theta(r/\eps).
\end{equation}
The algorithm need not know which of the two states has rank at most $r$.
\end{corollary}
\begin{proof}
Since $r_{\min,c\eps}(\rho,\sigma)\le r_{\min}$, the upper bound follows from Theorem~\ref{thm:main}. The lower bound follows from the preceding argument, since all the input states used to prove it satisfy $r_{\min}\le r_{\max}\le r$.
\end{proof}

\begin{corollary}[Common exact rank]\label{cor:max}
Let $Q_{\max}(r,\eps)$ denote the optimal worst-case query complexity of trace distance estimation in the same model under the promise $\max\{\rank\rho,\rank\sigma\}\le r$. For every integer $r\ge1$ and sufficiently small positive $\eps$,
\begin{equation}\label{eq:max-optimal}
 Q_{\max}(r,\eps)=\widetilde\Theta(r/\eps).
\end{equation}
\end{corollary}
\begin{proof}
Since $r_{\min}\le r_{\max}$, the upper bound follows from Corollary~\ref{cor:min}. The lower bound follows from the preceding argument, which was established under the promise $r_{\max}\le r$.
\end{proof}

\section{Optimal estimation of binary quantum decision values}\label{sec:decision}
We now use the trace distance estimator developed in the preceding sections to prove Theorem~\ref{thm:decision}. Recall from Section~\ref{sec:overview-decision} that we consider the two conditional error probabilities $x_M=\Tr[(I-M)\rho]$ and $y_M=\Tr[M\sigma]$ associated with a measurement $\{M,I-M\}$, and our objective is to estimate
\[
 V_\ell(\rho,\sigma)=\min_{0\preceq M\preceq I}\ell(x_M,y_M),\qquad
 \ell(x,y)=\max_{j\in[k]}\{a_jx+b_jy+c_j\},
\]
where $k$ and the coefficients in~\eqref{eq:loss} are fixed, with $a_j,b_j\ge0$. We first show how to estimate $V_\ell(\rho,\sigma)$ using the algorithm of Theorem~\ref{thm:main}, under the promise $r_{\min,c_\ell\eps}(\rho,\sigma)\le r$ for a suitable constant $c_\ell>0$. We then fix a nontrivial loss and prove the lower bound by constructing two states from $\rho,\sigma$ whose decision value determines $T(\rho,\sigma)$. The latter reduction need only be applied to the instances used to prove the trace distance lower bound in Section~\ref{sec:lower}, where both input states have bounded rank.

\subsection{Weighted trace norms from trace distance}\label{sec:weighted}
We begin with a single affine function $\ell(x,y)=ax+by+c'$ with $a,b\ge0$. Since $c'$ is known, it suffices to estimate $W_{a,b}(\rho,\sigma)\coloneqq\min_{0\preceq M\preceq I}(ax_M+by_M)$. Substituting the expressions for $x_M$ and $y_M$ gives
\[
 ax_M+by_M=a-\Tr[M(a\rho-b\sigma)].
\]
To minimize this expression, we maximize $\Tr[M(a\rho-b\sigma)]$ over $0\preceq M\preceq I$. In an eigenbasis of $a\rho-b\sigma$, with eigenvalues $\lambda_i$, this trace is $\sum_i\lambda_i M_{ii}$, where $0\le M_{ii}\le1$. Thus its maximum is $\sum_{i:\lambda_i>0}\lambda_i$, attained by the projector onto the positive eigenspace. Since $\sum_i\lambda_i=a-b$ and $\sum_i|\lambda_i|=\norm{a\rho-b\sigma}_1$, we obtain
\begin{equation}\label{eq:weighted-helstrom}
 W_{a,b}(\rho,\sigma)=\frac{a+b-\norm{a\rho-b\sigma}_1}{2}.
\end{equation}
This is the weighted Helstrom identity. The remaining problem is to estimate $\norm{a\rho-b\sigma}_1$ using our trace distance estimator. The matrices $a\rho$ and $b\sigma$ need not have trace one, so we cannot directly use them as the two inputs to Theorem~\ref{thm:main}. We first divide them by a common known upper bound $C$ on $a,b$, and then add a scalar to each matrix on the same additional one-dimensional subspace to make its trace one. The following lemma gives the resulting trace distance and shows that this operation increases the approximate rank of either state by at most one.

\begin{lemma}[Weighted trace norm]\label{lem:weighted}
Let $0\le a,b\le C$ for a known $C\ge1$. Given the input oracles in~\eqref{eq:access-intro}, one can construct purification oracles for the states
\begin{equation}\label{eq:weighted-states}
 \rho'=\frac aC\rho\oplus(1-a/C),\qquad
 \sigma'=\frac bC\sigma\oplus(1-b/C)
\end{equation}
using $O(1)$ queries per call, including inverse and controlled calls. These states satisfy
\begin{equation}\label{eq:weighted-distance}
 \norm{a\rho-b\sigma}_1=2C T(\rho',\sigma')-|a-b|,
 \qquad r_\eta(\rho')\le r_\eta(\rho)+1,\quad r_\eta(\sigma')\le r_\eta(\sigma)+1.
\end{equation}
\end{lemma}
\begin{proof}
Subtracting the two states in~\eqref{eq:weighted-states} gives $\rho'-\sigma'=C^{-1}(a\rho-b\sigma)\oplus((b-a)/C)$. Since the trace norm is additive over direct sums,
\[
 2CT(\rho',\sigma')=\norm{a\rho-b\sigma}_1+|a-b|,
\]
which proves the first identity in~\eqref{eq:weighted-distance}. To bound $r_\eta(\rho')$, let $m=r_\eta(\rho)$, so that $\sum_{i=1}^m\lambda_i(\rho)\ge1-\eta$, where the eigenvalues are arranged in nonincreasing order. In $\rho'$ we can select $m+1$ eigenvalues, namely the scaled eigenvalues $(a/C)\lambda_i(\rho)$ for $i\in[m]$ and the scalar $1-a/C$, whose sum is at least
\[
 \frac aC(1-\eta)+1-\frac aC\ge1-\eta.
\]
The sum of the largest $m+1$ eigenvalues is at least as large, with zero eigenvalues included if needed. Hence $r_\eta(\rho')\le r_\eta(\rho)+1$, and the same argument gives $r_\eta(\sigma')\le r_\eta(\sigma)+1$.

It remains to construct the purification oracles. We describe a construction that also applies to the states used later in Section~\ref{sec:reverse}. Suppose we want to prepare a purification of $X'=\bigoplus_{i=1}^m w_iX_i$, where $w_i\ge0$, $\sum_i w_i=1$, and $U_i$ prepares a purification of $X_i$. We assume that the weights are known. On an additional environment register $F$, prepare $\sum_i\sqrt{w_i}\ket i_F$, and conditioned on $F=i$, apply $U_i$ to the system and environment registers and put the system in the $i$th orthogonal subspace. The embeddings into these subspaces are known and can be implemented by unitaries using additional registers initialized to zero. The resulting state is
\begin{equation}\label{eq:flag-purification}
 \sum_{i=1}^m\sqrt{w_i}\ket{\psi_i}_{SE}\ket i_F,
\end{equation}
where $\ket{\psi_i}_{SE}$ is a purification of $X_i$ with its system in the $i$th subspace. Since $\Tr_F[\ket i\!\bra j]=\delta_{ij}$, tracing out $E,F$ gives $\bigoplus_{i=1}^m w_iX_i=X'$. The preparation uses at most one controlled call to each unknown $U_i$; reversing the circuit or controlling every operation gives the inverse or controlled preparation with the same query bound. A call controlled on several qubits can be implemented by computing their conjunction into a single control qubit. Registers of different sizes can be padded with zero registers. For each state in~\eqref{eq:weighted-states}, $m=2$ and one component is a known pure state, so the query overhead is $O(1)$.

\end{proof}

\subsection{Proof of the general query upper bound}\label{sec:decision-upper}
We now consider the maximum of $k$ affine functions. Our trace distance estimator allows us to minimize a single affine function of the errors, but we cannot minimize each of the $k$ functions separately and then take the maximum, since the minimizing measurement may differ from one function to another. Instead, we express the maximum in the loss as a maximum over probability vectors $p\in\Delta_k\coloneqq\{p\in\mathbb R^k:p_j\ge0,\ \sum_jp_j=1\}$. Define
\begin{equation}\label{eq:coefficients}
 a_p=\sum_jp_ja_j,\qquad b_p=\sum_jp_jb_j,\qquad c_p=\sum_jp_jc_j.
\end{equation}
For any $M$, the maximum of the convex combination $\sum_jp_j(a_jx_M+b_jy_M+c_j)$ is attained by assigning probability one to an index attaining the largest value. Consequently,
\[
 V_\ell(\rho,\sigma)=\min_{0\preceq M\preceq I}\max_{p\in\Delta_k}(a_px_M+b_py_M+c_p).
\]
The sets $\{M:0\preceq M\preceq I\}$ and $\Delta_k$ are compact and convex, and the function in parentheses is continuous and affine in $M$ for fixed $p$ and in $p$ for fixed $M$. Thus, by the finite-dimensional minimax theorem~\cite{Sion},
\[
 V_\ell(\rho,\sigma)=\max_{p\in\Delta_k}\min_{0\preceq M\preceq I}(a_px_M+b_py_M+c_p).
\]
For each $p$, the inner minimization is of the form considered in the preceding subsection. Applying~\eqref{eq:weighted-helstrom} gives
\begin{align}
 V_\ell(\rho,\sigma)&=\max_{p\in\Delta_k}F(p),\label{eq:minimax}\\
 F(p)&=c_p+\frac{a_p+b_p-\norm{a_p\rho-b_p\sigma}_1}{2}.\notag
\end{align}
We have thus reduced the problem to maximizing a function of $k$ real variables, each evaluation of which requires estimating a weighted trace norm. To determine how many evaluations are needed, we first establish two properties of $F$.

Since $F(p)=\min_M(a_px_M+b_py_M+c_p)$ and the expression being minimized is affine in $p$, for $p,p'\in\Delta_k$ and $0\le t\le1$ we have
\[
 F(tp+(1-t)p')\ge tF(p)+(1-t)F(p'),
\]
so $F$ is concave. Let $L_0=\max\{1,\max_j(a_j+b_j+|c_j|)\}$. For every $M$, the difference between the two affine expressions at $p$ and $p'$ satisfies
\[
 \left|\sum_j(p_j-p'_j)(a_jx_M+b_jy_M+c_j)\right|
 \le L_0\norm{p-p'}_1,
\]
since $x_M,y_M\in[0,1]$. Taking the minimum over $M$ in the upper and lower inequalities gives
\begin{equation}\label{eq:decision-lipschitz}
 |F(p)-F(p')|\le L_0\norm{p-p'}_1.
\end{equation}
In particular, $F$ is Lipschitz continuous with a known constant.

Since $k$ is fixed, we will show that $O_k(\log^{k-1}(1/\eps))$ estimates of $F$ suffice. It is important that each estimate need only have additive error proportional to $\eps$, with the proportionality constant depending on $k$ but not on $r$ or $\eps$. Indeed, to estimate a weighted trace norm to error $\theta$ using Theorem~\ref{thm:main}, we require an approximate-rank promise at a scale proportional to $\theta$. If we required $\theta=o(\eps)$, our original promise $r_{\min,c_\ell\eps}(\rho,\sigma)\le r$ would not in general imply the promise required at that smaller scale. The following lemma shows how to maximize a concave function using estimates with the required accuracy.

\begin{lemma}[Maximizing a concave function on a fixed simplex]\label{lem:concave}
Let $f:\Delta_k\to\mathbb R$ be concave and $L$-Lipschitz with respect to the $\ell_1$ norm, for known $L\ge1$. For $0<\eta\le1$, its maximum can be estimated to additive error $\eta$ using $O_k(\log^{k-1}(2L/\eta))$ value evaluations, each with error at most $\eta/4^{k-1}$. The guarantee holds for any sequence of evaluation errors satisfying this bound.
\end{lemma}
\begin{proof}
We proceed by induction on $k$. For $k=1$, $\Delta_1=\{1\}$, so one evaluation suffices. Suppose the statement holds for $k-1$. For a fixed first coordinate $t\in[0,1]$, the remaining coordinates of a vector in $\Delta_k$ have sum $1-t$, so we can write the vector as $(t,(1-t)q)$ for $q\in\Delta_{k-1}$. Define
\begin{equation}\label{eq:slice}
 g(t)=\max_{q\in\Delta_{k-1}}f(t,(1-t)q),\qquad 0\le t\le1.
\end{equation}
We have $\max_{p\in\Delta_k}f(p)=\max_{0\le t\le1}g(t)$. For each fixed $t$, the function of $q$ in~\eqref{eq:slice} is concave and $L$-Lipschitz, since $\norm{(t,(1-t)q)-(t,(1-t)q')}_1=(1-t)\norm{q-q'}_1$. We can therefore estimate $g(t)$ using the induction hypothesis.

To maximize $g$, we show that it is concave and $2L$-Lipschitz. Let $p_1,p_2\in\Delta_k$ attain the maxima defining $g(t_1),g(t_2)$, respectively. Their convex combination $\lambda p_1+(1-\lambda)p_2$ has first coordinate $\lambda t_1+(1-\lambda)t_2$, and hence for $0\le\lambda\le1$,
\[
 g(\lambda t_1+(1-\lambda)t_2)\ge f(\lambda p_1+(1-\lambda)p_2)\ge\lambda g(t_1)+(1-\lambda)g(t_2).
\]
Moreover, for any fixed $q\in\Delta_{k-1}$,
\[
 \norm{(t,(1-t)q)-(t',(1-t')q)}_1=2|t-t'|.
\]
Applying the Lipschitz bound on $f$ and maximizing over $q$ in both directions gives $|g(t)-g(t')|\le2L|t-t'|$.

We now use ternary search on $[0,1]$, but with estimates of $g$ rather than its exact values. Let $[l,h]$ be the current interval, initially $[0,1]$, and choose $u=l+(h-l)/3$ and $v=h-(h-l)/3$. Estimate $g(u),g(v)$ to error $\delta=\eta/4$, obtaining $\widehat g(u),\widehat g(v)$. If $\widehat g(u)\le\widehat g(v)$, replace $[l,h]$ by $[u,h]$; otherwise replace it by $[l,v]$. Retain both estimates at every iteration, including those at points that are no longer in the interval. Stop once $h-l\le\eta/(2L)$, estimate $g((l+h)/2)$ to error $\delta$, and return the largest of this estimate and all the preceding estimates.

With exact evaluations, the interval would always contain a maximizer of $g$. Since we use approximate evaluations, a maximizer may be discarded, so we show that if this happens, one of the estimates already obtained is close to the maximum. Fix a maximizer $t_*$ on $[0,1]$, and suppose that the first iteration that discards it has $l\le t_*<u$. Then $\widehat g(u)\le\widehat g(v)$, and the error guarantee implies $g(u)-g(v)\le2\delta$. Since $t_*<u<v$, concavity gives
\[
 \frac{g(u)-g(t_*)}{u-t_*}\ge\frac{g(v)-g(u)}{v-u}.
\]
Using $(u-t_*)/(v-u)\le1$, we obtain
\[
 g(t_*)\le g(u)+\frac{u-t_*}{v-u}(g(u)-g(v))\le g(u)+2\delta.
\]
Consequently, $\widehat g(u)\ge g(t_*)-3\delta$. If instead the first iteration that discards $t_*$ has $v<t_*\le h$, the same argument with $t$ replaced by $1-t$ gives $\widehat g(v)\ge g(t_*)-3\delta$. In either case, the algorithm retains an estimate within $3\delta$ of the maximum from below, regardless of what happens in subsequent iterations.

If $t_*$ is never discarded, the final midpoint $t_{\rm mid}=(l+h)/2$ satisfies $|t_{\rm mid}-t_*|\le\eta/(4L)$. Thus $g(t_{\rm mid})\ge g(t_*)-\eta/2$ and $\widehat g(t_{\rm mid})\ge g(t_*)-3\eta/4$. Since every estimate is at most $g(t_*)+\delta$, the largest of the retained estimates differs from $g(t_*)$ by at most $\eta$ in either case.

Each iteration reduces the interval length by a factor of $2/3$, so the number of evaluations of $g$ is $O(\log(2L/\eta))$. By the induction hypothesis with accuracy $\delta=\eta/4$, each such evaluation requires $O_{k-1}(\log^{k-2}(8L/\eta))$ evaluations of $f$ to error $\delta/4^{k-2}=\eta/4^{k-1}$. Multiplying these bounds proves that $O_k(\log^{k-1}(2L/\eta))$ evaluations of $f$ suffice. The error required of each evaluation depends on the recursion depth $k-1$, not on the number of iterations of ternary search.

\end{proof}

We now apply Lemma~\ref{lem:concave} to $F$ with $L=L_0$ and $\eta=\eps/2$. We must estimate each $F(p)$ to error at most $\eps/(2\cdot4^{k-1})$. To do so, let $C=\max\{1,\max_j a_j,\max_j b_j\}$, so $0\le a_p,b_p\le C$ for all $p\in\Delta_k$, and define the two states
\[
 \rho'_p=\frac{a_p}{C}\rho\oplus(1-a_p/C),\qquad
 \sigma'_p=\frac{b_p}{C}\sigma\oplus(1-b_p/C).
\]
Substituting $\norm{a_p\rho-b_p\sigma}_1=2CT(\rho'_p,\sigma'_p)-|a_p-b_p|$ from~\eqref{eq:weighted-distance} into~\eqref{eq:minimax} gives
\begin{equation}\label{eq:decision-eval}
 F(p)=c_p+\max\{a_p,b_p\}-CT(\rho'_p,\sigma'_p).
\end{equation}
Hence, if $|\widehat T_p-T(\rho'_p,\sigma'_p)|\le\theta$, substituting $\widehat T_p$ into~\eqref{eq:decision-eval} gives an estimate of $F(p)$ to error $C\theta$. We choose $\theta=\eps/(C4^k)$, so that $C\theta=\eps/4^k$, half the error allowed by Lemma~\ref{lem:concave}. The remaining half is available for approximating the known coefficients, if needed.

Recall that Theorem~\ref{thm:main} estimates trace distance to error $\theta$ with $\Ot(r'/\theta)$ queries under the promise $r_{\min,c\theta}\le r'$, where $c=1/10$. Since Lemma~\ref{lem:weighted} gives $r_\nu(\rho'_p)\le r_\nu(\rho)+1$ and $r_\nu(\sigma'_p)\le r_\nu(\sigma)+1$ for every $0\le\nu<1$, we set
\begin{equation}\label{eq:loss-constant}
 c_\ell=\frac{c}{C4^k}.
\end{equation}
Then $c\theta=c_\ell\eps$, and the original promise implies
\[
 r_{\min,c\theta}(\rho'_p,\sigma'_p)\le r_{\min,c_\ell\eps}(\rho,\sigma)+1\le r+1
\]
for every $p$. Thus we can use Theorem~\ref{thm:main} with rank parameter $r+1$ and accuracy $\theta$, for sufficiently small $\eps$. Each call to the preparation oracles of $\rho'_p,\sigma'_p$ requires $O(1)$ original queries by Lemma~\ref{lem:weighted}, so each evaluation of $F(p)$ uses $\Ot((r+1)/\theta)=\Ot(r/\eps)$ original queries, since $r\ge1$ and $C,k$ are fixed.

Let $m_\ell=O_k(\log^{k-1}(2L_0/\eps))$ be a known upper bound on the number of evaluations of $F$ required by Lemma~\ref{lem:concave}. For each evaluation, take the median of $O(\log(3m_\ell))$ independent trace distance estimates so that the failure probability is at most $1/(6m_\ell)$. Although the choice of $p$ can depend on the previous estimates, the rank promise holds for every $p$, so this bound on the failure probability holds conditional on all the previous outcomes. By a union bound, the probability that any of the at most $m_\ell$ evaluations fails is at most $1/6$. When all the evaluations satisfy the required error bound, Lemma~\ref{lem:concave} gives $|\widehat V-V_\ell(\rho,\sigma)|\le\eps/2$. The total number of original queries is
\[
 m_\ell\,O(\log(3m_\ell))\,\Ot((r+1)/\theta)=\Ot(r/\eps).
\]
This bound holds for every sequence of outcomes, since the number of evaluations and the queries per evaluation are bounded by known parameters.

We have described the algorithm using exact input-independent operations, which are free in the query model. If the known weights and coefficients are approximated, we can keep their contribution to the error in~\eqref{eq:decision-eval} at most $\eps/4^k$: for example, $T(t\rho\oplus(1-t),t'\rho\oplus(1-t'))=|t-t'|$ for $t,t'\in[0,1]$, so the triangle inequality bounds the change in the trace distance when the weights are perturbed. The approximate-rank inequalities of Lemma~\ref{lem:weighted} hold for the approximated weights as well, provided they are in $[0,1]$. Any additional error in implementing known gates can be made sufficiently small that the total change in success probability is at most $1/6$, by bounding the difference of the two circuits by the sum of their gate errors. The accuracy and success probability therefore meet the requirements of Theorem~\ref{thm:decision} without additional queries to the unknown states. This completes the proof of the upper bound.

\subsection{Universal lower-bound reduction}\label{sec:reverse}
Having proved that estimating any of the decision values is no harder than estimating trace distance, up to polylogarithmic factors, we now show that for each fixed nontrivial loss it is also no easier in the worst case. Recall the two values in~\eqref{eq:endpoint-loss}, namely $\ell_{\rm orth}=\ell(0,0)$ and $\ell_{\rm same}=\min_{0\le x\le1}\ell(x,1-x)$. Since $\ell$ is nondecreasing in each coordinate, $\ell(x_M,y_M)\ge\ell(0,0)$ for every $M$. Also, for any $x\in[0,1]$, choosing $M=(1-x)I$ gives $x_M=x$ and $y_M=1-x$, independently of $\rho,\sigma$. Therefore
\begin{equation}\label{eq:endpoint-bounds}
 \ell_{\rm orth}\le V_\ell(\rho,\sigma)\le\ell_{\rm same}.
\end{equation}
If $\rho,\sigma$ have orthogonal supports, we can choose $M$ to be the projector onto the support of $\rho$, giving $x_M=y_M=0$. If $\rho=\sigma$, every $M$ satisfies $x_M+y_M=1$, so minimizing the loss gives $\ell_{\rm same}$. Thus $V_\ell$ is constant for all input pairs if and only if $\ell_{\rm same}=\ell_{\rm orth}$, in which case we can return this known value without making any queries. For the remainder of the subsection, suppose $\ell_{\rm same}>\ell_{\rm orth}$.

As explained in Section~\ref{sec:overview-decision}, to prove the lower bound we seek states $\rho',\sigma'$ such that
\[
 V_\ell(\rho',\sigma')=A_\ell-B_\ell T(\rho,\sigma),\qquad B_\ell>0,
\]
where $A_\ell,B_\ell$ depend only on $\ell$. We can then recover $T(\rho,\sigma)$ from $V_\ell(\rho',\sigma')$. The difficulty is that $T(\rho,\sigma)$ determines the minimum of $x_M+y_M$, but does not in general determine the individual errors or the minimum of $\ell(x_M,y_M)$.

The idea is to construct the new states so that the minimum weighted sum of their two errors is $s=s_0+w(1-T(\rho,\sigma))$ for some $a,b,s_0,w>0$, with $ax+by\ge s$ for every measurement. To see why this helps, consider $g(s)=\min_{x,y\ge0:\,ax+by=s}\ell(x,y)$. If $g$ is nondecreasing, every measurement has loss at least $g(ax+by)\ge g(s)$. If we can also realize a minimizing pair for $g(s)$ by a measurement, then $V_\ell(\rho',\sigma')=g(s)$. Thus it suffices to choose the constants so that $g$ is affine with positive slope on $[s_0,s_0+w]$, and then construct states for which the required pair of errors is attainable. The first part is a property of the loss alone, independent of the input states. We establish it in the following lemma, including the bounds $ax,by\ge w/2$ on a minimizing pair that will be needed in the construction.

\begin{lemma}[An affine interval of minimum loss]\label{lem:support}
Suppose $\ell$ satisfies~\eqref{eq:loss} and $\ell_{\rm same}>\ell_{\rm orth}$. Extend $\ell$ to $[0,\infty)^2$ by the same maximum of affine functions. There exist constants $a,b,s_0,w,\kappa>0$, depending only on $\ell$, such that $s_0+w<\min\{a,b\}$ and the function
\begin{equation}\label{eq:g-loss}
 g(s)=\min_{x,y\ge0:\,ax+by=s}\ell(x,y)
\end{equation}
satisfies $g(s)=g(s_0)+\kappa(s-s_0)$ for $s\in[s_0,s_0+w]$. Moreover, for every such $s$ a minimizing pair can be chosen satisfying $ax\ge w/2$ and $by\ge w/2$.
\end{lemma}
\begin{proof}
We first find positive coefficients $a,b$ and a number $s_0$ such that the minimum of $\ell$ on $ax+by=s_0$ is attained at a point $(x_0,y_0)$ with $x_0,y_0>0$, and such that $g(s_0)>g(0)$. To do so, choose $\tau\in(\ell_{\rm orth},\ell_{\rm same})$ and consider the set
\[
 \mathcal C=\{(x,y)\in[0,\infty)^2:\ell(x,y)\le\tau\}.
\]
Since $\ell$ is a finite maximum of affine functions, it is continuous and convex, and $\mathcal C$ is closed and convex. Moreover, $\ell(0,0)<\tau$, so $[0,d_0]^2\subseteq\mathcal C$ for some $d_0>0$ by continuity. On the other hand, if $x+y\ge1$, then by monotonicity of $\ell$ and the definition of $\ell_{\rm same}$,
\[
 \ell(x,y)\ge\ell\left(\frac{x}{x+y},\frac{y}{x+y}\right)\ge\ell_{\rm same}>\tau.
\]
It follows that $\mathcal C\subseteq\{(x,y)\in[0,\infty)^2:x+y<1\}$. In particular, $\mathcal C$ is compact, and $m\coloneqq\max_{(x,y)\in\mathcal C}(x+y)<1$.

We want a line $ax+by=s_0$ such that all points of $\mathcal C$ satisfy $ax+by\le s_0$, and such that equality holds at a point with $x,y>0$. Maximizing $x+y$ over $\mathcal C$ gives a line with $a=b=1$, but a maximizing point may lie on one of the coordinate axes. We therefore modify the objective by adding logarithms. Let $0<\delta<(1-m)/2$ and maximize
\[
 x+y+\delta(\log x+\log y)
\]
over $(x,y)\in\mathcal C$ with $x,y>0$. The objective is finite at $(d_0,d_0)$, and tends to $-\infty$ if either coordinate tends to zero, since both coordinates are bounded by one. Compactness of $\mathcal C$ thus ensures that a maximizer $(x_0,y_0)$ exists with both coordinates positive. Define the coefficients using the two partial derivatives of the objective at that point:
\begin{equation}\label{eq:support-coeff}
 a=1+\delta/x_0,\qquad b=1+\delta/y_0,\qquad s_0=ax_0+by_0=x_0+y_0+2\delta.
\end{equation}
By the choice of $\delta$, we have $0<s_0\le m+2\delta<1<\min\{a,b\}$. We now verify the required inequality for every $(x,y)\in\mathcal C$. For $0\le t\le1$, let $(x(t),y(t))=(1-t)(x_0,y_0)+t(x,y)$. By convexity, this point belongs to $\mathcal C$, and both coordinates are positive for $0\le t<1$. Since the objective is maximized at $t=0$, its right derivative there is nonpositive. In terms of~\eqref{eq:support-coeff}, this gives
\[
 a(x-x_0)+b(y-y_0)\le0,
\]
so $ax+by\le s_0$ for all $(x,y)\in\mathcal C$, with equality at $(x_0,y_0)$.

Consider now $g(s)=\min_{x,y\ge0:\,ax+by=s}\ell(x,y)$ as defined in~\eqref{eq:g-loss}. We claim that $g(s_0)=\tau$. The point $(x_0,y_0)\in\mathcal C$ is feasible at $s_0$, so $g(s_0)\le\tau$. If some feasible point $(x,y)$ had $\ell(x,y)<\tau$, continuity would imply $\ell(x+e',y+e')\le\tau$ for some $e'>0$. But $a(x+e')+b(y+e')=s_0+(a+b)e'>s_0$, contradicting the inequality on $\mathcal C$. Hence $g(s_0)=\tau$, and $(x_0,y_0)$ attains this minimum.

We next show that $g$ is affine with positive slope on a sufficiently short interval to the right of $s_0$. For any $s\ge0$, the feasible set in~\eqref{eq:g-loss} is the compact segment joining $(s/a,0)$ and $(0,s/b)$, so a minimizing pair exists. Let $(x_s,y_s)$ and $(x_{s'},y_{s'})$ minimize the loss at $s,s'$. Their convex combination with coefficients $t,1-t$ is feasible at $ts+(1-t)s'$, and convexity of $\ell$ implies
\[
 g(ts+(1-t)s')\le t g(s)+(1-t)g(s'),\qquad 0\le t\le1.
\]
Thus $g$ is convex. Also, if $0\le s<s'$, then $(sx_{s'}/s',sy_{s'}/s')$ is feasible at $s$, and monotonicity of $\ell$ gives $g(s)\le g(s')$. Thus $g$ is nondecreasing on $[0,\infty)$.

To see why $g$ is piecewise affine, recall that $\ell$ is the maximum of finitely many affine functions. For $s\ge0$, the inequality $z\ge g(s)$ holds if and only if there exist $x,y\ge0$ satisfying
\[
 ax+by=s,\qquad a_jx+b_jy+c_j\le z\quad(j\in[k]).
\]
Substituting $y=(s-ax)/b$ gives $0\le x\le s/a$ together with the inequalities
\[
 (a_j-b_ja/b)x\le z-b_js/b-c_j\quad(j\in[k]).
\]
If the coefficient of $x$ in an inequality is positive, the inequality gives an upper bound on $x$; if it is negative, it gives a lower bound; and if it is zero, the inequality involves only $s,z$. A feasible $x$ exists precisely when each lower bound on $x$ is at most each upper bound and all inequalities that do not involve $x$ hold. This gives finitely many linear inequalities in $s,z$ alone. For every $s\ge0$, the set of $z$ satisfying these inequalities is $[g(s),\infty)$, so any inequality involving $z$ must be a lower bound on $z$ by an affine function of $s$. Hence $g$ is the maximum of finitely many affine functions on $[0,\infty)$ and is piecewise affine. Since $g(s_0)=\tau>\ell_{\rm orth}=g(0)$ and $g$ is convex, the slope $\kappa$ of its affine piece immediately to the right of $s_0$ satisfies
\[
 \kappa\ge\frac{g(s_0)-g(0)}{s_0}=\frac{\tau-\ell_{\rm orth}}{s_0}>0.
\]
Choose $d_1>0$ such that $g(s)=g(s_0)+\kappa(s-s_0)$ for $s\in[s_0,s_0+d_1]$ and $s_0+d_1<\min\{a,b\}$.

Finally, we need a minimizing pair at each $s$ in a possibly smaller interval whose two weighted coordinates are at least $w/2$. At $s_0$ we already have a minimizing pair $(x_0,y_0)$ with both coordinates positive. Let $(x_1,y_1)$ be a minimizing pair at $s_0+d_1$. For $s=s_0+td_1$ with $0\le t\le1$, define $(x_s,y_s)=(1-t)(x_0,y_0)+t(x_1,y_1)$. This pair satisfies $ax_s+by_s=s$, and convexity of $\ell$ and the affine expression for $g$ imply
\[
 g(s)\le\ell(x_s,y_s)\le(1-t)g(s_0)+t g(s_0+d_1)=g(s).
\]
Thus $(x_s,y_s)$ is a minimizing pair. For $t\le1/2$, we have $x_s\ge x_0/2$ and $y_s\ge y_0/2$. Choosing $0<w\le\min\{d_1/2,ax_0,by_0\}$ ensures that for every $s\in[s_0,s_0+w]$,
\[
 ax_s\ge ax_0/2\ge w/2,\qquad by_s\ge by_0/2\ge w/2.
\]
Also, $s_0+w<\min\{a,b\}$ implies that every feasible pair at such an $s$ has $x<1$ and $y<1$, so the extension of $\ell$ beyond $[0,1]^2$ does not change the minimum over this interval. This proves the lemma.

\end{proof}

We now use the constants $a,b,s_0,w,\kappa$ from Lemma~\ref{lem:support} to construct the two states $\rho',\sigma'$. These constants depend only on the fixed loss and can be used in the input-independent operations of the algorithm. We will arrange that the minimum of $ax+by$ for the new states is $s_0+w(1-T(\rho,\sigma))$, and that a minimizing pair for $g$ at this value can be attained. Since $g$ is affine with positive slope on the interval containing this value, we will obtain the desired affine relation with trace distance.

\begin{lemma}[Reverse reduction]\label{lem:reverse}
For every fixed nontrivial loss in~\eqref{eq:loss}, there exist known constants $A_\ell\in\mathbb R$ and $B_\ell>0$ such that, from purified access to any $\rho,\sigma$, one can implement purified access to states $\rho',\sigma'$ with
\begin{equation}\label{eq:reverse-affine}
 V_\ell(\rho',\sigma')=A_\ell-B_\ell T(\rho,\sigma).
\end{equation}
Each query to the new oracles, including inverse and controlled queries, requires $O(1)$ original queries. If $\rank\rho,\rank\sigma\le r$, then $\rank\rho',\rank\sigma'\le2r+2$.
\end{lemma}
\begin{proof}
Recall from~\eqref{eq:weighted-helstrom} with $a=b=1$ that the minimum sum of the conditional errors for $\rho,\sigma$ is $1-T(\rho,\sigma)$. However, an operator $0\preceq M\preceq I$ attaining this minimum need not have equal conditional errors. To construct an operator for which both errors equal $(1-T(\rho,\sigma))/2$, we use two orthogonal copies of the system space and interchange $\rho$ and $\sigma$ on the second copy. Define
\begin{equation}\label{eq:symmetrize}
 \bar\rho=\frac{\rho\oplus\sigma}{2},\qquad \bar\sigma=\frac{\sigma\oplus\rho}{2}.
\end{equation}
We have $\bar\rho-\bar\sigma=(\rho-\sigma)/2\oplus(\sigma-\rho)/2$, so $T(\bar\rho,\bar\sigma)=T(\rho,\sigma)$. Let $M_*$ attain the minimum sum of errors for $\rho,\sigma$, and let $\bar M=M_*\oplus(I-M_*)$. The conditional errors of $\bar M$ for $\bar\rho,\bar\sigma$ satisfy
\begin{align*}
 \Tr[(I-\bar M)\bar\rho]&=\tfrac12\Tr[(I-M_*)\rho]+\tfrac12\Tr[M_*\sigma],\\
 \Tr[\bar M\bar\sigma]&=\tfrac12\Tr[M_*\sigma]+\tfrac12\Tr[(I-M_*)\rho].
\end{align*}
Since the sum of the two errors of $M_*$ is $1-T(\rho,\sigma)$, both expressions equal
\begin{equation}\label{eq:equal-errors}
 e=\frac{1-T(\rho,\sigma)}{2}.
\end{equation}
Thus $\bar M$ attains the minimum sum of errors for $\bar\rho,\bar\sigma$, with the two individual errors equal.

We next use $\bar\rho,\bar\sigma$ to construct the inputs to the decision-value estimator. We want their contributions to the weighted sum $ax+by$ to be $w$ times the sum of the conditional errors for $\bar\rho,\bar\sigma$. This motivates assigning weights $w/a$ and $w/b$ to these two states, respectively. We also need an additional contribution of exactly $s_0$ to $ax+by$, but we want to be able to distribute that contribution between $ax$ and $by$. To do this, we add the same pure state $\ket c$ to both inputs, with weights $s_0/a$ and $s_0/b$. Since $s_0+w<\min\{a,b\}$, the weights in each input sum to less than one. We complete each state to trace one using pure states $\ket{f_0},\ket{f_1}$ that are orthogonal to one another and to $\ket c$. All three added vectors are orthogonal to the space of $\bar\rho,\bar\sigma$. In this way, we obtain
\begin{align}
 \rho'&=\frac wa\bar\rho+\frac{s_0}{a}\ket c\!\bra c
             +\left(1-\frac{s_0+w}{a}\right)\ket{f_0}\!\bra{f_0},\label{eq:reverse-states}\\
 \sigma'&=\frac wb\bar\sigma+\frac{s_0}{b}\ket c\!\bra c
             +\left(1-\frac{s_0+w}{b}\right)\ket{f_1}\!\bra{f_1}.\notag
\end{align}
All coefficients are nonnegative and sum to one in each state, so these are density operators.

For any operator $0\preceq M\preceq I$ on the enlarged system, write $x=\Tr[(I-M)\rho']$ and $y=\Tr[M\sigma']$. Let $\Pi$ be the projector onto the space of $\bar\rho,\bar\sigma$, and let $M_H$ denote the restriction of $\Pi M\Pi$ to this space, so $0\preceq M_H\preceq I$ there. Substituting~\eqref{eq:reverse-states} into $ax+by$ gives
\begin{align*}
 ax+by={}&w\big(\Tr[(I-M_H)\bar\rho]+\Tr[M_H\bar\sigma]\big)+s_0\\
 &+(a-s_0-w)(1-\bra{f_0}M\ket{f_0})\\
 &+(b-s_0-w)\bra{f_1}M\ket{f_1}.
\end{align*}
Here the terms from $\ket c$ sum to $s_0(1-\bra c M\ket c)+s_0\bra c M\ket c=s_0$. The last two terms are nonnegative, and the sum of the conditional errors for $\bar\rho,\bar\sigma$ is at least $1-T(\bar\rho,\bar\sigma)=1-T(\rho,\sigma)$ by~\eqref{eq:weighted-helstrom}. Consequently, for every $0\preceq M\preceq I$, we have
\begin{equation}\label{eq:reverse-lower}
 ax+by\ge s\coloneqq s_0+w(1-T(\rho,\sigma)).
\end{equation}
By the definition of $g$ in~\eqref{eq:g-loss} and its monotonicity, $\ell(x,y)\ge g(ax+by)\ge g(s)$, so $V_\ell(\rho',\sigma')\ge g(s)$.

To prove the reverse inequality, we construct operators $0\preceq M\preceq I$ for which $ax+by=s$ and determine the corresponding pairs $(x,y)$. On the space of $\bar\rho,\bar\sigma$, choose $\bar M$, so the two conditional errors on this space are both $e$ from~\eqref{eq:equal-errors}. Choose $M\ket{f_0}=\ket{f_0}$ and $M\ket{f_1}=0$ so that the contributions of these pure states to the two errors are zero. Finally, choose $M\ket c=(1-t)\ket c$ for $t\in[0,1]$. These choices specify a block-diagonal operator $0\preceq M\preceq I$, and substituting them into the two error expressions gives
\begin{equation}\label{eq:attainable-errors}
 ax=we+s_0t,\qquad by=we+s_0(1-t).
\end{equation}
Thus, as $t$ varies from zero to one, we obtain precisely the pairs satisfying $ax+by=s_0+2we=s$ and $ax,by\ge we$. By Lemma~\ref{lem:support}, since $s\in[s_0,s_0+w]$, there is a minimizing pair $(x_s,y_s)$ for $g(s)$ satisfying $ax_s,by_s\ge w/2$. Since $e\le1/2$, this pair satisfies $ax_s,by_s\ge we$. In particular,
\[
 0\le ax_s-we=s_0-(by_s-we)\le s_0.
\]
Choosing $t=(ax_s-we)/s_0\in[0,1]$ in~\eqref{eq:attainable-errors} therefore gives $x=x_s$ and $y=y_s$, and the corresponding operator $M$ attains loss $g(s)$. We have now proved both inequalities, giving
\[
 V_\ell(\rho',\sigma')=g(s)=g(s_0)+\kappa w(1-T(\rho,\sigma)),
\]
where the last equality follows from the affine expression for $g$ in Lemma~\ref{lem:support}. This is~\eqref{eq:reverse-affine} with $A_\ell=g(s_0)+\kappa w$ and $B_\ell=\kappa w>0$.

It remains to verify the query and rank bounds. Each state in~\eqref{eq:reverse-states} consists of four components on orthogonal subspaces: two containing the original states, with weights $w/(2a)$ for $\rho'$ or $w/(2b)$ for $\sigma'$, and two known pure states. All weights depend only on the loss, so the preparation in~\eqref{eq:flag-purification} uses $O(1)$ queries to $U_\rho,U_\sigma$ per call, including inverse and controlled calls. In particular, the operator $M_*$ and the minimizing pair $(x_s,y_s)$, which depend on the unknown input states, were used only to prove the value of $V_\ell(\rho',\sigma')$; neither is needed to prepare the new states. Finally, $\rank\bar\rho=\rank\bar\sigma=\rank\rho+\rank\sigma$, and each of $\rho',\sigma'$ has two additional rank-one summands. Hence
\[
 \max\{\rank\rho',\rank\sigma'\}\le\rank\rho+\rank\sigma+2\le2r+2
\]
when $\rank\rho,\rank\sigma\le r$, as claimed.

\end{proof}

We now apply Lemma~\ref{lem:reverse} to the instances $(\rho,I/d)$ used in Section~\ref{sec:lower} to prove the trace distance lower bound. Both states have rank at most $d$, so the states $\rho',\sigma'$ obtained from the lemma have rank at most $2d+2$. For sufficiently large integer $r$, choose $d=\lfloor(r-2)/2\rfloor$, so that $2d+2\le r$ and $d=\Theta(r)$. In particular, the two new states satisfy $r_{\min,c_\ell\eps}(\rho',\sigma')\le r$ for any positive $c_\ell$.

Suppose we have an algorithm that estimates $V_\ell(\rho',\sigma')$ to additive error $\eps$ using $Q$ queries. By Lemma~\ref{lem:reverse}, we can simulate these queries using $O(Q)$ queries to the original oracles. If $|\widehat V-V_\ell(\rho',\sigma')|\le\eps$, then the identity~\eqref{eq:reverse-affine} gives
\[
 \left|\frac{A_\ell-\widehat V}{B_\ell}-T(\rho,\sigma)\right|
 =\frac{|\widehat V-V_\ell(\rho',\sigma')|}{B_\ell}\le\frac{\eps}{B_\ell}.
\]
Thus, an estimate of $V_\ell$ to error $\eps$ gives an estimate of $T$ to error $\eps/B_\ell$ with the same success probability. Applying~\eqref{eq:lower-large} at dimension $d$ and accuracy $\eps/B_\ell$, and using $d=\Theta(r)$ and $B_\ell>0$ fixed, gives, for sufficiently small $\eps$,
\begin{equation}\label{eq:decision-lower}
 Q_\ell(r,\eps)\in\widetilde\Omega(r/\eps).
\end{equation}
Notice that the proof uses the reverse reduction only on the inputs for which both ranks are bounded. For arbitrary inputs with $r_{\min,c\eps}(\rho,\sigma)\le r$, the symmetrized states in~\eqref{eq:symmetrize} may have large approximate rank if the other input has large approximate rank. We therefore do not claim that the reverse reduction preserves the one-sided approximate-rank promise for every input pair. The common exact-rank instances suffice to establish the worst-case lower bound under the one-sided promise.

For the remaining bounded values of $r$, we establish an $\Omega_\ell(1/\eps)$ lower bound using rank-one states. Let $\rho=\ket0\!\bra0$ and $\sigma_\theta=\ket{\psi_\theta}\!\bra{\psi_\theta}$, where $\ket{\psi_\theta}=\cos\theta\ket0+\sin\theta\ket1$ for $0\le\theta\le\pi/2$. At $\theta=0$ the two states are identical, and at $\theta=\pi/2$ they are orthogonal. Hence $V_\ell(\rho,\sigma_0)=\ell_{\rm same}$ and $V_\ell(\rho,\sigma_{\pi/2})=\ell_{\rm orth}$. Let $D_\ell=\ell_{\rm same}-\ell_{\rm orth}>0$, and for $0<\eps\le D_\ell/8$ set $n=\lfloor D_\ell/(4\eps)\rfloor$ and $\theta_i=i\pi/(2n)$ for $i=0,\ldots,n$. The triangle inequality gives
\[
 D_\ell\le\sum_{i=0}^{n-1}|V_\ell(\rho,\sigma_{\theta_i})-V_\ell(\rho,\sigma_{\theta_{i+1}})|.
\]
Thus for some $i$ the two consecutive decision values differ by at least $D_\ell/n\ge4\eps$. An estimator to error $\eps$ with success probability at least $2/3$ distinguishes these two inputs by comparing its estimate with the midpoint of their decision values. For the two preparation oracles, choose the planar rotations $U_{\theta_i},U_{\theta_{i+1}}$ taking $\ket0$ to the corresponding pure states. Their operator-norm difference satisfies
\[
 \norm{U_{\theta_i}-U_{\theta_{i+1}}}
 =2\sin\left(\frac{\pi}{4n}\right)\le\frac{\pi}{2n}=O_\ell(\eps),
\]
where we used $n\ge D_\ell/(8\eps)$. The same bound holds for inverse and controlled calls, and the oracle for $\rho$ is identical on both inputs. By the hybrid argument in Section~\ref{sec:lower}, after $Q$ queries the distance between the final pure states of the algorithm is at most $Q\pi/(2n)$. Since the probabilities of the distinguishing outcome differ by at least $1/3$, their trace distance is at least $1/3$, and hence $1/3\le Q\pi/(2n)$. It follows that $Q\in\Omega_\ell(1/\eps)$. Both input states have rank one, so this gives~\eqref{eq:decision-lower} also for the bounded values of $r$. Together with the upper bound and the case $\ell_{\rm same}=\ell_{\rm orth}$, this completes the proof of Theorem~\ref{thm:decision}.

\subsection{Consequences of the general theorem}\label{sec:decision-consequences}
In Section~\ref{sec:applications}, we expressed each quantity in Table~\ref{tab:decisions} in terms of a decision value and verified $\ell_{\rm same}>\ell_{\rm orth}$ for the specified parameter ranges. For trace distance, we have $T(\rho,\sigma)=1-V_\ell(\rho,\sigma)$ with $\ell(x,y)=x+y$. For the loss $\ell(x,y)=x+\gamma y$, the hockey-stick divergence satisfies $E_\gamma(\rho\Vert\sigma)=1-V_\ell(\rho,\sigma)$. For asymmetric hypothesis testing, $\beta_\alpha(\rho,\sigma)=V_\ell(\rho,\sigma)$ with $\ell(x,y)=\max\{y,y+\lambda(x-\alpha)\}$ and $\lambda\ge1/\alpha$. For Bayesian, minimax and robust discrimination the quantities being estimated are the decision values themselves (or their complements for guessing probabilities), and the weighted trace norm is $a+b-2W_{a,b}(\rho,\sigma)$ by~\eqref{eq:weighted-helstrom}. Thus the bounds of Theorem~\ref{thm:decision} transfer to these quantities with at most a constant change in the required accuracy, since the additional parameters are fixed.

For binary conditional min-entropy, recall that for $\omega_{XB}=p\ket0\!\bra0\otimes\rho+(1-p)\ket1\!\bra1\otimes\sigma$ with fixed $p\in(0,1)$, we have $H_{\min}(X|B)_\omega=-\log_2(1-V_\ell(\rho,\sigma))$ for $\ell(x,y)=px+(1-p)y$. Since $1-V_\ell(\rho,\sigma)\in[1/2,1]$, the negative base-two logarithm is $2/\log 2$-Lipschitz on this interval, and its inverse $h\mapsto2^{-h}$ is $(\log 2)$-Lipschitz on $[0,1]$, as shown in~\eqref{eq:minentropy-lipschitz}. The additive errors therefore change by at most constant factors in both directions in this case as well.

Consequently, all the estimation problems in Table~\ref{tab:decisions} have optimal worst-case query complexity $\widetilde\Theta(r/\eps)$ under the one-sided approximate-rank promise, with its constant chosen for the corresponding loss and accuracy. The upper bounds do not require knowing which of $\rho,\sigma$ satisfies the promise, and the lower bounds hold even when both exact ranks are at most $r$. Thus the same characterization holds under either exact-rank promise in~\eqref{eq:exact-ranks}. These results concern estimation of the optimal numerical values, not the construction of optimal measurements.

\section{Discussion}\label{sec:discussion}

In this work, we settled the optimal joint dependence of the purified quantum query complexity of trace distance estimation on the rank parameter $r$ and the precision $\eps$, up to polylogarithmic factors. Using our multiscale spectral perturbation algorithm in Sections~\ref{sec:representation}--\ref{sec:algorithm}, we established optimality under the one-sided approximate-rank promise, without requiring the algorithm to know which of the two input states satisfies this promise. Moreover, we showed that resolving the query complexity of trace distance estimation allows us to resolve the query complexity of estimating an entire class of binary quantum decision values. In particular, we obtained optimal quantum query bounds for estimating asymmetric quantum hypothesis-testing error, quantum hockey-stick divergence, Bayesian and minimax discrimination errors, and binary conditional min-entropy, for fixed operational parameters.

There are several directions for future work. While we established the optimal query complexity of these estimation problems, it remains to determine whether our algorithms can be implemented with comparable gate complexity. Another question is whether the results for binary quantum decision values can be extended to the setting in which the coefficients and the number of affine functions in~\eqref{eq:loss} are allowed to vary. Such an extension would allow us to study the joint dependence of the query complexity on $r$, $\eps$, and the operational parameters of the corresponding estimation problems.

\newpage

\appendix
\section{Selecting an input state}\label{sec:screen}
Recall from Section~\ref{sec:filter} that, for any density operator $X$, its regularized rank at scale $h>0$ is
\[
 \mathcal R_h(X)=\sum_{j=1}^d\frac{\lambda_j(X)}{\sqrt{\lambda_j(X)^2+h^2}}.
\]
If $r_{c\eps}(X)\le r$, then by~\eqref{eq:effective-tail}, $\mathcal R_h(X)\le r+c\eps/h$. Thus, for the choice $a=c\eps/r$ and $R_0=2r$ in~\eqref{eq:screen-params}, the promise $r_{\min,c\eps}(\rho,\sigma)\le r$ implies that at least one of the input states satisfies $\mathcal R_a(X)\le R_0$. We do not know which state satisfies this inequality, but to apply the algorithm in Section~\ref{sec:algorithm}, it suffices to select a state satisfying $\mathcal R_a(X)\le5R_0=10r$. We now show how to do so using $\Ot(r/\eps)$ queries.

The idea is to use the construction in the proof of Lemma~\ref{lem:filter} to determine whether the regularized rank of a given state is sufficiently small. Recall that, with $R=R_0$ in~\eqref{eq:filtered}, the vector we seek to prepare at scale $t$ is
\[
 \ket{f_{t,X}}=\frac1{\sqrt{64R_0}}\big((X^2+t^2I)^{-1/4}\otimes I\big)\ket{\psi_X},\qquad \norm{\ket{f_{t,X}}}^2=\frac{\mathcal R_t(X)}{64R_0}.
\]
In the proof of Lemma~\ref{lem:filter}, we used the assumption $\mathcal R_a(X)\le R_0$ to show that the norm of this vector is at most $1/8$ at every scale $t\ge a$, and hence that we can perform each amplification in the recursive construction. Here we do not make this assumption. Instead, before performing an amplification, we estimate the squared norm of the vector to be amplified and use this estimate to determine whether to continue. If the procedure reaches scale $a$, the equality above allows us to bound $\mathcal R_a(X)$.

\begin{lemma}[Testing the regularized rank]\label{lem:screen}
Let $R_0\ge1$, $0<a\le1/R_0$, and $0<\nu<1/2$. Given purified quantum query access to a density operator $X$, there is a procedure that accepts with probability at least $1-\nu$ if $\mathcal R_a(X)\le R_0$, and rejects with probability at least $1-\nu$ if $\mathcal R_a(X)>5R_0$. If $R_0<\mathcal R_a(X)\le5R_0$, either output is allowed. The procedure uses
\[
 O\!\left(a^{-1}\polylog\frac{2R_0}{a\nu}\right)
\]
queries to $U_X$ in the worst case.
\end{lemma}
\begin{proof}
We first describe the procedure and then prove the two probability guarantees. We use the same sequence of scales and the same circuits as in the proof of Lemma~\ref{lem:filter}, with $R=R_0$ and final scale $h=a$. We begin at scale $h_0=1/R_0$. If $a=h_0$, then $\mathcal R_a(X)\le\sum_j\lambda_j(X)/a=R_0$ for every density operator $X$, so we accept without making any queries. Henceforth, suppose that $a<h_0$.

Recall from~\eqref{eq:qh} that $\ket{f_{t,X}}=(q_t(X)\otimes I)\ket{\psi_X}$, where $q_t(x)=(x^2+t^2)^{-1/4}/\sqrt{64R_0}$. At the initial scale, $q_{h_0}(0)=1/\sqrt{64R_0h_0}=1/8$, so $|q_{h_0}(x)|\le1/8$ for all $x\in[-1,1]$. We can therefore construct the initial unitary $Q_{h_0}$ using QSVT as in the proof of Lemma~\ref{lem:filter}, irrespective of the value of $\mathcal R_a(X)$.

To determine the remaining scales and the approximation errors of the circuits, we use~\eqref{eq:filter-zeta} and~\eqref{eq:filter-b} with $\delta=1/20$. That is, we choose
\[
 J_{\max}=1+\lceil\log_2(1/a)\rceil,\qquad \zeta=\frac{\delta\sqrt a}{100(J_{\max}+1)},\qquad b=\left\lceil C_3\log^4(2/\zeta)\right\rceil,
\]
where $C_3$ is the constant in~\eqref{eq:filter-b}. Starting from $h_0$, we set $h_j=\max\{a,h_{j-1}/b\}$ until we reach $h_J=a$. As in the proof of Lemma~\ref{lem:filter}, we have $J\le J_{\max}$ and $1<h_{j-1}/h_j\le b$ for $j=1,\ldots,J$.

Suppose that we have constructed $Q_k$ at scale $k=h_{j-1}$ and want to construct $Q_t$ at scale $t=h_j$. Recall from~\eqref{eq:m} that
\[
 m_{t,k}(x)=\left(\frac{1+x^2/k^2}{1+x^2/t^2}\right)^{1/4},\qquad \gamma_{t,k}=2\sqrt{k/t}.
\]
Let $\ket{\widetilde f_{k,X}}$ be the successful column of $Q_k$. We apply $Q_k$ followed by the block encoding of $m_{t,k}(X)/2$, whose block $\widetilde M_{t,k}$ satisfies $\norm{\widetilde M_{t,k}-m_{t,k}(X)/2}\le\zeta$. By~\eqref{eq:transition-column}, the successful column of this combined unitary is
\[
 \ket{v_{t,k}}=(\widetilde M_{t,k}\otimes I)\ket{\widetilde f_{k,X}}.
\]
Writing $\gamma=\gamma_{t,k}$, recall that we want to multiply this vector by $\gamma$ to approximate $\ket{f_{t,X}}$. By the uniform singular value amplification theorem in Section~\ref{sec:primitives}, we can do so to error $\zeta$ if $\gamma\norm{\ket{v_{t,k}}}\le1/2$.

Rather than assuming this inequality, we estimate the probability $p=\norm{\ket{v_{t,k}}}^2$ using amplitude estimation on the combined unitary, with the projector onto zero in both auxiliary registers. We obtain an estimate $\widehat p$ satisfying $|\widehat p-p|\le1/(1024b)$ with probability at least $1-\nu/J$. Since $\gamma^2=4k/t\le4b$, whenever this estimate is accurate, we have
\begin{equation}\label{eq:screen-error}
 |\gamma^2\widehat p-\gamma^2p|\le\frac{4b}{1024b}=\frac1{256}.
\end{equation}
We reject $X$ and terminate if $\gamma^2\widehat p>1/16$. Otherwise, we use the amplification circuit from the proof of Lemma~\ref{lem:filter} to construct $Q_t$ and proceed to the next scale. If we reach $a$ without rejecting $X$, we accept. The following argument shows that the threshold $1/16$ is sufficient both to accept a state with $\mathcal R_a(X)\le R_0$ and to ensure that an accepted state satisfies $\mathcal R_a(X)\le5R_0$.

Suppose that all the probability estimates made by the procedure are accurate. First, we show that every amplification performed by the procedure satisfies the condition of the amplification theorem. If the test at scale $t$ passes, then by~\eqref{eq:screen-error},
\[
 \gamma^2p\le\gamma^2\widehat p+\frac1{256}\le\frac1{16}+\frac1{256}=\frac{17}{256}.
\]
Thus $\gamma\norm{\ket{v_{t,k}}}\le\sqrt{17}/16<1/2$. It follows that the successful column of $Q_t$ differs from $\gamma\ket{v_{t,k}}$ by at most $\zeta$ at every step that passes the test. No assumption on $\mathcal R_a(X)$ is needed for this conclusion.

We next bound the error in the vector at each scale that the procedure reaches. Let $e_k=\norm{\ket{\widetilde f_{k,X}}-\ket{f_{k,X}}}$. Recall from~\eqref{eq:filter-preamp-error} that, before the amplification from $k$ to $t$,
\[
 \norm{\gamma\ket{v_{t,k}}-\ket{f_{t,X}}}\le\sqrt{\frac kt}e_k+2\sqrt{\frac kt}\zeta.
\]
This inequality follows from the approximation to $m_{t,k}(X)/2$ and the error $e_k$ at the preceding scale, so it holds even if the current test has not yet passed. If the test passes, the amplification introduces an additional error of at most $\zeta$, and therefore
\[
 e_t\le\sqrt{\frac kt}e_k+2\sqrt{\frac kt}\zeta+\zeta,\qquad \sqrt t\,e_t\le\sqrt k\,e_k+3\zeta,
\]
where we used $t\le k\le1$ in the second inequality, as in~\eqref{eq:weighted-error}. Starting from $e_{h_0}\le\zeta$, we obtain $\sqrt{h_i}e_{h_i}\le(1+3i)\zeta$ at every scale $h_i$ that has been reached after $i$ amplifications. In particular, at the $j$th test, with $k=h_{j-1}$ and $t=h_j$, the bound before amplification becomes
\begin{align*}
 \norm{\gamma\ket{v_{t,k}}-\ket{f_{t,X}}}
 &\le\frac{\sqrt k\,e_k+2\sqrt k\,\zeta}{\sqrt t}\\
 &\le\frac{(1+3(j-1)+2)\zeta}{\sqrt t}
 \le\frac{3(J+1)\zeta}{\sqrt a}\\
 &\le\frac{3(J_{\max}+1)\zeta}{\sqrt a}=\frac{3\delta}{100}<\frac1{100}.
\end{align*}
This is the bound in~\eqref{eq:error-sum}, now obtained without assuming $\mathcal R_a(X)\le R_0$, since the preceding tests ensure that the amplifications used to construct $Q_k$ satisfy the required condition.

We can now prove the acceptance guarantee. If $\mathcal R_a(X)\le R_0$, then $\mathcal R_t(X)\le R_0$ for every $t\ge a$ by monotonicity of the regularized rank, so $\norm{\ket{f_{t,X}}}\le1/8$. At any test that the procedure reaches, the preceding error bound gives
\[
 \gamma\sqrt p=\norm{\gamma\ket{v_{t,k}}}\le\norm{\ket{f_{t,X}}}+\norm{\gamma\ket{v_{t,k}}-\ket{f_{t,X}}}\le\frac18+\frac1{100}.
\]
Consequently, by~\eqref{eq:screen-error},
\[
 \gamma^2\widehat p\le\gamma^2p+\frac1{256}\le\left(\frac18+\frac1{100}\right)^2+\frac1{256}<\frac1{16}.
\]
Thus the test passes. Since this argument applies to the first test and to each subsequent test, the procedure reaches $a$ and accepts $X$.

For the rejection guarantee, suppose instead that the procedure accepts $X$, without assuming a bound on $\mathcal R_a(X)$. Its last test, from $k=h_{J-1}$ to $t=a$, must have passed, and hence $\gamma\norm{\ket{v_{a,k}}}\le\sqrt{17}/16$. Applying the bound on the error before amplification at this last step gives
\begin{align*}
 \norm{\ket{f_{a,X}}}&\le\norm{\gamma\ket{v_{a,k}}}+\norm{\ket{f_{a,X}}-\gamma\ket{v_{a,k}}}\\
 &\le\frac{\sqrt{17}}{16}+\frac1{100}<\frac{\sqrt5}{8}.
\end{align*}
Recall that $\mathcal R_a(X)=64R_0\norm{\ket{f_{a,X}}}^2$. Substituting the bound above gives $\mathcal R_a(X)\le5R_0$. Thus a state with $\mathcal R_a(X)>5R_0$ cannot be accepted if all probability estimates are accurate.

Both arguments assumed that every probability estimate made by the procedure was accurate. Conditional on the outcomes of the preceding tests, each estimate has failure probability at most $\nu/J$, since amplitude estimation applies to the actual unitary constructed at that step. There are at most $J$ tests, so by the union bound the probability that any estimate is inaccurate is at most $J(\nu/J)=\nu$. This proves both probability guarantees in the statement of the lemma.

It remains to bound the number of queries. Let $C_k$ be the number of queries in $Q_k$, as in the proof of Lemma~\ref{lem:filter}. The unitary whose success probability we estimate at the step from $k$ to $t$ consists of $Q_k$ followed by the block encoding of $m_{t,k}(X)/2$, and hence uses at most
\[
 C_k+C_1t^{-1}\log\frac{2}{t\zeta}
\]
queries, by the argument preceding~\eqref{eq:recurrence}. The circuit lengths satisfy the same recurrence~\eqref{eq:recurrence} as in the proof of Lemma~\ref{lem:filter}, because the amplification circuit is determined by $\gamma$ and $\zeta$, independently of the actual success probability. In particular, the query bound derived using~\eqref{eq:contract-cost} holds even if some estimate is inaccurate and an amplification fails to satisfy its approximation guarantee. Since $k,t\ge a$ and $\delta=1/20$, the unitary used in each test and its adjoint and controlled versions use $O(a^{-1}\polylog(2R_0/a))$ queries.

By the amplitude estimation guarantee in Section~\ref{sec:primitives}, estimating $p$ to error $1/(1024b)$ with failure probability at most $\nu/J$ requires $O(b\log(J/\nu))$ applications of this unitary and its adjoint and controlled versions. Thus each test uses
\[
 O\!\left(\frac{b}{a}\log\frac{J}{\nu}\,\polylog\frac{2R_0}{a}\right)
\]
queries. Specifying the circuit $Q_t$ does not itself require any queries; the queries are made when we apply the circuit during a subsequent test, and are already included in the bound above. Since there are at most $J$ tests and both $J$ and $b$ are polylogarithmic in $2R_0/a$, the total number of queries is $O(a^{-1}\polylog(2R_0/(a\nu)))$ in the worst case.
\end{proof}

We now use Lemma~\ref{lem:screen} to select one of the two input states in line~\ref{line:screen} of Algorithm~\ref{alg:trace-distance}. Recall that $c=1/10$, $a=c\eps/r$, and $R_0=2r$, so $aR_0=2c\eps\le1$. By the promise~\eqref{eq:promise} and the argument at the beginning of this appendix, at least one of the input states satisfies $\mathcal R_a(X)\le R_0$. We apply the procedure of Lemma~\ref{lem:screen} to each of $\rho$ and $\sigma$ with $\nu=1/48$. By the two guarantees of the lemma and a union bound over the two states, with probability at least $1-2/48=23/24$, every state with $\mathcal R_a(X)\le R_0$ is accepted and every state with $\mathcal R_a(X)>5R_0$ is rejected. In particular, at least one state is accepted, and every accepted state satisfies $\mathcal R_a(X)\le5R_0$.

If neither state is accepted, the algorithm terminates and outputs zero. Otherwise, we relabel any accepted state as $\rho$ and the other as $\sigma$. This does not change the trace distance, since $T(\rho,\sigma)=T(\sigma,\rho)$. Thus, with probability at least $23/24$, the algorithm continues with $\mathcal R_a(\rho)\le5R_0=10r$, as required in~\eqref{eq:certified}. The two applications of Lemma~\ref{lem:screen} use $\Ot(1/a)=\Ot(r/\eps)$ queries in total, irrespective of whether the selection succeeds.

\section{Polynomial approximation estimates}\label{app:polynomial}
Recall from Section~\ref{sec:primitives} that, to implement a function of a Hermitian matrix using QSVT, we approximate the function by a real polynomial of the appropriate parity that is bounded by one on $[-1,1]$. In Sections~\ref{sec:inverse} and~\ref{sec:filter}, we used polynomial approximations to functions containing powers of $x^2+h^2$ in their denominators. We now prove the degree bounds used in Lemmas~\ref{lem:res} and~\ref{lem:filter}.

\begin{lemma}[Polynomial filters]\label{lem:approx}
For $h>0$, consider the following functions on $[-1,1]$:
\[
 \frac{h}{\sqrt{x^2+h^2}},\qquad \frac{x}{\sqrt{x^2+h^2}},\qquad
 \frac{\sqrt h}{(x^2+h^2)^{1/4}},\qquad
 \frac{h^2}{x^2+h^2},\qquad \frac{hx}{x^2+h^2}.
\]
For $0<\eta<1/10$, each function $f$ has a real polynomial approximation $p$ of the same parity satisfying $|p(x)|\le1$ and $|p(x)-f(x)|\le\eta$ for all $x\in[-1,1]$, with degree
\begin{equation}\label{eq:poly-degree}
 O\!\left(\max\{1,1/h\}\log\frac{2}{\eta\min\{1,h\}}\right).
\end{equation}
The same bound holds for the function $q_h(x)=(x^2+h^2)^{-1/4}/\sqrt{64R}$ when $h\ge1/R$, and for the function $m_{t,k}(x)$ in~\eqref{eq:m}, with $h=t$, whenever $0<t\le k$. If the argument of any of the five displayed functions is replaced by $2x$, the same bound holds up to a universal constant.
\end{lemma}
\begin{proof}
We construct the polynomials by truncating Chebyshev expansions. To bound the error of such a truncation, we first extend each function from $[-1,1]$ to a region in the complex plane on which it is analytic and bounded. The size of this region will determine the degree required to achieve error $\eta$.

Let $\ell=\min\{1,h\}$ and consider the Bernstein ellipse with foci $-1,1$ and semiminor axis $b_0=\ell/8$. Its boundary is parametrized by $z=(w+w^{-1})/2$ with $|w|=\varrho$, where
\[
 b_0=\frac{\varrho-\varrho^{-1}}2,\qquad \varrho=b_0+\sqrt{1+b_0^2}.
\]
Since $0<b_0\le1/8$, we have $\log\varrho=\operatorname{arsinh}(b_0)=\Theta(\ell)$ and $\varrho-1=\Theta(\ell)$. We use this ellipse because every point $z=x+\ii y$ in or on it satisfies $|y|\le\ell/8\le h/8$. Consequently,
\begin{equation}\label{eq:ellipse-bound}
 \Rea(z^2+h^2)=x^2+h^2-y^2\ge x^2+\frac{63}{64}h^2,\qquad |z^2+h^2|\le x^2+y^2+h^2\le2(x^2+h^2).
\end{equation}
In particular, $z^2+h^2$ has strictly positive real part, so it is nonzero and its principal square root and fourth root are analytic on an open neighborhood of the closed ellipse. Thus all five displayed functions extend analytically to this region.

To bound their absolute values, use $|z^2+h^2|\ge\Rea(z^2+h^2)\ge x^2+63h^2/64$ and $|z|^2=x^2+y^2\le x^2+h^2/64$. These inequalities give
\begin{align*}
 \left|\frac{h}{\sqrt{z^2+h^2}}\right|^2&\le\frac{h^2}{x^2+63h^2/64}\le\frac{64}{63},&
 \left|\frac{z}{\sqrt{z^2+h^2}}\right|^2&\le\frac{x^2+h^2/64}{x^2+63h^2/64}\le1,\\
 \left|\frac{\sqrt h}{(z^2+h^2)^{1/4}}\right|^4&\le\frac{h^2}{x^2+63h^2/64}\le\frac{64}{63},&
 \left|\frac{h^2}{z^2+h^2}\right|&\le\frac{64}{63}.
\end{align*}
The fifth function is the product of the first two, so its absolute value is at most $\sqrt{64/63}$. Hence each of the five functions is bounded on the ellipse by a constant independent of $h$.

Recall that the function used in the initial preparation of the filtered vector is $q_h(x)=(x^2+h^2)^{-1/4}/\sqrt{64R}$ in~\eqref{eq:qh}. Since $q_h(z)=(\sqrt h/(z^2+h^2)^{1/4})/\sqrt{64Rh}$ and $Rh\ge1$, the preceding bound for the third function also gives a constant bound on $|q_h(z)|$.

For the function $m_{t,k}$ used to decrease the scale from $k$ to $t$, recall its expression in~\eqref{eq:m}:
\[
 m_{t,k}(z)=\frac{(1+z^2/k^2)^{1/4}}{(1+z^2/t^2)^{1/4}}.
\]
We choose the ellipse above with $h=t$. Then $|y|\le t/8\le k/8$, so~\eqref{eq:ellipse-bound} applies to both $z^2+t^2$ and $z^2+k^2$. In particular, both fourth roots are analytic on a neighborhood of the ellipse and the denominator is nonzero there. Moreover,
\[
 |m_{t,k}(z)|^4=\frac{|1+z^2/k^2|}{|1+z^2/t^2|}\le\frac{2(1+x^2/k^2)}{63/64+x^2/t^2}\le\frac{128}{63}\frac{1+x^2/k^2}{1+x^2/t^2}\le\frac{128}{63},
\]
where the last inequality follows from $t\le k$. The resulting bound is independent of $k/t$, which is important because the ratio of consecutive scales in the proof of Lemma~\ref{lem:filter} is allowed to depend on the problem parameters.

Finally, for any of the first five functions evaluated at $2z$, we choose the ellipse with semiminor axis $\ell/16$ instead of $\ell/8$. Every point $z=x+\ii y$ in or on this ellipse satisfies $|2y|\le h/8$, so the same inequalities apply with $2x$ and $2y$ in place of $x$ and $y$. The ellipse parameter still satisfies $\log\varrho=\Theta(\ell)$ and $\varrho-1=\Theta(\ell)$.

We now derive the approximation degree from these analytic bounds. Let $f$ be any of the functions considered above and let $M_1=O(1)$ be an upper bound on $|f(z)|$ on its corresponding ellipse. Define $F(w)=f((w+w^{-1})/2)$. Since the map $w\mapsto(w+w^{-1})/2$ maps the annulus $\varrho^{-1}\le|w|\le\varrho$ into the closed ellipse, $F$ is analytic on a neighborhood of this annulus and has a Laurent expansion $F(w)=\sum_{j\in\mathbb Z}a_jw^j$ there. The identity $F(w)=F(w^{-1})$ gives $a_{-j}=a_j$, and for $j\ge0$, Cauchy's coefficient formula gives
\[
 a_j=\frac1{2\pi\ii}\int_{|w|=\varrho}\frac{F(w)}{w^{j+1}}\,\mathrm dw,\qquad |a_j|\le M_1\varrho^{-j}.
\]
For $w=e^{\ii\theta}$, we have $(w+w^{-1})/2=\cos\theta$, and hence
\[
 f(\cos\theta)=a_0+\sum_{j\ge1}a_j(e^{\ii j\theta}+e^{-\ii j\theta})=a_0+2\sum_{j\ge1}a_j\cos(j\theta).
\]
Recall that the Chebyshev polynomial $T_j$ is defined by $T_j(\cos\theta)=\cos(j\theta)$. Thus, for $x\in[-1,1]$, we have $f(x)=a_0+2\sum_{j\ge1}a_jT_j(x)$. Since $|T_j(x)|\le1$ on this interval, truncating at degree $n$ gives the polynomial $p_n(x)=a_0+2\sum_{j=1}^na_jT_j(x)$ with error
\[
 |p_n(x)-f(x)|\le2\sum_{j>n}|a_j|\le\frac{2M_1\varrho^{-n}}{\varrho-1}.
\]
To make the right-hand side at most $\eta/2$, it suffices to choose
\[
 n=\left\lceil\frac{\log(4M_1/(\eta(\varrho-1)))}{\log\varrho}\right\rceil=O\!\left(\ell^{-1}\log\frac{2}{\eta\ell}\right),
\]
where we may take $M_1\ge1$ and used the bounds on $\log\varrho$ and $\varrho-1$. Substituting $\ell=\min\{1,h\}$ gives the degree bound in~\eqref{eq:poly-degree}.

It remains to ensure that the polynomial satisfies the conditions required for QSVT. Since $f$ is real on $[-1,1]$, taking the real parts of the coefficients of $p_n$ gives a real polynomial that still approximates $f$ to error at most $\eta/2$. If $f(-x)=f(x)$, we replace this real polynomial by its even part, and if $f(-x)=-f(x)$, we replace it by its odd part. In either case, the resulting polynomial, which we continue to denote by $p_n$, satisfies $|p_n(x)-f(x)|\le\eta/2$ for all $x\in[-1,1]$ and has degree at most $n$.

All the functions in the statement satisfy $|f(x)|\le1$ on the real interval. Indeed, $\sqrt{x^2+h^2}\ge\max\{|x|,h\}$ gives this bound for the first three functions; the fourth is the square of the first, and the fifth is the product of the first two. The bound also holds for $q_h$ when $Rh\ge1$, for $m_{t,k}$ when $t\le k$, and for the first five functions evaluated at $2x$, since the same inequalities hold for all real arguments. Therefore, $|p_n(x)|\le1+\eta/2$. Define the final polynomial by $p(x)=p_n(x)/(1+\eta/2)$. It is real, has the desired parity and degree, and satisfies $|p(x)|\le1$ on $[-1,1]$. Moreover,
\[
 |p(x)-f(x)|\le|p_n(x)-f(x)|+\frac{\eta/2}{1+\eta/2}|p_n(x)|\le\frac\eta2+\frac\eta2=\eta.
\]
This proves the lemma.
\end{proof}

\bibliographystyle{alpha}
\bibliography{refs}

\end{document}